\documentclass[11pt,a4paper,usenames,dvipsnames]{article}
\RequirePackage{pdf14}
\usepackage{jheppub}

\usepackage[utf8]{inputenc}
\usepackage{amsfonts,amsmath,amssymb,mathtools}
\usepackage{graphicx,tikz}
\usetikzlibrary{chains,positioning}
\usepackage{array}

\newcommand{\USp}{\text{USp}}
\newcommand{\SO}{\text{SO}}
\newcommand{\SU}{\text{SU}}
\newcommand{\U}{\text{U}}

\newcommand{\cI}{\mathcal{I}}
\newcommand{\cV}{\mathcal{V}}

\newcommand{\Cat}{\mathrm{Cat}}

\newcommand{\Tr}{\operatorname{Tr}}
\newcommand{\stress}{\mathsf{T}}
\providecommand{\SF}{\mathrm{SF}}
\newcommand{\rep}[1]{\mathbf{#1}}

\makeatletter
\gdef\@fpheader{\break}
\makeatother
\let\jhepcontents\tableofcontents
\renewcommand{\tableofcontents}{{\linespread{0.84}\selectfont\jhepcontents}}
\preprint{IPMU26-0047}

\title{Vertex algebras of Higgsless Lagrangian SCFTs}

\author[1]{Siqi Chen}
\author[2]{and Anirudh Deb}

\emailAdd{siqi.chen.1@stonybrook.edu}
\emailAdd{anirudh.deb@ipmu.jp}

\affiliation[1]{C. N. Yang Institute for Theoretical Physics, Stony Brook University, Stony Brook, NY 11794-3840,
USA}
\affiliation[2]{Kavli Institute for the Physics and Mathematics of the Universe (WPI), The University of Tokyo Institutes for Advanced Study, The University of Tokyo, Kashiwa, Chiba 277-8583, Japan}

\affiliation[]{}

\abstract{
Four-dimensional $\mathcal N=2$ superconformal Lagrangian
theories with a trivial Higgs branch are conjectured to
give rise to strongly finite but non-rational vertex
operator algebras (VOAs). In this paper, we undertake
a systematic study of these algebras for the theories
classified in~\cite{Chen:PaperI}.
We give a necessary and sufficient criterion for
Higgslessness in terms of the matter weights and gauge
roots. It confirms that all the theories on the list
are Higgsless, including the previously unresolved
$\USp(8)\times\SO(6)$ theory.
Both the criterion and its application to every interacting
theory on the list have been formalized in Lean.
We propose free-field realizations for all the VOAs
in this class. Remarkably, these realizations involve
only fermions. In two examples, combining BRST cohomology
with the associativity of operator products, we establish
strong generation and prove the proposed identifications
starting from the low-lying spectrum of Schur operators.
We investigate the four-dimensional origin of the free
fields and their relation to the physical $R$-filtration.
We further uncover a common structure in the vacuum
supercharacters of these algebras, which we conjecture
to be finite linear combinations of Dedekind eta
quotients. Their modular properties provide further
evidence for non-rationality.}
\begin{document}
\maketitle

\section{Introduction and summary}

One of the remarkable features of four-dimensional $\mathcal N=2$
superconformal field theories (SCFTs) is the existence of protected
subsectors of local operators whose correlation functions can be
computed exactly, even when the underlying theory is strongly
coupled. A particularly rich example is furnished by the Schur
sector. As shown in~\cite{Beem:2013sza}, the Schur operators of
any such theory can be organized into a two-dimensional vertex
operator algebra (VOA), whose meromorphic correlation functions
capture a protected subsector of the four-dimensional correlation
functions.

Among the Schur operators are the Higgs branch operators,
whose vacuum expectation values parametrize the Higgs
branch of the four-dimensional theory. These operators
form a chiral ring, known as the Higgs branch chiral
ring~\cite{Beem:2013sza}. In fact, the relation between the Higgs branch and the
associated VOA appears to be considerably deeper.
According to a conjecture of~\cite{Beem:2017ooy}, the
Higgs branch of a four-dimensional $\mathcal N=2$ SCFT
$\mathcal T$ can be recovered from its associated VOA
$\mathcal V[\mathcal T]$ as its associated
variety~\cite{Arakawa:2010dtu,Arakawa:2017aon},
\begin{equation}\label{eq:intro-HB}
    \mathcal M_H[\mathcal T]\cong X_{\mathcal V[\mathcal T]}~.
\end{equation}
In this paper we are interested in the rather special
situation in which the Higgs branch consists of a single
point. We refer to such theories as \textit{Higgsless}.

As discussed in~\cite{Chen:PaperI}, the VOAs associated with
Higgsless theories are expected to be \textit{strongly finite}.\footnote{For a strongly finitely generated VOA, the condition
that the associated variety be a point is equivalent to
$C_2$-cofiniteness~\cite{Arakawa:2010dtu}.}
Such VOAs have only finitely many inequivalent simple modules~\cite{Zhu:1996gaq,GaberdielNeitzke,Miyamoto:2002ar},
although their representation categories need not be
semisimple~\cite{GaberdielReview,Creutzig:2013hma,Creutzig:2016fms}. While many Higgsless
Argyres--Douglas theories~\cite{Argyres:1995jj,Xie:2012hs} give rise to strongly rational
VOAs~\cite{Cordova:2015nma,Xie:2016evu,Song:2017oew,Xie:2019vzr},
the
situation appears to be quite different for theories admitting
a Lagrangian description. Motivated in part by the modular
properties of their Schur indices, we conjectured
in~\cite{Chen:PaperI} that the VOAs associated with Higgsless
$\mathcal N=2$ superconformal Lagrangian gauge theories are
strongly finite and non-rational. Relatively few families of such VOAs are known. Examples include the triplet algebras~\cite{Kausch:1990vg,GaberdielKausch,Adamovic:2007er},
the symplectic fermion algebras~\cite{Kausch:2000fu,Abe:SF}
and, more recently, the lisse minimal $\mathcal W$-algebras
of type $D$ at non-negative integral levels~\cite{ArakawaMoreauJoseph,ArakawaCreutzigKawasetsuLisse,ArakawaEtAlLogD}.

In~\cite{Chen:PaperI}, starting from the classification of
superconformal gauge theories by Bhardwaj and
Tachikawa~\cite{Bhardwaj:2013qia}, we showed that every
interacting Higgsless Lagrangian SCFT must be one of the
theories listed in Table~\ref{menu}, up to dualities.
The completeness of this list was independently verified
in the proof assistant Lean~\cite{Chen:Lean}.

In the opposite direction, we had established that all
but one of the theories on the list are Higgsless.
In Section~\ref{sec:higgslessness}, we give a uniform
argument for all of them, resolving the remaining case of
$\USp(8)\times\SO(6)$. The key observation is that
hypermultiplet expectation values need not break the
gauge group completely. This suggests refining the familiar
necessary condition $n_h\leq n_v$ by counting the fields
neutral under each potentially unbroken torus of the
gauge group. Remarkably, this refinement gives a necessary
and sufficient criterion for Higgslessness which applies
also to nonconformal Lagrangian theories.
We have formalized both the criterion and its application
to entries (i)--(vi) of Table~\ref{menu} in Lean~\cite{HiggslessLean}.

In this paper, we study the VOAs associated with these
Higgsless Lagrangian SCFTs.\footnote{Non-rational VOAs can also arise from Higgsless
non-Lagrangian SCFTs. For instance, the VOA associated
with the $IV^*_{Q=1}$ theory was conjectured to be the
doublet algebra $\mathcal A(4)$ in~\cite{Deb:2025cqr}
(see also~\cite{Jiang:2026nby}).}
For a Lagrangian theory, the SCFT/VOA correspondence
provides a uniform prescription for constructing the VOA
by BRST reduction of a system of free
fields~\cite{Beem:2013sza,Beem:2025guj}. Extracting an
explicit description of the resulting algebra from its
definition in cohomology is, however, a considerably more
difficult problem. In particular, we would like to determine
a set of strong generators, their operator product expansions
(OPEs) and the relations among them.

A recurring theme of this paper will be the existence of
alternative free-field realizations involving considerably
fewer elementary fields than the original BRST construction.
Remarkably, all the free-field realizations we propose
involve only fermions. This seems rather natural in view
of the expected $C_2$-cofiniteness of the associated VOAs.
Indeed, a system of finitely many free fermions is itself
$C_2$-cofinite.
We will use these realizations both to identify the VOAs
and to study the four-dimensional quantum numbers of Schur
operators. We will also explore the extent to which the
appearance of these free fields can be understood directly
from the four-dimensional Lagrangian.

\paragraph{Overview of the vertex algebras.}

The list of interacting Higgsless Lagrangian theories obtained
in~\cite[Table~2]{Chen:PaperI} is remarkably short. It consists
of a single infinite family of orthosymplectic quivers of type
$D_n$ with even $n\geq4$, two exceptional quivers of type
$E_7$ and $E_8$, and three sporadic
theories with more general matter representations.\footnote{Interestingly, a very similar classification was obtained in~\cite{Zhong:2026trivial}
of orthosymplectic quivers in the context of
three-dimensional $\mathcal N=4$ theories with a trivial
Higgs branch
(see also~\cite{Zhong:2024rankzero}).}

Our results and conjectures are summarized in Table~\ref{menu}.
Following~\cite{Chen:PaperI}, we use the notation
\begin{equation}
    K_p(\mathfrak g)=W_{\sqrt p P(\mathfrak g)}
\end{equation}
for the extension of the higher-rank triplet
algebra~\cite{Feigin:2010xv} to the weight lattice
$P(\mathfrak g)$ of a simply laced Lie algebra
$\mathfrak g$~\cite{2020arXiv200502631A,2020arXiv200405769S,2021arXiv210500638S}.
These algebras admit a free-field realization as the common
kernel of a set of screening operators acting on a lattice VOA. The simplest example is already furnished by a free
vector multiplet, whose associated VOA consists of a
single pair of symplectic fermions~\cite{Beem:2013sza}.
We denote the VOA of $m$ such pairs by $\SF_m$.
In particular, $\SF_1$ is precisely the doublet algebra
$\mathcal A(2)=K_2(A_1)$, whose even subalgebra is the
$c=-2$ triplet algebra~\cite{GaberdielKauschLocal,Kausch:2000fu,Abe:SF}.

\begin{table}[t]
\centering\small
\renewcommand{\arraystretch}{1.25}
\begin{tabular}{|c|l|c|l|}\hline
Ref.~\cite{Chen:PaperI} & Theory & $c_{\rm 2d}$ & VOA \\ \hline
--- & Free vector multiplet & $-2$ & $K_2(A_1)=\SF_1$\\ \hline
(i) & $\USp(4)+\tfrac12\,\rep{16}$ & $-28$
 & See Section~\ref{sec:usp4free}\\
(ii) & $\SU(3)\times\SU(2)+\tfrac12(\rep8,\rep2)$ & $-30$
 & $K_3(A_2)$\\
(iii) & $E_7$ & $-1190$ & $K_2(E_7)$\\
(iv) & $E_8$ & $-3712$ & $K_2(E_8)$\\
(v) & $D_n$, $n\geq4$ even & $-n^2(2n-3)$ & $K_2(D_n)$\\
(vi) & $\USp(8)\times\SO(6)+\tfrac12(\rep{48},\rep1)
       +\tfrac12(\rep8,\rep6)$ & $-150$
 & See Section~\ref{sec:vi-free}\\ \hline
\end{tabular}
\caption{Higgsless Lagrangian theories and their associated
VOAs. For the interacting theories, we follow the numbering
of Table~2 of~\cite{Chen:PaperI}.}
\label{menu}
\end{table}

\begin{figure}[tb]
\centering
\begin{tikzpicture}[
  font=\small,
  semithick,
  node distance=4mm,
  every node/.style={inner sep=1.5pt},
  so/.style={node contents={$\mathrm{SO}(#1)$}},
  sp/.style={node contents={$\mathrm{USp}(#1)$}}
]

\node (a) at (0,0) [so=4];
\node[left=3mm of a] {$D_{2k}$};
\node (b) [right=of a,sp=4];
\node (c) [right=of b] {$\cdots$};
\node (d) [right=of c,so=m];
\node (e) [right=of d,sp=m];
\node (f) [above right=0mm and 5mm of e,so=2k];
\node (g) [below right=0mm and 5mm of e,so=2k];

\draw (a)--(b)--(c)--(d)--(e)
      (e.east)--(f.west)
      (e.east)--(g.west);

\foreach \yy/\rk/\qa/\qb/\qc/\qd/\qe/\qf/\qg in
  {-1.90/7/4/12/16/14/8/6/10,
   -3.60/8/8/20/28/24/16/12/16}{

  \node (a) at (0,\yy) [sp=\qa];
  \node[left=3mm of a] {$E_{\rk}$};
  \node (b) [right=of a,so=\qb];
  \node (c) [right=of b,sp=\qc];
  \node (d) [right=of c,so=\qd];
  \node (e) [right=of d,sp=\qe];
  \node (f) [right=of e,so=\qf];
  \node (g) [above=3mm of c,so=\qg];

  \draw (a)--(b)--(c)--(d)--(e)--(f)
        (c)--(g);

  \ifnum\rk=8\relax
    \node (h) [right=of f,sp=4];
    \draw (f)--(h);
  \fi
}
\end{tikzpicture}

\caption{The orthosymplectic quivers of~\cite{Chen:PaperI}.
Each edge represents a bifundamental half-hypermultiplet.
For $D_{2k}$, the long arm consists of one pair
$\mathrm{SO}(M)\!-\!\mathrm{USp}(M)$ for each
$M=4,8,\ldots,m$, where $m=4k-4$.
For $D_4$ there is just one such pair.}
\label{fig:quivers}
\end{figure}
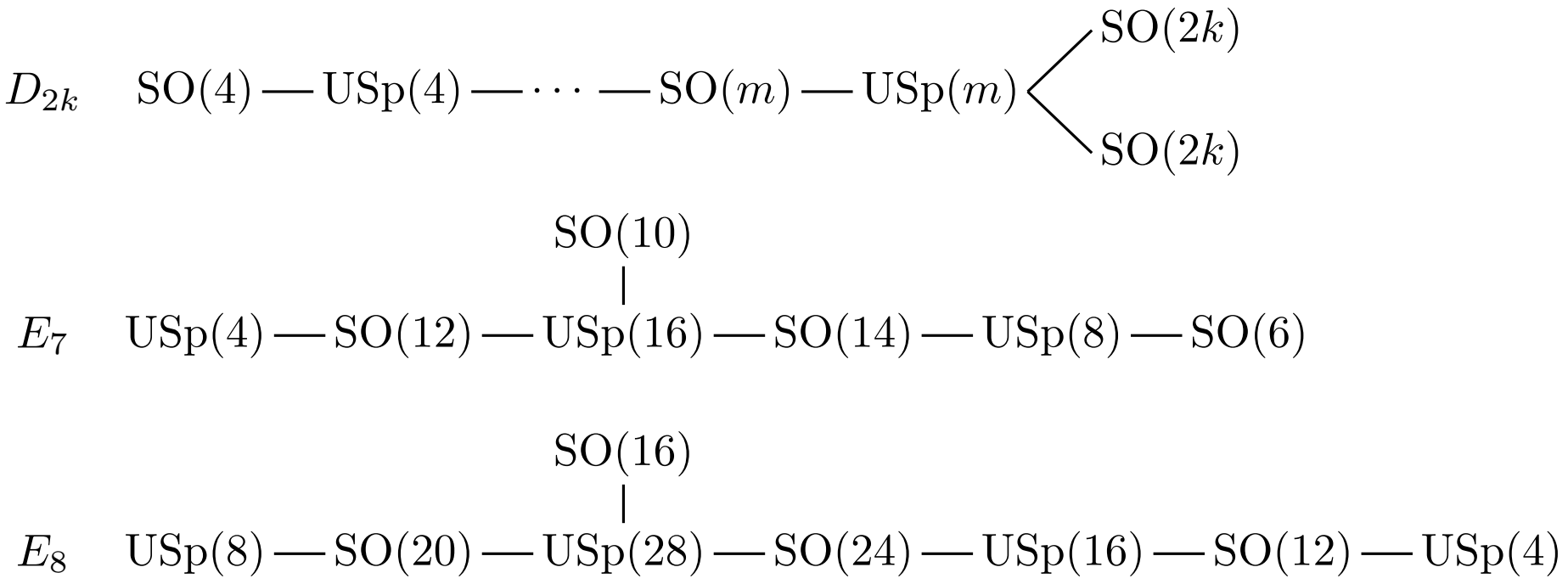

A particularly striking feature of the proposed identification
for the orthosymplectic quivers is that the same Dynkin diagram
that specifies the four-dimensional gauge theory also determines
the lattice and the screening operators of the associated VOA,
\begin{equation}\label{identifications}
    \mathcal V[\mathcal T_{\mathfrak g}]
    \cong K_2(\mathfrak g)~,
    \qquad
    \mathfrak g=D_n\ (n\geq4\ \text{even}),\ E_7,\ E_8~.
\end{equation}
Interestingly, the sporadic $\SU(3)\times\SU(2)$ theory
also fits into this family of vertex algebras, with
$\mathfrak g=A_2$ and $p=3$. For the remaining two
sporadic theories, we propose realizations of their VOAs
as subalgebras of the free fermion systems listed in
Table~\ref{menu}.

\paragraph{From the low-lying spectrum to the full VOA.}

A remarkably small amount of information about the Schur
spectrum can suffice to determine the associated VOA.
In~\cite{Chen:PaperI} we proposed a set of strong generators
for each of the $\SU(3)\times\SU(2)$ and $\USp(4)$ theories
and determined their singular OPEs by imposing the Jacobi
identities.\footnote{For the use of Jacobi identities in the
construction of $\mathcal W$-algebras, see, for example,
\cite{Blumenhagen:1990jv,Bouwknegt:1992wg,Thielemans:1994er}.}
An important assumption in that analysis was the
completeness of the proposed set of strong generators.
Here we show that this assumption can be dispensed with.

Our starting point is a direct computation of the BRST
cohomology through conformal weights five and six in the
$\SU(3)\times\SU(2)$ and $\USp(4)$ theories, respectively.
Knowledge of the spectrum through these weights, together
with associativity, suffices to determine the singular OPEs
of the proposed generators. We then use these OPEs to show
that no additional strong generators are required at
higher conformal weights.

Indeed, let $\mathcal U$ be the vertex subalgebra generated
by the proposed fields. If $\mathcal U$ were a proper
subalgebra of the full VOA $\mathcal V$, the quotient
$\mathcal V/\mathcal U$ would furnish a $\mathcal U$-module
of strictly positive lowest conformal weight. We show that
the OPEs, supplemented in the $\USp(4)$ case by a null
relation at weight six, exclude such a module. It would
be interesting to understand how generally this strategy
can be applied to VOAs associated with four-dimensional
SCFTs.

The remaining sporadic theory, with gauge group
$\USp(8)\times\SO(6)$, exhibits a curious similarity with
the $\SU(3)\times\SU(2)$ theory. In both examples we find
seven bosonic Virasoro primaries whose three-point functions
give the cross product on the imaginary octonions
(see, e.g.,~\cite{Baez:Octonions,Springer:Octonions} for background).
In the $\USp(8)\times\SO(6)$ theory, however, their singular
OPEs contain additional Virasoro primaries. We propose a
free-field realization with $33$ candidate strong generators
and provide evidence for it by comparing the spectrum and
OPE coefficients with those obtained from the gauge theory.
We also propose a closed-form expression for the Schur
index and study its modular properties.

An interesting feature common to all these theories
emerges from the modular properties of their vacuum
supercharacters. In~\cite{Chen:PaperI}, we established
the non-rationality of the VOAs associated with the
$\USp(4)$ and $\SU(3)\times\SU(2)$ theories by studying
the modular transformations of their vacuum
supercharacters. Here we extend this analysis to the
remaining sporadic theory and the orthosymplectic quivers.
In all cases for which we obtain explicit closed-form
expressions, the proposed vacuum supercharacters are
finite linear combinations of Dedekind eta quotients
of different modular weights. Their modular $S$-transforms
contain logarithms, ruling out rationality under the
assumptions of $C_2$-cofiniteness and the validity of
the proposed character formulas. Remarkably, the highest
power of $\log q$ coincides with the rank of the
four-dimensional gauge group.

For the orthosymplectic quivers, we provide further
evidence for the identifications~\eqref{identifications}
proposed in~\cite{Chen:PaperI}. In addition to comparing
the Schur indices with the proposed vacuum characters,
we match a normalized OPE coefficient involving the
vector and the two chiral spinors of $\mathfrak{so}(2n)$
for the entire $D_n$ family. Interestingly, its absolute
square is given by the inverse of the $(n-1)$-th Catalan
number. For the $D_4$ quiver, we go further and match
all three- and four-point functions of the twenty-six
Virasoro primaries of conformal weight four. In particular,
we find that these correlation functions are invariant
under the action of $F_4$, as predicted by the screening
construction.

\paragraph{The four-dimensional $R$-filtration.}

In addition to identifying the VOAs, we would like to
recover the four-dimensional quantum numbers of their
operators. Of particular interest to us is the $\SU(2)_R$
weight, which defines a filtration of the VOA~
\cite{Beem:2017ooy,ArabiArdehali:2025fad}. Even when the
$R$-weights of the strong generators are known, determining
those of their normal-ordered products is a nontrivial
problem. In the examples studied below, we use the
free-field realizations, together with the Macdonald index
and the OPEs, to investigate the physical $R$-filtration.\footnote{
For the use of the Kazhdan filtration to compute the Macdonald
index of Argyres--Douglas theories, see~\cite{XieYanSchurW}.
See also~\cite{Kang:2025zub,Kang:2026nge}
for a complementary algebro-geometric approach to
recovering the Macdonald index.}

The Macdonald index~\cite{Gadde:2011uv} provides a useful
independent constraint on this prescription~\cite{Song:2016yfd,Bonetti:2018fqz,Beem:2019tfp}.
However, cancellations between bosonic and fermionic
states can complicate the comparison. For the three
sporadic theories, we therefore compute the physical
$R$-filtration directly in BRST cohomology, keeping track
of bosonic and fermionic states separately. We find
agreement with the proposed prescription through $h=8$
for the $\SU(3)\times\SU(2)$ and $\USp(4)$ theories,
and through $h=7$ for the $\USp(8)\times\SO(6)$ theory.

More generally, it would be interesting to understand
to what extent the physical $R$-filtration can be
reconstructed from the VOA, its $\U(1)_r$ grading and
the conjugation inherited from four dimensions, without
recourse to the Macdonald index. For a proposal to
recover a special limit of the Macdonald index using
graded unitarity, see~\cite{Jiang:2026ffv}.
A more concrete open problem is to recover the
Macdonald index directly from our free-field
realizations by assigning appropriate $R$-weights
to the elementary free fields.

\paragraph{The origin of the free fields.}

For a large class of SCFTs, free-field realizations of the
associated VOAs can be understood from the low-energy
physics at a generic point of the Higgs
branch~\cite{Bonetti:2018fqz,Beem:2019tfp,Beem:2019snk,Beem:2021jnm,Beem:2024fom}.
In some examples, the free fields associated with the
geometry of the Higgs branch are supplemented by pairs
of symplectic fermions arising from unbroken abelian
vector multiplets. One of the questions raised
in~\cite{Chen:PaperI} was whether an analogous
prescription exists for Higgsless theories.

Although the Higgs branch of each of our theories is a
point, the complex moment map equations admit nonzero
solutions. These solutions lie on unstable gauge orbits
and are all identified with the origin upon taking the
quotient~\cite{Luty:1995sd}. We will see that the
stabilizers of suitable solutions nevertheless retain
information about the number and conformal weights of
the free fermions entering our realizations.
It is tempting to draw a parallel between these
stabilizers and the unbroken gauge symmetries in the
examples above, even though the nonzero solutions
considered here do not correspond to physical vacua.

The role of the stabilizer is particularly clear in the
$\USp(8)\times\SO(6)$ theory. Both
$bc_4\otimes\SF_2$ and $bc_3\otimes bc_3\otimes\SF_1$
have the correct central charge and number of fermion
pairs. Examining the BRST complex near a suitable unstable
gauge orbit singles out the former, which we use to
construct our proposed free-field realization.

\paragraph{Outlook.}

Several questions remain open. Perhaps the most immediate
one is to establish the remaining conjectural identifications
in Table~\ref{menu}. In particular, it would be interesting
to find a uniform argument for strong generation in all our
examples.
We would also like to establish $C_2$-cofiniteness
and non-rationality for the entire list, thereby proving
the conjecture of~\cite{Chen:PaperI}. While the modular properties of the proposed vacuum
supercharacters provide strong evidence for non-rationality,
it would be interesting to establish it directly by
constructing indecomposable modules on which the Virasoro
zero mode acts non-diagonalizably
(see, e.g.,~\cite{GaberdielKausch,Creutzig:2013hma}).

It would also be interesting to understand whether the
physical $R$-filtration admits a simple description in
terms of the elementary free fields, as
in~\cite{Bonetti:2018fqz,Beem:2019tfp,Beem:2024fom}.
In these constructions, the choice of free fields is
guided by the low-energy physics on an open patch of
the Higgs branch. In our examples the Higgs branch is
a point, but the Hall--Littlewood chiral ring~
\cite{Beem:2013sza} can nevertheless be nontrivial,
as is already apparent from the Hall--Littlewood
indices computed in~\cite{Chen:PaperI}. It is tempting
to speculate that the Hall--Littlewood chiral ring
plays an analogous role in determining the free-field
realizations of Higgsless theories.

Finally, can one organize the list in Table~\ref{menu}
purely from the point of view of vertex algebras?
As observed in~\cite{Chen:PaperI}, the sporadic
$\SU(3)\times\SU(2)$ theory and the orthosymplectic quivers
appear to fit into the same family of vertex algebras
$K_p(\mathfrak g)$. Do the other two sporadic theories
admit a similar description?

Another intriguing feature of these theories is the
simplicity of their proposed vacuum supercharacters,
which can be expressed in terms of Dedekind eta functions.
It would be interesting to understand the origin of
this common structure and, in particular, why the
highest power of $\log q$ appearing in their modular
$S$-transforms saturates the bound set by the rank
of the gauge group~\cite{ArabiArdehali:2023bpq}.

\paragraph{Outline.}

In Section~\ref{sec:higgslessness} we derive the criterion
for Higgslessness and apply it to the theories in
Table~\ref{menu}. In Section~\ref{indexconv} we review the
BRST construction, its relation to the Macdonald index and
the free-field realizations relevant to our examples.
In Section~\ref{unstableorbits} we explore the origin of
the free fields by studying unstable gauge orbits.
Sections~\ref{sec:p2su3su2},~\ref{sec:usp4} and~\ref{sec:vi}
are devoted to the three sporadic theories. We turn to the
orthosymplectic quivers in Section~\ref{quivers} and study
the $D_4$ quiver in greater detail in Section~\ref{d4}.

\paragraph{Note added.}
While completing this manuscript, we became aware of independent work~\cite{Jiang:toappear} that partially overlaps with ours. We thank the author for agreeing to coordinate our submissions.

\section{A criterion for Higgslessness}\label{sec:higgslessness}
In~\cite{Chen:PaperI} we used the simple observation that a
Higgsless theory must have $n_h\leq n_v$. Since part of the
gauge group may remain unbroken, this condition is not
sufficient. The idea is to refine this counting argument
by considering the fields neutral under each possible
unbroken torus. If a nonzero supersymmetric vacuum exists,
the Higgs mechanism implies that, for some such torus,
there must be more neutral hypermultiplets than neutral
gauge generators that can be Higgsed. Conversely, we show
by a simple variational argument that such an excess
guarantees the existence of a nonzero supersymmetric
vacuum. This reduces the question of Higgslessness to a
finite counting problem involving only the weights of
the matter and adjoint representations.

The criterion, its applications to the six interacting
entries of Table~\ref{menu} and the quiver classification
of Section~\ref{sec:torusquivers} have been formalized
in Lean~\cite{HiggslessLean}. This complements the Lean
formalization of~\cite{Chen:PaperI}, which established
the completeness of the list~\cite{Chen:Lean}.

Related counting arguments, based on decomposing the matter and adjoint representations under possible unbroken gauge subgroups, have been used to study partial Higgsing and the associated Hasse diagrams \cite{Hanany:2026vmr,Bourget:2019aer,Cabrera:2019dob}. Here we show that, to determine whether a nontrivial Higgs branch exists, it suffices to count the fields neutral under tori.

\subsection{Counting neutral multiplets}\label{sec:torustest}

Let $G$ be a compact gauge group and $V$ the quaternionic
representation of the hypermultiplets. We work at zero masses
and Fayet--Iliopoulos parameters. Since $G$ fixes the origin,
the space of F- and D-flat configurations modulo $G$ is a
point precisely when the only solution is the origin.

Let $T\subseteq G$ be a torus, so that $T\simeq \U(1)^r$ for some $0\leq r\leq \operatorname{rank}G$. We denote by $n_h^0(T)$ and $n_v^0(T)$ the numbers of hypermultiplets and vector multiplets neutral under $T$, respectively. Explicitly,
\begin{equation}
 n_h^0(T)=\dim_{\mathbb H} V^T~,\qquad
 n_v^0(T)=\dim Z_G(T)~,
\end{equation}
where $V^T$ is the space of fields fixed by $T$ and $Z_G(T)$
is the subgroup commuting with $T$. As usual, a neutral
component of a half-hypermultiplet contributes $1/2$ to $n_h^0$.

\smallskip\noindent\textbf{Theorem \thesection.1.}
\emph{The reduced Higgs branch is a point if and only if}
\begin{equation}\label{eq:torustest}
 \quad e(T)\equiv n_h^0(T)-n_v^0(T)+r\leq0
 \qquad\text{for every torus }T\subseteq G~. \quad
\end{equation}

The trivial torus gives back $n_h\leq n_v$. To see what the
other tori detect, consider $\mathcal N=4$ $\SU(2)$ super
Yang--Mills theory, viewed as an $\mathcal N=2$ gauge theory
with one full adjoint hypermultiplet. Here $n_h=n_v=3$.
Under the Cartan $\U(1)$, one hypermultiplet and one vector
multiplet are neutral, so $e(\U(1))=1$. Indeed, the adjoint
hypermultiplet can acquire a nonzero expectation value along
the Cartan. 

The same phenomenon occurs even when $n_h<n_v$.
Consider the genus-two class $\mathcal S$ theory of type
$A_1$, realized as an $\SU(2)^3$ gauge theory with one
full trifundamental hypermultiplet. Here $n_h=8$ and
$n_v=9$. Denoting the three Cartan generators by
$H_1,H_2,H_3$, consider the torus $T=\U(1)^2$ generated
by $H_1-H_2$ and $H_2-H_3$. Of the eight weights
$(\pm1,\pm1,\pm1)$ of the trifundamental, only
$(1,1,1)$ and $(-1,-1,-1)$ are neutral under $T$.
Since none of the roots is neutral under $T$, only the
three Cartan generators contribute to $n_v^0$, giving
\begin{equation}
 e(T)=2-3+2=1~.
\end{equation}
Indeed, this theory has a Higgs branch
$\mathbb C^2/\mathbb Z_4$. Notice that in this example neither the trivial torus
nor the maximal torus detects the Higgs branch.
It is essential to consider proper subtori.

\paragraph{The Higgs mechanism.}
Suppose that $x\neq0$ solves the F- and D-term equations.
Choose $T$ to be a maximal torus of the unbroken gauge group
at $x$. Of the $n_v^0$ neutral gauge generators, precisely
$r$ remain unbroken. Each of the other $n_v^0-r$ generators
absorbs a neutral hypermultiplet. At least one neutral
hypermultiplet must be left over, since rescaling $x$ gives
a flat direction. Thus $e(T)\geq1$.

One can see this directly from the moment maps. Write
$I,J,K$ for the three complex structures on $V$ and $a x$
for the infinitesimal action of a gauge generator $a$.
Up to an overall normalization the three moment maps are
\begin{equation}\label{eq:torusmu}
 \mu_R(x)(a)=\langle Rx,a x\rangle~,\qquad R=I,J,K~,
\end{equation}
where $\langle\cdot,\cdot\rangle$ denotes the real inner
product on $V$. Let $\mathfrak l$ be
the Lie algebra of $Z_G(T)$. The space
$U=\mathbb R x+\mathfrak l x$ lies in $V^T$ and has real
dimension $1+n_v^0-r$. The moment equations imply that
$U,IU,JU,KU$ are mutually orthogonal. Indeed,
$2\langle R a x,b x\rangle=-\mu_R(x)([a,b])=0$.
This gives the claimed bound on $n_h^0$.\footnote{For a
related counting argument in a particular representation,
see the moment-map calculation in
\href{https://github.com/openai/math/tree/231fff3d84657fd4e36282e32c099d048bbe6b68/lean/OAI/Yamabe/MomentMap}{OpenAI's Lean formalization},
in particular \texttt{RepresentationWeights.lean} and
\texttt{StabilizerNonvanishing.lean}.}

\paragraph{The converse.}
Suppose now that $e(T)>0$ for some $T$. Let us turn on
expectation values only for hypermultiplets neutral under $T$.
The F- and D-term equations associated with gauge generators
charged under $T$ are then automatically satisfied by charge
conservation. Moreover, the generators of $T$ act trivially
on these fields. We are thus left with an effective gauge
group $Z_G(T)/T$, with more hypermultiplets than vector
multiplets.

To see why this guarantees a nonzero supersymmetric vacuum,
consider the scalar potential $F(x)=\|\mu(x)\|^2$, where the
norm sums over all three moment maps. Since the potential is
homogeneous, we may restrict to configurations of unit norm
in $V^T$. Let $x$ be a minimum on this unit sphere and write
$m=F(x)$. The infinitesimal gauge transformations of $x$
span at most $n_v^0-r$ quaternionic directions. Since we have
more neutral hypermultiplets than this, we can choose a unit
vector $y\in V^T$ orthogonal to the quaternionic span of
$\mathfrak l x$.

Let us now perturb $x$ along the four real scalar directions
of this hypermultiplet, $x+t z$, with $z=y,Iy,Jy,Ky$ and
$t$ real. By construction, the moment maps receive no
correction at linear order in $t$. Indeed, for
$a\in\mathfrak l$, the cross term in~\eqref{eq:torusmu}
is $-2t\langle z,Rax\rangle=0$. Thus
$\mu(x+t z)=\mu(x)+t^2\mu(z)$. The three moment maps form
a triplet under $\SU(2)_R$. In particular, acting on $y$
by $I$ preserves the first moment map and reverses the
signs of the other two, and similarly for $J$ and $K$.
Consequently, $\sum_z\mu(z)=0$, so that the quadratic
correction to the scalar potential vanishes upon averaging
over the four perturbations. Averaging also over both signs
of $t$, we find
\begin{equation}
 m+t^4 F(y)=\frac18\sum_{z,\,\pm} F(x\pm t z)
 \ \geq\ \frac m8\sum_{z,\,\pm}\|x\pm t z\|^4
 \ \geq\ m(1+t^2)^2~.
\end{equation}
Here we used $F(v)\geq m\|v\|^4$ by homogeneity and the fact
that the average of $\|x\pm t z\|^2$ is $1+t^2$.
Comparing the terms of order $t^2$ forces $m=0$. We have
therefore found a nonzero field configuration with vanishing
scalar potential, as claimed.

\paragraph{A finite test.}
Although there are infinitely many choices of $T$, only
finitely many need to be considered. By a gauge transformation,
we may take $T$ to lie in a fixed maximal torus of $G$.
For any such $T$, consider all hypermultiplet components
neutral under it. We can enlarge $T$ to the largest torus
under which these components remain neutral. This leaves
$n_h^0$ unchanged, while some previously neutral vector
multiplets may become charged. Thus $n_v^0$ can only
decrease and $r$ can only increase, so $e(T)$ cannot
decrease.

In practice, each matter weight defines a hyperplane in
the Cartan subalgebra on which the corresponding field is
neutral. It therefore suffices to consider all intersections
of these hyperplanes, including the full Cartan.\footnote{The Lean formalization equivalently tests all
abelian subalgebras $\mathfrak t\subseteq\mathfrak g$.
Indeed, $T=\overline{\exp(\mathfrak t)}$ is a torus
with the same neutral matter and vector multiplets and
$\dim T\geq\dim\mathfrak t$.}
At each intersection, $n_v^0$ is the rank of $G$ plus the
number of roots that vanish there, counting both signs.

\subsection{The three sporadic theories}\label{vihiggs}

For the three sporadic theories of Table~\ref{menu}, the
Lean proofs bound $e(T)$ directly using weight multiplicities.
We summarize the results in Table~\ref{tab:sporadic-torus}.

\begin{table}[t]
\centering
\begin{tabular}{|l|rrrr|}
\hline
Gauge group & $n_h$ & $n_v$ & Intersections & $\max_T e(T)$\\
\hline
$\USp(4)$ & 8 & 10 & 8 & 0\\
$\SU(3)\times\SU(2)$ & 8 & 11 & 24 & 0\\
$\USp(8)\times\SO(6)$ & 48 & 51 & $150\,345$ & 0\\
\hline
\end{tabular}
\caption{The Higgslessness criterion applied to the three
sporadic theories. The fourth column gives the number of
distinct intersections of matter-weight hyperplanes before
identifying those related by symmetries.}
\label{tab:sporadic-torus}
\end{table}

The first two rows recover the results of~\cite{Chen:PaperI}.
The last settles the case left open
in~\cite{Chen:PaperI}. In particular, although
the Hall--Littlewood index of the $\USp(8)\times\SO(6)$
theory is $1+2t^5$, its reduced Higgs branch is a point.

Let us illustrate the count in this last example.
The two half-hypermultiplets transform in $(\rep8,\rep6)$
and $(\rep{48},\rep1)$, where $\rep{48}$ is the traceless
third exterior power of the $\rep8$. Write the charges of
the two defining representations under $T$ as
$\pm x_1,\ldots,\pm x_4$ and $\pm y_1,\ldots,\pm y_3$.
Order the charges using a generic generator of $T$, choosing
the nonnegative member of each pair. Let $z$ be the number of $x_i$ that vanish and $u$ the number of $y_j$ that vanish. Denote the multiplicities of
each positive charge $\lambda$ in the two lists by
$m_\lambda$ and $n_\lambda$, respectively.

The zero charges give a factor $\USp(2z)\times\SO(2u)$
in the centralizer, while each positive charge gives
$\U(m_\lambda)\times\U(n_\lambda)$. Thus
\begin{equation}\label{eq:vi-nv}
 n_v^0=z(2z+1)+u(2u-1)+
 \sum_\lambda(m_\lambda^2+n_\lambda^2)~.
\end{equation}
The bifundamental contributes $2zu+\sum_\lambda m_\lambda n_\lambda$
by pairing opposite charges. The $\rep{48}$ has weights
$\pm x_i$ with multiplicity two and
$\pm x_i\pm x_j\pm x_k$ for $i<j<k$. A triple contributes
four neutral hypermultiplets if all three charges vanish,
two if one vanishes and the other two coincide, and one if
all are positive and the largest is the sum of the other two.
Writing $N$ for the number of triples of the last kind, we find
\begin{equation}\label{eq:vi-nh}
 n_h^0=2zu+\sum_\lambda m_\lambda n_\lambda
 +2z+4\binom z3+2z\sum_\lambda\binom{m_\lambda}2+N~.
\end{equation}
For example, take $x=(1,1,2,3)$ and $y=(1,2,3)$ for a single
$\U(1)$. There are three triples of the last kind, and
$n_h^0=7$, $n_v^0=9$, giving $e(T)=-1$.

\subsection{Orthosymplectic quivers}\label{sec:torusquivers}

Consider a finite quiver with gauge nodes $\USp(2r_i)$ and
$\SO(2r_i)$ and one bifundamental half-hypermultiplet in the
defining representations per edge. Each edge joins a
symplectic node to an orthogonal node. We write $i\sim j$
if nodes $i$ and $j$ are connected by an edge, and set
$s_i=-1$ at symplectic nodes and $s_i=+1$ at orthogonal
nodes. For an integer vector $b=(b_i)$ assigning an integer
to each node, define
\begin{equation}
 Q(b)=\sum_i b_i^2-\sum_{i\sim j} b_i b_j~,\qquad
 S(b)=\sum_i s_i b_i~,
\end{equation}
where each edge is counted once, including multiplicities.
The criterion~\eqref{eq:torustest} takes a particularly
simple form. The theory is Higgsless if and only if, for
every nonzero integer vector $b$ with $0\leq b_i\leq r_i$,
\begin{equation}\label{eq:quiver-test}
 \qquad Q(b)>0~,\qquad S(b)\leq 2Q(b)~.\qquad
\end{equation}

To see this, group the defining weights at each node into
opposite pairs as in the previous subsection. Let $a_i$
count pairs of zero charge and $m_{i\lambda}$ pairs of
charge $\pm\lambda$, with $\lambda$ running over the
distinct positive charges. Summing the contributions of
the bifundamental hypermultiplets and vector multiplets
gives
\begin{equation}
 e(T)=S(a)-2Q(a)+\dim T-\sum_\lambda Q(m_\lambda)~,
 \qquad m_\lambda=(m_{i\lambda})_i~.
\end{equation}
The distinct positive charges span the dual of the Lie
algebra of $T$, so there are at least $\dim T$ of them.
By the first inequality in~\eqref{eq:quiver-test}, each
$Q(m_\lambda)$ is at least one, while the second ensures
that $S(a)-2Q(a)\leq0$. Thus $e(T)\leq0$.

Conversely, assign $b_i$ pairs at each node a common nonzero
charge, giving every remaining pair its own independent
charge. The contributions of these independent charges
cancel between $\dim T$ and $\sum_\lambda Q(m_\lambda)$,
leaving $e(T)=1-Q(b)$. Assigning the $b_i$ pairs zero
charge instead gives $e(T)=S(b)-2Q(b)$. Thus both
inequalities are necessary.

For a connected quiver with $r_i\geq1$ at symplectic nodes
and $r_i\geq2$ at orthogonal nodes, we impose in addition
the conformal balance equations
\begin{equation}
 \sum_{j\sim i}r_j=2r_i-2s_i~,
\end{equation}
where the sum runs over all nodes adjacent to $i$, counted
with edge multiplicity. The solutions of~\eqref{eq:quiver-test}
subject to these balance equations are precisely the $D_n$
quivers with even $n\geq4$, $E_7$ and $E_8$, with the ranks
shown in Figure~\ref{fig:quivers}.

Let us briefly explain why Dynkin diagrams appear.
A cycle is excluded by setting $b_i=1$ on the cycle and
zero elsewhere, giving $Q(b)\leq0$. The quiver must
therefore be a tree. Summing the balance equations gives
\begin{equation}
 \sum_i(2-\deg i)(r_i-s_i)=0~,
\end{equation}
where $\deg i$ is the number of edges incident on node $i$.
Since $r_i-s_i>0$ at every node, the tree must contain
a vertex of degree at least three.

An affine Dynkin subdiagram is excluded whenever its
Dynkin marks fit within the ranks $r_i$, since taking
$b_i$ equal to these marks and zero elsewhere gives
$Q(b)=0$. In particular, affine $D$ diagrams exclude
vertices of degree four or higher and multiple trivalent
vertices, leaving a single trivalent vertex with three
arms. Sufficiently long arms in turn support the marks
of an affine $E$ diagram. Solving the balance equations
on the remaining diagrams and checking~\eqref{eq:quiver-test}
gives the list above.

\section{BRST cohomology, the Macdonald index and free-field realizations}
\label{indexconv}

In this section we develop the tools we will use to study
the VOAs associated with the theories in Table~\ref{menu}.
We begin by reviewing the BRST construction, which allows
us to determine the spectrum of Schur operators at low
conformal weights directly from the gauge theory.

We then turn to free-field realizations and their use in
recovering the four-dimensional $R$-weights of Schur
operators. Given the $R$-weights of a set of strong
generators, we explain how to assign $R$-weights to the
remaining operators and test the resulting prescription
against the Macdonald index.

We next review the construction of VOAs as kernels of
screening operators acting on a lattice VOA, and explain
how to determine the conformal weight at which a given
symmetry multiplet first appears. We also discuss the
fermionic free-field realizations and their relation to
the lattice description via bosonization.

Finally, we ask whether the choice of free fields can be
understood directly from the four-dimensional gauge theory.
Although the Higgs branch of each of our theories is a point,
the complex moment map equations admit nontrivial solutions.
We will see that, in several examples, expanding the BRST
charge around a suitable solution naturally suggests both
the number and the conformal weights of the free fermions.
\subsection{Relative BRST cohomology}

Consider an $\mathcal N=2$ superconformal gauge theory with semisimple
gauge group $G$ and half-hypermultiplets in a symplectic representation
$\mathcal R$. Following~\cite{Beem:2013sza}, we introduce
symplectic bosons $Q$ in $\mathcal R$ and fermionic ghosts $b,c$ in
the adjoint of $\mathfrak g=\operatorname{Lie}(G)$, with OPEs
\begin{equation*}
    Q^i(z)Q^j(w)\sim\frac{\Omega^{ij}}{z-w}~,\qquad
    b^A(z)c^B(w)\sim\frac{\delta^{AB}}{z-w}~.
\end{equation*}
Here $\Omega$ is the invariant symplectic pairing. Denoting the matter
and ghost currents by $J^A$ and $J^A_{\rm gh}$, respectively, we have
\begin{equation}\label{eq:brstcharge}
    Q_{\rm BRST}=\oint\frac{dz}{2\pi i}\,
    c^A(z)\left(J^A(z)+\tfrac12 J^A_{\rm gh}(z)\right)~.
\end{equation}
Conformality of the four-dimensional gauge theory ensures
that the matter current algebra has level $-2h^\vee$ for
each simple gauge factor, so that $Q_{\rm BRST}^2=0$~\cite{Beem:2013sza,Beem:2025guj}.

At zero gauge coupling, the Schur operators are gauge-invariant
combinations of $Q$, $b$, $\partial c$ and their derivatives.
The corresponding space of states is called the relative
BRST complex~\cite{Arakawa:2018egx,Beem:2025guj},
\begin{equation}\label{eq:relativecomplex}
    \mathcal C_{\rm rel}=
    \left(\operatorname{Sb}[\mathcal R]\otimes
    \SF_{\dim\mathfrak g}\right)^G~.
\end{equation}
Here $\operatorname{Sb}[\mathcal R]$ denotes the VOA of
symplectic bosons in the representation $\mathcal R$ and
$\SF_m$ denotes the VOA of $m$ pairs of symplectic fermions.
Indeed, for each generator of $\mathfrak g$, the fields
$b^A$ and $\partial c^A$ form a pair of symplectic
fermions~\cite{Kausch:2000fu,Beem:2013sza}.

Upon turning on the gauge coupling, some of the short
multiplets recombine into long multiplets~\cite{Dolan:2002zh,Beem:2013sza}. This recombination
is implemented by taking the cohomology of the BRST
charge~\cite{Beem:2013sza},
\begin{equation}\label{eq:relativebrst}
    \cV[\mathcal T]=\bigoplus_{g\in\mathbb Z}
    H^g(\mathcal C_{\rm rel},Q_{\rm BRST})~.
\end{equation}
Here $g$ is the ghost number, with $g(b)=-1$ and $g(c)=1$.
In particular, we retain the cohomology at all ghost numbers,
since $g$ is related to the four-dimensional $\U(1)_r$
charge by $g=-2r$ in our conventions
(see~\cite[eq.~(3.41)]{Beem:2013sza} for the identification
of the gauginos with $b$ and $\partial c$).

\begin{table}[t]
\centering
\renewcommand{\arraystretch}{1.35}
\begin{tabular}{|c|cccc|}
\hline
 & $Q$ & $b$ & $\partial c$ & $\partial$ \\ \hline
$h$     & $\frac12$ & $1$       & $1$        & $1$ \\
$R$     & $\frac12$ & $\frac12$ & $\frac12$  & $0$ \\
$r$     & $0$       & $\frac12$ & $-\frac12$ & $0$ \\
$p=R+r$ & $\frac12$ & $1$       & $0$        & $0$ \\
\hline
\end{tabular}
\caption{Quantum numbers of the elementary Schur letters and
the holomorphic derivative~\cite{Gadde:2011uv,Beem:2013sza}.}
\label{tab:schurletters}
\end{table}

Recall that $h=E-R=R+j_1+j_2$ and $r=j_2-j_1$ for Schur
operators. The quantum numbers of the elementary letters and
the holomorphic derivative are collected in
Table~\ref{tab:schurletters}.

The action of the BRST charge on the elementary fields is
\begin{equation}\label{eq:classicalbrst}
\begin{aligned}
    [Q_{\rm BRST},Q^i]
        &=c^A(T^A)^i{}_j Q^j~,\\
    \{Q_{\rm BRST},c^A\}
        &=\tfrac12 f^{ABC}c^B c^C~,\\
    \{Q_{\rm BRST},b^A\}
        &=\mu^A(Q)+f^{ABC}c^B b^C~,
\end{aligned}
\end{equation}
where $T^A$ are the generators of $\mathfrak g$ in the
representation $\mathcal R$, $f^{ABC}$ are the structure
constants defined by $[T^A,T^B]=f^{ABC}T^C$, and $\mu^A$
are the components of the complex moment map, normalized
such that $J^A=\mu^A(Q)$. Normal ordering is understood.
In particular, the last equation implements the familiar
F-term constraint of the four-dimensional gauge
theory~\cite{Tachikawa:2013kta,Beem:2013sza}.

We filter the relative complex $\mathcal C_{\rm rel}$ by the
total $p$ of the elementary letters in Table~\ref{tab:schurletters}.
The step of index $p$ is spanned by monomials of total degree
at most $p$. Since the BRST current has degree one and each
Wick contraction lowers the degree by one, $Q_{\rm BRST}$
preserves this filtration. Its action on the associated graded,
which we denote by $d$, comes entirely from single contractions~\cite{Li:2004vpa,Beem:2025guj}.

The action of $d$ on gauge-invariant polynomials in
$Q,b,\partial c$ and their derivatives can therefore be
obtained directly from~\eqref{eq:classicalbrst} by treating
the fields as supercommuting variables and using the graded
Leibniz rule. Terms involving an undifferentiated $c$
cancel by gauge invariance.

To see why $d$ suffices for counting states, let $R_0$ be the sum of the $R$-weights of the letters, counting
each letter once irrespective of derivatives. Thus
\begin{equation}\label{eq:R0}
    R_0=p+\frac g2=\frac12(n_Q+n_b+n_{\partial c})~.
\end{equation}
Let $F^{\rm BRST}$ denote the filtration on BRST cohomology
induced by $R_0$. A cohomology class belongs to $F^{\rm BRST}_j$
if it admits a representative with $R_0\leq j$.
At fixed ghost number $g$, this is equivalent to requiring
$p\leq j-g/2$ for every monomial in the representative.
Thus the $p$-filtration on the complex gives rise to
$F^{\rm BRST}$ on cohomology after a shift of the index.

Since $d$ preserves $p$ and raises the ghost number by one,
it is precisely the part of $Q_{\rm BRST}$ that raises $R_0$
by $1/2$. A consequence of the Hodge-theoretic results of
Beem and Garner~\cite{Beem:2025guj} is that the cohomology
of $d$ computes the associated graded of the full BRST
cohomology,
\begin{equation}\label{eq:jetcohomology}
    H^g(\operatorname{gr}_p\mathcal C_{\rm rel},d)
    \cong
    \operatorname{gr}^{F^{\rm BRST}}_{p+g/2}
    H^g(\mathcal C_{\rm rel},Q_{\rm BRST})~.
\end{equation}
Thus, for the purpose of counting states, it suffices to
compute the cohomology of $d$. In the examples that follow, we will see how knowledge of the low-lying spectrum, together with associativity, allows us to constrain and, in some cases, completely determine the singular OPEs of the strong generators.

\subsection{The Macdonald index and the physical $R$-filtration}
\label{sec:compareR}

In addition to the BRST construction, we can obtain information
about the spectrum of Schur operators from the four-dimensional
superconformal index~\cite{Kinney:2005ej,Romelsberger:2005eg,Dolan:2008qi}. Of particular interest to us is the Macdonald index,
which counts Schur operators according to their conformal
weight $h$ and the combination $R+r$. In our conventions,
the Macdonald index is given by~\cite{Gadde:2011uv}
\begin{equation}\label{mac}
    \cI_{\rm Mac}(q,T)
    =\Tr_{\rm Schur}(-1)^F q^hT^{R+r}
    \equiv\sum_h q^h I_h(T)~.
\end{equation}
At $T=1$ we recover the Schur index~\cite{Gadde:2011ik,Gadde:2011uv}, which coincides with the
vacuum supercharacter of the associated VOA up to the Casimir
energy prefactor~\cite{Beem:2013sza}.

For a Lagrangian theory, summing over the elementary Schur
letters in Table~\ref{tab:schurletters} and their derivatives,
and projecting onto gauge singlets, we obtain
\begin{equation}\label{macgauge}
    \cI_{\rm Mac}(q,T)=\int[d\mu]\,{\rm PE}\left[
    \frac{q^{1/2}T^{1/2}\,\chi_{\rm hyp}-q(1+T)\chi_{\rm adj}}{1-q}
    \right]~,
\end{equation}
where $[d\mu]$ is the normalized Haar measure of the gauge
group and $\chi_{\rm hyp}$ and $\chi_{\rm adj}$ are the
characters of the matter and adjoint representations,
respectively.

While the $\U(1)_r$ charge defines a grading of the VOA, the
$\SU(2)_R$ weight defines a filtration. We denote this
filtration by $F$, with $F_j$ the span of the images of
Schur operators of $R$-weight at most $j$. The
$R$-filtration satisfies the following properties
~\cite{Beem:2017ooy,Bonetti:2018fqz,ArabiArdehali:2025fad},
\begin{equation}\label{bounds}
    \partial F_R\subseteq F_R~,\qquad
    (F_R F_{R'})\subseteq F_{R+R'}~,\qquad
    (F_R)_{(n)}F_{R'}\subseteq F_{R+R'-1}
    \quad(n\geq0)~.
\end{equation}
The stronger bound on the singular terms follows from the
fact that the channel of maximal $R$-weight can appear only
in the regular part of the OPE.

In the BRST description, each cohomology class admits
a unique harmonic representative, and the space of
harmonic representatives inherits the $R$-grading of
the original complex~\cite[Theorem~3.20 and
Remark~4.4]{Beem:2025guj}. Throughout this paper,
we take as a physical input the identification of
the induced filtration $F^{\rm BRST}$ with the
four-dimensional $R$-filtration $F$.

The Macdonald index can thus be expressed as a refined
vacuum supercharacter of the VOA
~\cite{Song:2016yfd,Bonetti:2018fqz,ArabiArdehali:2025fad},
\begin{equation}\label{eq:macphysical}
    \cI_{\rm Mac}(q,T)=\sum_{h,R,r}q^hT^{R+r}
    \operatorname{sdim}\operatorname{gr}^{F}_R\cV_{h,r}~,
\end{equation}
where $\cV_{h,r}$ denotes the subspace of conformal weight
$h$ and $\U(1)_r$ charge $r$.

Even when the $R$-weights of the strong generators are
known, there is no general prescription for determining
those of their composites~\cite{Song:2016yfd,ArabiArdehali:2025fad}.
In particular, the $R$-weight of a normal-ordered product
can be strictly smaller than the sum of the $R$-weights
of its constituents. In the examples studied below, we
will use the Macdonald index, together with the OPEs and
the free-field realizations, to investigate the
$R$-filtration of the associated VOAs.

Suppose we know the strong generators of the VOA and
their $R$-weights. A natural prescription for recovering
the $R$-filtration is to construct normal-ordered products
of the generators and their derivatives in increasing
order of the sum of their $R$-weights, retaining only
those which are linearly independent of the preceding
ones~\cite{Song:2016yfd}.

For the three sporadic theories, we have tested this
prescription directly in the BRST realization. Starting
with explicit expressions for the strong generators in
terms of the symplectic bosons and fermionic ghosts, we
construct their normal-ordered products and derivatives
modulo BRST-exact operators. We find that this prescription reproduces the
$R$-filtration through $h=8$ for the
$\SU(3)\times\SU(2)$ and $\USp(4)$ theories, and
through $h=7$ for the $\USp(8)\times\SO(6)$ theory. In the latter case, only
Virasoro descendants of the primaries enter the comparison
at these weights. In all three examples, we determine
the multiplicities of bosonic and fermionic operators
separately, providing a stronger check than agreement
with the Macdonald index alone.

\subsection{Screening kernels}
\label{screens}

We now turn to the free-field realizations proposed in
Table~\ref{menu}. For the $\SU(3)\times\SU(2)$ theory and the
orthosymplectic quivers, the proposed VOAs are subalgebras of
lattice VOAs defined by imposing a set of screening conditions.
For the remaining two theories, we will instead start with a
collection of free fermions and look for fields satisfying the
required OPEs. As we will see in Section~\ref{frames}, the
boson--fermion correspondence allows us to pass between these
two descriptions.

Let $\mathfrak g$ be a simply laced simple Lie algebra of rank
$\ell$, with root and weight lattices $Q$ and $P$, respectively.
We normalize the roots to have length squared two. We are
interested in an extension of the higher-rank triplet algebra
obtained by replacing the root lattice $\sqrt p Q$ by the
weight lattice $L=\sqrt p P$
~\cite{Feigin:2010xv,2020arXiv200405769S,2021arXiv210500638S,LiSugimoto}.
Here $p\geq2$ is an integer unrelated to $R+r$. In all our
examples $L$ is integral, with the statistics of a field of
momentum $x$ determined by $(x,x)\bmod 2$~\cite{Kac:1996wd}.

Consider $\ell$ free bosons with
$\varphi^a(z)\varphi^b(w)\sim\delta^{ab}\log(z-w)$.
We write $e^x={:}\exp(x,\varphi){:}$ and take the stress tensor
to be
\begin{equation*}
    \stress=\tfrac12(\partial\varphi,\partial\varphi)
    +(B,\partial^2\varphi)~.
\end{equation*}
The background charge $B$ determines the conformal weights
of the exponentials and the central charge according
to~\cite{DiFrancesco:1997nk}
\begin{equation}\label{weights}
    h(e^x)=\tfrac12(x,x)-(B,x)~,\qquad
    c=\ell-12(B,B)~.
\end{equation}
Taking $B=(p-1)\rho/\sqrt p$, where $\rho$ is the Weyl vector,
gives $c=\ell-\frac{(p-1)^2}{p}h^\vee\dim\mathfrak g$ by the
Freudenthal--de Vries strange formula~\cite{Kac:Infinite}.

The virtue of this choice of background charge is that for
each simple root $\alpha_i$ we have two weight-one exponentials,
with momenta
\begin{equation*}
    L_i=\sqrt p\,\alpha_i~,\qquad
    N_i=-\alpha_i/\sqrt p~.
\end{equation*}
Their zero modes, called the long and short screenings,
respectively, commute with the Virasoro algebra
~\cite{Feigin:2010xv,2020arXiv200405769S}. The VOA of interest
is the common kernel of the short screenings,
\begin{equation}\label{short}
    K_p(\mathfrak g)\equiv W_{\sqrt p P(\mathfrak g)}
    =\bigcap_i\ker\left((e^{N_i})_{(0)}:
       V_L\longrightarrow V_{L+N_i}\right)~,
\end{equation}
where the screening operators are well defined since
$(N_i,L)\subseteq\mathbb Z$. Decomposing the weight lattice
into cosets of the root lattice gives
~\cite[eq.~(61)]{2021arXiv210500638S}
\begin{equation}\label{eq:latticesectors}
    W_{\sqrt p P}=\bigoplus_{\lambda_0\in P/Q}
    W_{\sqrt p(Q-\lambda_0)}~.
\end{equation}

\paragraph{The first appearance of a multiplet.}
On each summand of~\eqref{eq:latticesectors}, the long screenings $E_i=(e^{L_i})_{(0)}$ and the Heisenberg zero modes $H_i=L_i(0)/p$ act as the raising and Cartan generators of $\mathfrak g$, respectively~\cite[Theorem~4.4]{2020arXiv200405769S}.\footnote{By eqs.~(57)--(58) of~\cite{2020arXiv200405769S}, condition~(100) depends only on the shift modulo $\sqrt p P$. It therefore reduces to the vacuum case in every sector, even for $p=2$. The character formula in Theorem~1.3 requires a stronger hypothesis.} This symmetry preserves the OPEs, including those between different sectors. At fixed conformal weights, each OPE coefficient is a bilinear map between finite-dimensional spaces. Since $E_i$ and $H_i$ act by derivations~\cite{Kac:1996wd}, this map is a highest-weight vector of weight zero under each $\mathfrak{sl}_2$, hence a singlet. The same holds for the stress tensor, which has zero momentum and is annihilated by the long screenings.

When does a given $\mathfrak g$-multiplet first appear among the Schur operators? A state of momentum $x$ has $H_i$ eigenvalue $(\alpha_i,x)/\sqrt p$ and hence $\mathfrak g$-weight $x/\sqrt p$. A multiplet of lowest weight $-\lambda$ must therefore contain a state of momentum $-\sqrt p\,\lambda$. The multiplet cannot appear below the conformal weight of the unique ground state at this momentum,
\begin{equation}\label{eq:firstmultiplet}
    v_\lambda=e^{-\sqrt p\,\lambda}~,\qquad
    h_\lambda=\frac p2(\lambda,\lambda)+(p-1)(\rho,\lambda)~.
\end{equation}
Since $\lambda$ is dominant, $(N_i,-\sqrt p\,\lambda)=(\alpha_i,\lambda)\geq0$, so the OPE of $v_\lambda$ with each short screening current is regular. Thus $v_\lambda$ belongs to the kernel. A lowering operator $F_i$ would shift the momentum to $-\sqrt p\,(\lambda+\alpha_i)$ at fixed conformal weight. By~\eqref{weights}, however, even the ground state at this momentum has conformal weight $h_\lambda+p(\lambda,\alpha_i)+2p-1>h_\lambda$. Hence $v_\lambda$ is a lowest-weight vector, and the long screenings generate the unique copy of this multiplet at $h_\lambda$.

\paragraph{Exceptional symmetry enhancements.}
In two of our examples the symmetry is larger than
$\mathfrak g$. The $A_2$ and $D_4$ symmetries of $K_3(A_2)$
and $K_2(D_4)$ enhance to $G_2$ and $F_4$, respectively, as
anticipated by Flandoli and Lentner~\cite{FL}.
We will also encounter these exceptional symmetries directly
in the OPEs of Schur operators.

The additional generators can be seen quite explicitly in
the lattice realization. Set $s_{ij}=(L_i-L_j)/p$ and label
the trivalent node of $D_4$ by $2$. The following sets of
momenta have the Gram matrices of the simple roots of
$G_2$ and $F_4$, respectively,
\begin{equation}\label{enhance}
    K_3(A_2):\quad s_{12},\,L_2~,\qquad
    K_2(D_4):\quad s_{13},\,s_{34},\,L_4,\,L_2~.
\end{equation}
Each additional root $s=s_{ij}$ belongs to $L$ and satisfies
$(s,s)=2$ and $(B,s)=0$. Thus $e^{\pm s}$ have conformal
weight one and their zero modes $E_s,F_s$, together with
$H_s=s(0)$, generate an $\mathfrak{sl}_2$.

To see that these generators preserve the common kernel,
observe that $(s,N_i)=-1$ and $s+N_i=N_j$, while all other
pairings with the short screening momenta are nonnegative.
Thus the only nonvanishing commutator of $E_s$ with a short
screening is
\begin{equation*}
    [E_s,(e^{N_i})_{(0)}]\propto(e^{N_j})_{(0)}~.
\end{equation*}
The same argument applies to $F_s$ with $i$ and $j$
interchanged. Together with the long screenings retained
in~\eqref{enhance}, these generators satisfy the
Chevalley--Serre relations of the enhanced algebras.\footnote{For each long root retained in~\eqref{enhance},
$(L_i,s)=0$ or $-p$, so $[E_i,F_s]=0$. In the latter case
$E_s$ has $H_i$-weight $-1$ and
$(\operatorname{ad}E_i)^2E_s=0$, since the ground state of
momentum $2L_i+s$ already has conformal weight three.
Finite-dimensional $\mathfrak{sl}_2$ representation theory
then implies $[F_i,E_s]=0$. For orthogonal roots the same
conclusion follows from $[E_i,E_s]=0$ and zero $H_i$-weight.
The Serre relations follow from the finite-dimensional
$\mathfrak{sl}_2$ representations at fixed conformal weight.}

\subsection{Fermionic free fields and bosonization}
\label{frames}

We now turn to the fermionic free-field realizations.
We write $bc_j$ for a fermionic pair of conformal weights
$(j,1-j)$ with $b(z)c(w)\sim1/(z-w)$. Our conventions
are~\cite{Friedan:1985ge,DiFrancesco:1997nk}
\begin{equation*}
    \stress_{bc_j}=(1-j)(\partial b)c-jb\partial c~,\qquad
    c_{bc_j}=-2-12j(j-1)~.
\end{equation*}
For $j=1$, we can remove the undifferentiated $c$ by taking
the kernel of $b_{(0)}$, since $\{b_{(0)},c(w)\}=1$.
The resulting VOA is generated by $b,\partial c$, a pair
of symplectic fermions with
$b(z)\partial c(w)\sim1/(z-w)^2$~\cite{Kausch:2000fu,Beem:2013sza}.
We denote $m$ such pairs by $\SF_m$.

How do we arrive at the free-field systems proposed for
the $\USp(4)$ and $\USp(8)\times\SO(6)$ theories in
Table~\ref{menu}? Recall that a free vector multiplet
contributes one pair of symplectic fermions to the VOA
and one unit to $24(a_{\rm 4d}-c_{\rm 4d})$
~\cite{Shapere:2008zf,Beem:2013sza}. It is thus natural to
start with $d_{\rm f}=24(a_{\rm 4d}-c_{\rm 4d})=n_v-n_h$
pairs of symplectic fermions and replace some of them by
$bc$ systems of suitable conformal weights to reproduce
the central charge $c_{\rm 2d}=-2n_v-n_h$. This gives the
constraint
\begin{equation}\label{eq:fermionbalance}
    4\sum_a j_a(j_a-1)=n_h~.
\end{equation}
For the two theories we have $(d_{\rm f},n_h)=(2,8)$ and
$(3,48)$, respectively. Replacing a single pair in each
case gives, up to exchanging $b$ and $c$,
\begin{equation*}
    \USp(4):\quad bc_2\otimes\SF_1~,\qquad
    \USp(8)\times\SO(6):\quad bc_4\otimes\SF_2~.
\end{equation*}
Since $c$ has negative conformal weight for $j>1$, the
VOAs of interest must be proper subalgebras of these
free-field systems. Moreover, matching the central charge
alone need not determine the choice of free fields uniquely.
We will return to this question in
Section~\ref{unstableorbits}.

It will often be convenient to pass between bosonic and
fermionic descriptions of the same free-field system.
For a unit vector $u$, the fields $b=e^u$ and $c=e^{-u}$
realize a $bc_j$ system with $j=\tfrac12-(B,u)$
by~\eqref{weights}~\cite{Kac:1996wd}.
For orthonormal vectors $u_a$, we write
$\phi_a=(u_a,\varphi)$, $X_a=\partial\phi_a$ and
$V_m={:}\exp(\sum_a m_a\phi_a){:}$. The conformal weights
and our choice of cocycle are
\begin{equation}\label{eq:fermboson}
    h(V_m)=\tfrac12\sum_a m_a(m_a+2j_a-1)~,\qquad
    \epsilon(m,n)=(-1)^{\sum_{a>b}m_an_b}~.
\end{equation}
The cocycle ensures that distinct fermion pairs anticommute.
For a symplectic fermion pair we take $j_a=1$ and retain
only $b_a,\partial c_a$. In theories (i) and (vi) we assign
the free fermions $r(b_a)=-r(c_a)=-1/2$, so that
$r(V_m)=-\tfrac12\sum_a m_a$.

Conversely, an isometric embedding of a lattice into
$\mathbb Z^s$ allows us to express its fields in terms of
$s$ fermion pairs. We must still restrict to the original
momenta and oscillators and impose the screening conditions.
There is a particularly simple relation between the two
descriptions for $p=2$. In this case each short screening
momentum $N_i$ has unit length. Choosing it as a basis
vector identifies the corresponding screening with
$b_{(0)}$, leaving a pair of symplectic
fermions~\cite{FL,Kausch:2000fu}. Only mutually orthogonal
roots can be treated this way simultaneously.

\subsection{Free fields from unstable gauge orbits}
\label{unstableorbits}
\label{sec:orbit-conditions}

In Section~\ref{frames}, we arrived at our proposed
free-field systems by replacing a single pair of symplectic
fermions by a $bc$ system. Matching central charges alone is in general insufficient
to determine a free-field realization. For instance,
in the $\USp(8)\times\SO(6)$ theory, both
$bc_4\otimes\SF_2$ and $bc_3\otimes bc_3\otimes\SF_1$
have the correct central charge and number of fermion
pairs. In this section we provide a more direct
gauge-theoretic motivation for the choice of free fields
in Section~\ref{frames}.

Recall that in Paper~I we established the absence of a Higgs
branch by studying gauge-invariant operators built out of
hypermultiplet scalars subject to the F-term relations. This
does not, however, imply that the F-term equations themselves
admit only the trivial solution. Indeed, if we denote the
hypermultiplet scalars collectively by $x$, the Higgs branch
is given by
\begin{equation}
    \mathcal M_H
    = \{x\mid\mu_{\mathbb C}(x)=0\}/\!/G_{\mathbb C}~,
\end{equation}
where $\mu_{\mathbb C}(x)=0$ are precisely the F-term equations
of \cite{Chen:PaperI} and $G_{\mathbb C}$ is the complexified gauge group.
When the Higgs branch is a point, the complexified gauge orbit
of any nonzero solution of the F-term equations contains the
origin in its closure. Such orbits are called \emph{unstable}
~\cite{MFK:GIT,Luty:1995sd}. In particular, none of these
nonzero solutions can be made to satisfy the D-term equations
by a complexified gauge transformation.

Why should we be interested in these solutions? Recall that
the same F-term equations enter the BRST construction of the
Schur VOA through the action of the BRST differential on the
antighosts. It is thus natural to ask whether expanding the
BRST complex around a suitable solution of the F-term equations
can shed light on the origin of the free-field realizations
proposed in Section~\ref{frames}. In what follows, we give
a heuristic argument to this effect.

Let $x$ be a solution of the F-term equations and denote by
$\mathfrak g_x$ the subalgebra of the complexified gauge
algebra that leaves $x$ invariant. The dimension of the gauge
orbit of $x$ is then
\begin{equation}
    \dim_{\mathbb C}(G_{\mathbb C}\cdot x)
    = n_v-\dim_{\mathbb C}\mathfrak g_x~.
\end{equation}
On the other hand, the space of hypermultiplet scalars is a
complex symplectic vector space of dimension $2n_h$. The
F-term equations imply that the symplectic form vanishes
when restricted to the gauge orbit~\cite{Cannas:Symplectic}.
The gauge orbit is thus isotropic and can have dimension
at most $n_h$. It follows that
\begin{equation}\label{orbitcount}
    \dim_{\mathbb C}\mathfrak g_x
    \geq n_v-n_h=24(a_{\rm 4d}-c_{\rm 4d})~.
\end{equation}
Interestingly, the lower bound is precisely the number of
fermion pairs we were led to in Section~\ref{frames}.

We will be interested in solutions of the F-term equations
that saturate this bound. In other words, we look for gauge
orbits of dimension $n_h$, which are referred to as
\emph{Lagrangian orbits}.

To see what is special about these solutions, recall that
the BRST complex consists of $n_h$ pairs of symplectic
bosons and $n_v$ pairs of fermionic ghosts. Let us formally
expand the BRST differential around $x$, retaining for the
moment the ghost zero modes. At linear order, the BRST
differential maps the fluctuations along the gauge orbit
to the corresponding ghosts and the antighosts to the
symplectically conjugate fluctuations. These fields thus
drop out of the cohomology in pairs. For a gauge orbit of
dimension $d$, we are therefore left with $n_h-d$ pairs of
symplectic bosons and $n_v-d$ pairs of fermionic ghosts.

For a Lagrangian orbit, all the symplectic bosons disappear
and we are left with precisely $n_v-n_h$ fermion pairs,
one for each generator of $\mathfrak g_x$.

We can go a step further and ask what determines the
conformal weights of the surviving fermions. Since the
symplectic bosons have conformal weight $1/2$, a nonzero
choice of $x$ breaks dilatation invariance. For a Lagrangian
orbit, however, a dilatation can always be compensated by
a gauge transformation.

Let us first make a simple observation about Lagrangian
orbits. For such an orbit, every infinitesimal deformation
of $x$ preserving the F-term equations can be obtained
by a complexified gauge transformation.\footnote{The space of infinitesimal deformations preserving
the F-term equations is the symplectic orthogonal of the
tangent space to the gauge orbit~\cite[Sec.~23.2]{Cannas:Symplectic}.
For a Lagrangian orbit, these two spaces coincide.}
Since the F-term equations are homogeneous, an overall
rescaling of $x$ is one such deformation. We can thus
choose a gauge generator $K$ such that $Kx=x/2$, where
the factor of $1/2$ is chosen for later convenience.

Let us now return to the BRST construction. Recall that
the symplectic bosons have conformal weight $1/2$.
In expanding around $x$, we would like to assign
conformal weight zero to the background configuration.
This can be achieved by subtracting from the conformal
weight of each field its charge under $K$. Clearly,
this prescription leaves the conformal weights of
gauge-invariant operators unchanged.

The ghosts $(b,c)$ originally have conformal weights
$(1,0)$ and carry opposite gauge charges. Thus, for
a generator $A_a$ of the stabilizer satisfying
$[K,A_a]=q_a A_a$, the corresponding ghost pair
acquires conformal weights
\begin{equation}\label{eq:stabilizer-weights}
    (h_{b_a},h_{c^a})=(1+q_a,-q_a)~.
\end{equation}
For an abelian stabilizer, these weights are independent
of the choice of $K$, since any two such choices differ
by an element of the stabilizer.

\paragraph{Examples and a general expectation.}
For the $\USp(4)$ and $\USp(8)\times\SO(6)$ theories,
we find solutions of the F-term equations with Lagrangian
gauge orbits and abelian stabilizers. The corresponding
charges $q_a$ are $(1,0)$ and $(3,0,0)$, respectively.
Removing the undifferentiated $c$ from each $bc_1$ system
as in Section~\ref{frames}, we recover precisely the
free-field systems proposed there,
\begin{equation}\label{eq:orbit-pairs}
\begin{aligned}
    \USp(4)&\quad\longrightarrow\quad bc_2\otimes\SF_1~,\\
    \USp(8)\times\SO(6)&\quad\longrightarrow\quad
        bc_4\otimes\SF_2~.
\end{aligned}
\end{equation}
In particular, this offers an explanation for our choice
of free fields in the $\USp(8)\times\SO(6)$ theory, which
could not be determined from the central charge alone.

For the remaining theories in Table~\ref{menu}, we have
an independent handle on the free-field realizations.
Indeed, recall from Section~\ref{screens} that the VOAs
$K_p(\mathfrak g)$ admit a free-field realization by
construction, as subalgebras of lattice VOAs. It is
therefore interesting to ask whether the above
gauge-theoretic considerations lead us to the same
free fields.

Let us first consider the $D_4$ quiver. Here we find a
Lagrangian orbit with a four-dimensional abelian
stabilizer of charges $(2,0,0,0)$, suggesting the
free-field system $bc_3\otimes\SF_3$. As we will see in
Section~\ref{sec:quiverframes}, this is precisely the
free-field system obtained by fermionizing the lattice
realization of $K_2(D_4)$.

More generally, the fermionic realizations of the
VOAs associated with the orthosymplectic quivers take
the form
\begin{equation}
\begin{aligned}
    K_2(D_{2k})&\subset
    \left(\bigotimes_{j=1}^{k-1}bc_{2j+1}\right)
    \otimes\SF_{k+1}~,\\
    K_2(E_7)&\subset
    bc_9\otimes bc_5\otimes bc_3\otimes\SF_4~,\\
    K_2(E_8)&\subset
    bc_{15}\otimes bc_9\otimes bc_5\otimes bc_3
    \otimes\SF_4~.
\end{aligned}
\end{equation}
Turning the argument around, we are led to expect that
the F-term equations of these quivers admit solutions
with Lagrangian gauge orbits and abelian stabilizers
with charges
\begin{equation}\label{eq:expected-stabilizer-charges}
\begin{aligned}
    D_{2k}&:\quad
    (2,4,\ldots,2k-2,\underbrace{0,\ldots,0}_{k+1})~,\\
    E_7&:\quad (2,4,8,0,0,0,0)~,\\
    E_8&:\quad (2,4,8,14,0,0,0,0)~.
\end{aligned}
\end{equation}
It would be interesting to verify this expectation
directly from the F-term equations.

The $\SU(3)\times\SU(2)$ theory is somewhat different.
Here we find a Lagrangian orbit with a three-dimensional
nonabelian stabilizer. Consequently, there is a residual
BRST differential acting on the three fermion pairs.
Upon bosonization, the cohomology of this differential
at integral conformal weight gives the lattice VOA
associated with $\sqrt3 P(A_2)$, precisely the ambient
lattice VOA in the free-field realization of $K_3(A_2)$.

It is remarkable that even in the absence of a Higgs
branch, the geometry of the space of solutions to the
F-term equations appears to retain information about
the free-field realization of the Schur VOA. The
above considerations suggest a gauge-theoretic origin
for the ambient free fields.

\section{The $\SU(3)\times\SU(2)$ theory}
\label{sec:p2su3su2}

Theory (ii) of Table~\ref{menu} has gauge group $\SU(3)\times\SU(2)$
and a single half-hypermultiplet in the $(\rep8,\rep2)$.
With $n_v=11$ and $n_h=8$ we have $c_{\rm 2d}=-30$.
The Schur index admits a particularly simple expression in
terms of Dedekind eta functions~\cite[Table~9]{Chen:PaperI},
\begin{equation}\label{eq:a2schur}
\begin{aligned}
    \cI_{\rm Schur}(q)
    &=\frac{q^{-5/4}}{9}\left(
    \frac{\eta(3\tau)^3}{\eta(\tau)^3}-\eta(\tau)^6
    \right)\\
    &=1+q^2+8q^3+9q^4+16q^5+26q^6+O(q^7)~.
\end{aligned}
\end{equation}
In \cite{Chen:PaperI} we attributed the coefficient of $q^3$ to
$\partial\stress$ and seven bosonic primaries $W,U_i,V^i$, with
$i=1,2,3$. Assuming that these primaries and $\stress$ strongly
generate the VOA, we determined their OPEs by imposing Jacobi identities, showed
that the resulting algebra is $C_2$-cofinite and studied the
modular properties of its vacuum character.

Two features of these OPEs suggest an identification of the
VOA with $K_3(A_2)$~\cite{Chen:PaperI}. In the notation
of~\cite[Definition~3.1]{2020arXiv200502631A} this screening
kernel is $\Omega(3)_{A_2}$.
First, the stress tensor $\stress$ and the weight-three primary
$W$ generate a $W_3$ subalgebra~\cite{Zamolodchikov:1985wn,Bouwknegt:1992wg} at $c=-30$. Second, the OPEs
admit a $\mathbb Z_3$ grading under which $\stress$ and $W$
are neutral, while $U_i$ and $V^i$ have charges $1$ and $-1$,
respectively.

Both features are naturally accounted for in the screening
construction. Indeed, the screening kernel has $c_{\rm 2d}=-30$
and decomposes under $P/Q\cong\mathbb Z_3$ as~\cite[eq.~(61)]{2021arXiv210500638S}
\begin{equation}\label{eq:A2_extension}
    W_{\sqrt3 P}=W_{\sqrt3 Q}\oplus W_{\sqrt3(Q-\omega_1)}
    \oplus W_{\sqrt3(Q-\omega_2)}~.
\end{equation}
The neutral sector contains $W_3$ and, by~\eqref{eq:firstmultiplet},
the two charged sectors start at $h=3$ with a triplet and its dual.

We will now prove this identification. An important
assumption in the analysis of~\cite{Chen:PaperI}
was that the stress tensor and the seven weight-three
primaries strongly generate the VOA. Here we will show
that this assumption can be dispensed with.

The key observation is that only fields of weight at most
five can appear in the singular OPE of two weight-three
primaries. We therefore determine the spectrum through
weight five in both realizations and use associativity
to fix the OPEs. We then show that these OPEs themselves
imply that there can be no additional strong generators.
The same argument allows us to establish that the two
realizations obey identical null relations, completing
the proof of their isomorphism.

Finally, we use the resulting free-field realization
to study the $R$-filtration and reproduce the Macdonald
index through order $q^{16}$.

\subsection{The spectrum through conformal weight five}

To determine the singular OPEs of the weight-three
primaries, it suffices to know the spectrum through
$h=5$. An explicit computation of the relative BRST
cohomology using~\eqref{eq:classicalbrst}
and~\eqref{eq:jetcohomology} shows that all states
in this range are bosonic. Moreover, the Schur index
agrees through this order with the vacuum character
of the screening kernel, computed using Sugimoto's
character formula~\cite[Theorem~1.3 and eq.~(142)]
{2020arXiv200405769S}.

Inspecting the $q$-expansion, we find in both
realizations the stress tensor at $h=2$ and seven
Virasoro primaries at $h=3$, which we denote by
$A_a$, $a=1,\ldots,7$. All states at $h=4$ and
$h=5$ are accounted for by Virasoro descendants
of the vacuum and the seven $A_a$.

It follows that only these eight conformal families
can appear in the singular OPE of $A_a$ with $A_b$.
The conformal Ward identities~\cite{BPZ:1984,DiFrancesco:1997nk}
then fix all descendant contributions in terms of the
two- and three-point functions of the $A_a$.

\subsection{Bootstrapping the OPEs}

We will now show that the spectrum through $h=5$, together
with associativity, uniquely fixes the singular OPEs of
the seven weight-three primaries up to a choice of basis.
In doing so, we will recover the OPEs
of~\cite[eq.~(4.40)]{Chen:PaperI} and see how the
$G_2$ symmetry emerges naturally from associativity.

Let $u$ and $v$ be any two of the seven weight-three
primaries, or linear combinations thereof. We denote
their two-point coefficient by $B(u,v)$, i.e.
\begin{equation}
    \langle u(z)v(0)\rangle=\frac{B(u,v)}{z^6}~.
\end{equation}
The matrix of two-point coefficients is nondegenerate
in both realizations.\footnote{In the gauge theory, the oscillator pairing
descends to a nondegenerate pairing on BRST
cohomology~\cite[Theorem~4.1]{Beem:2025guj}, while
$K_3(A_2)$ is self-dual~\cite{2021arXiv210500638S}.}

Only operators of conformal weight $h\leq 5$ can appear
in the singular part of the OPE of $u$ and $v$. From
the spectrum determined above, these all belong to
the Virasoro families of the identity and the seven
weight-three primaries. We denote the linear combination
of primaries appearing in the third-order pole by
$u\times v$. Since $u$ and $v$ are bosonic and the pole
is of odd order, Bose symmetry implies
\begin{equation}
    u\times v=-v\times u~.
\end{equation}
Similarly, the three-point coefficient $B(u\times v,w)$
is totally antisymmetric in $u,v,w$.

The conformal Ward identities fix the coefficients of
all Virasoro descendants in terms of those of their
respective primaries. At $c_{\rm 2d}=-30$, we thus find
\begin{equation}\label{eq:p2a2generalOPE}
\begin{aligned}
 u(z)v(0)\sim{}&B(u,v)\left(
 \frac1{z^6}-\frac{\stress}{5z^4}
 -\frac{\partial\stress}{10z^3}
 +\frac{(\stress\stress)-\frac32\partial^2\stress}{40z^2}
 +\frac{(\partial\stress\,\stress)
 -\frac13\partial^3\stress}{40z}
 \right)\\[3pt]
 &+\frac{u\times v}{z^3}
 +\frac{\partial(u\times v)}{2z^2}
 +\frac{\partial^2(u\times v)-2(\stress(u\times v))}{4z}~.
\end{aligned}
\end{equation}
It therefore remains to determine the three-point
coefficients of the seven primaries.

Remarkably, a single consequence of OPE associativity
suffices to determine all these coefficients up to a
choice of basis.

To see this, we expand $u(z)=\sum_n u_n z^{-n-3}$.
By contour deformation, or equivalently the Jacobi
identity, we have
\begin{equation}
    u_1(u_{-1}v)-u_{-1}(u_1v)
    =\oint_0\frac{dw}{2\pi i}\,w
    \oint_w\frac{dz}{2\pi i}\,z^3
    u(z)u(w)v(0)~.
\end{equation}
We will evaluate the two sides independently
using~\eqref{eq:p2a2generalOPE}.

On the right-hand side, we first perform the $uu$ OPE.
Since $u\times u=0$, only the vacuum family contributes.
Expanding $z^3$ about $w$ and performing the two contour
integrals, we obtain
\begin{equation}
\begin{aligned}
    B(u,u)\bigg[
    -\frac15\stress_0-\frac3{10}(\partial\stress)_0
    &+\frac3{40}\left((\stress\stress)
    -\frac32\partial^2\stress\right)_0\\
    &+\frac1{40}\left((\partial\stress\,\stress)
    -\frac13\partial^3\stress\right)_0
    \bigg]v
    =\frac3{10}B(u,u)v~,
\end{aligned}
\end{equation}
where the subscript denotes the zero mode. Here we have
used $(\stress\stress)_0v=(L_0^2+2L_0)v=15v$ and
$(\partial\stress\,\stress)_0v=-2(L_0^2+L_0)v=-24v$.

On the left-hand side, we instead use the $uv$ OPE,
which gives
\begin{equation}
    u_1v=-\frac15B(u,v)\stress~,\qquad
    u_{-1}v=\frac{B(u,v)}{40}
    \left((\stress\stress)-\frac32\partial^2\stress\right)
    +\frac12\partial(u\times v)~.
\end{equation}
Using $[L_m,u_n]=(2m-n)u_{m+n}$ and keeping only
the primary contributions, we find
\begin{equation}
\begin{aligned}
    u_1(u_{-1}v)\big|_{\rm prim}
    &=-\frac3{10}B(u,v)u
    +\frac32u\times(u\times v)~,\\
    u_{-1}(u_1v)&=-\frac35B(u,v)u~.
\end{aligned}
\end{equation}
In particular, the second term in the first line
follows from $[u_1,L_{-1}]=3u_0$ and the fact that
the primary part of $u_0v$ is $u\times v$.

Taking the difference and equating the two sides,
we arrive at
\begin{equation}\label{eq:p2a2cross}
    u\times(u\times v)
    =\frac15\big(B(u,u)v-B(u,v)u\big)~.
\end{equation}
We will now show that this constraint uniquely fixes
the singular OPEs up to a choice of basis.

We first single out a primary $W$. In the gauge theory,
we choose $W$ to be a linear combination of the three
primaries with $r=0$, while in the screening realization
we take the neutral primary of~\eqref{eq:A2_extension}.
In either case, the neutral primaries pair only among
themselves, and we can thus choose $W$ such that
$B(W,W)=20$.

For any primary $u$ orthogonal to $W$,
\eqref{eq:p2a2cross} gives
\begin{equation}
    W\times(W\times u)=4u~.
\end{equation}
We can therefore choose the remaining six primaries
to diagonalize the third-order pole in their OPE with
$W$, with eigenvalues $2$ and $-2$. Since
\begin{equation}
    B(W\times u,v)=-B(u,W\times v)~,
\end{equation}
only primaries with opposite eigenvalues can have
nonvanishing two-point functions. Nondegeneracy then
implies that there are three primaries of each kind.

We denote these by $U_i$ and $V^i$, respectively, so that
\begin{equation}
    W\times U_i=2U_i~,\qquad
    W\times V^i=-2V^i~.
\end{equation}
In the screening realization, we choose the sign of $W$
such that the $U_i$ belong to the $Q-\omega_1$ sector.
Following~\cite{Chen:PaperI}, we normalize the two-point
functions as
\begin{equation}\label{eq:su3su2-proposed-opes}
    B(W,W)=20~,\qquad B(U_i,V^j)=10\delta_i^j~,
\end{equation}
with all other pairings vanishing up to symmetry.

To determine the remaining OPEs, we replace $u$ by
$u+\lambda W$ in~\eqref{eq:p2a2cross} and compare
the terms linear in $\lambda$. For $u$ and $v$
orthogonal to $W$, this gives
\begin{equation}
    W\times(u\times v)+u\times(W\times v)
    =-\frac15B(u,v)W~.
\end{equation}
Taking $u=U_i$ and $v=U_j$, we find that
\begin{equation}
    W\times(U_i\times U_j)=-2(U_i\times U_j)~,
\end{equation}
so that $U_i\times U_j$ must be a linear combination
of the $V^k$. Similarly, $V^i\times V^j$ must be a
linear combination of the $U_k$. Taking instead
$u=U_i$ and $v=V^j$ and adding the equation with
$u$ and $v$ interchanged, we obtain
\begin{equation}
    U_i\times V^j=\delta_i^j W~.
\end{equation}

Finally, total antisymmetry of the three-point
coefficients implies that the remaining products
must take the form
\begin{equation}
    U_i\times U_j=a\epsilon_{ijk}V^k~,\qquad
    V^i\times V^j=b\epsilon^{ijk}U_k~.
\end{equation}
Substituting $u=U_1+V^1$ and $v=U_2$
into~\eqref{eq:p2a2cross} gives $ab=-4$. Rescaling
the $U_i$ and $V^i$ inversely preserves their two-point
functions and allows us to set $a=2$ and $b=-2$.

Putting everything together, we find
\begin{equation}\label{eq:p2a2products}
    \begin{aligned}
        W\times U_i&=2U_i~,&
        W\times V^i&=-2V^i~,\\
        U_i\times U_j&=2\epsilon_{ijk}V^k~,&
        V^i\times V^j&=-2\epsilon^{ijk}U_k~,\\
        U_i\times V^j&=\delta_i^j W~.
    \end{aligned}
\end{equation}
Substituting these products and the two-point
coefficients~\eqref{eq:su3su2-proposed-opes}
into~\eqref{eq:p2a2generalOPE}, we obtain the following
singular OPEs:
\begin{align}
 W(z)W(0)\sim{}&
 \frac{20}{z^6}-\frac{4\stress}{z^4}
 -\frac{2\partial\stress}{z^3}
 +\frac{(\stress\stress)-\frac32\partial^2\stress}{2z^2}
 +\frac{(\partial\stress\,\stress)
 -\frac13\partial^3\stress}{2z}~,
 \nonumber\\[6pt]
 W(z)U_i(0)\sim{}&
 \frac{2U_i}{z^3}
 +\frac{\partial U_i}{z^2}
 +\frac{\partial^2U_i-2(\stress U_i)}{2z}~,
 \nonumber\\[6pt]
 W(z)V^i(0)\sim{}&
 -\frac{2V^i}{z^3}
 -\frac{\partial V^i}{z^2}
 -\frac{\partial^2V^i-2(\stress V^i)}{2z}~,
 \nonumber\\[6pt]
 U_i(z)U_j(0)\sim{}&
 \epsilon_{ijk}\left(
 \frac{2V^k}{z^3}
 +\frac{\partial V^k}{z^2}
 +\frac{\partial^2V^k-2(\stress V^k)}{2z}
 \right)~,
 \nonumber\\[6pt]
 V^i(z)V^j(0)\sim{}&
 -\epsilon^{ijk}\left(
 \frac{2U_k}{z^3}
 +\frac{\partial U_k}{z^2}
 +\frac{\partial^2U_k-2(\stress U_k)}{2z}
 \right)~,
 \label{eq:p2a2explicitOPEs}\\[6pt]
 U_i(z)V^j(0)\sim{}&
 \delta_i^j\bigg(
 \frac{10}{z^6}-\frac{2\stress}{z^4}
 +\frac{W-\partial\stress}{z^3}
 +\frac{(\stress\stress)-\frac32\partial^2\stress
 +2\partial W}{4z^2}
 \nonumber\\
 &\hspace{1.5cm}
 +\frac{(\partial\stress\,\stress)
 -\frac13\partial^3\stress
 +\partial^2W-2(\stress W)}{4z}
 \bigg)~.
 \nonumber
\end{align}
These are precisely the OPEs proposed
in~\cite[eq.~(4.40)]{Chen:PaperI}. We emphasize that
in deriving them, we have used only the low-lying
spectrum, conformal symmetry and associativity,
without assuming strong generation or the $G_2$
symmetry.

\paragraph{The $G_2$ symmetry.}
There is a familiar interpretation of the constraint
\eqref{eq:p2a2cross}. Defining $(u,v)=-B(u,v)/5$,
we find from~\eqref{eq:p2a2cross} and the antisymmetry
of the three-point coefficients that
\begin{equation}
    (u\times v,u\times v)=(u,u)(v,v)-(u,v)^2~.
\end{equation}
Thus, the product of the seven weight-three primaries
defines a seven-dimensional cross product. Adjoining
a unit and defining
\begin{equation}
    uv=-(u,v)\mathbf1+u\times v~,
\end{equation}
we obtain an eight-dimensional algebra with multiplicative
norm $N(a\mathbf1+u)=a^2+(u,u)$. This is the algebra
of complex octonions, whose automorphism group is
$G_2(\mathbb C)$~\cite{Springer:Octonions,Baez:Octonions}.
The seven primaries transform in its fundamental
representation, which decomposes as
$\rep7=\rep1\oplus\rep3\oplus\overline{\rep3}$
under $\mathfrak{sl}_3$, in agreement with
Section~\ref{screens} and~\cite{FL}.

\subsection{Strong generation and the identification of the VOA}
\label{sec:a2strong}

Having determined the singular OPEs of the seven
weight-three primaries, we would now like to establish
that these primaries, together with the stress tensor,
strongly generate the entire VOA in both realizations.
Remarkably, the OPEs derived in the previous subsection
are already sufficient to establish this.

Let $\mathcal V$ denote either realization and
$\mathcal U$ the subalgebra generated by the seven
weight-three primaries. The fourth-order pole in the
$WW$ OPE shows that $\mathcal U$ also contains the
stress tensor. Suppose there were additional operators
in $\mathcal V$ outside $\mathcal U$, and consider
one of smallest conformal weight. Acting on this
operator with any positive mode of the generators
necessarily gives a state in $\mathcal U$. Thus, upon
taking the quotient by $\mathcal U$, we would obtain
a $\mathcal U$-module of strictly positive lowest
conformal weight. We will now show that the OPEs
derived above rule out the existence of such a module.

\paragraph{Lowest conformal weights.}
Let $|h\rangle$ be any state of lowest conformal weight
$h$ in an ordinary $\mathcal U$-module. In particular,
it is annihilated by all positive modes, while the
zero modes act within the space of lowest-weight
states. As before, we use $u$ and $v$ to denote
arbitrary linear combinations of the seven weight-three
primaries.

We first consider the commutator of their zero modes.
Using~\eqref{eq:p2a2generalOPE} and writing
$y=u\times v$, we find
\begin{equation}
    [u_0,v_0]=y_0-\frac12(\stress y)_0~.
\end{equation}
Here all contributions from the vacuum family cancel.
Since $(\stress y)_0|h\rangle=(h+3)y_0|h\rangle$,
we obtain
\begin{equation}\label{eq:p2a2top}
    [u_0,v_0]|h\rangle
    =\kappa(u\times v)_0|h\rangle~,\qquad
    \kappa=-\frac{h+1}{2}~.
\end{equation}

An important observation is that while the commutator
of zero modes satisfies the Jacobi identity, the
product $\times$ does not. For instance, using
\eqref{eq:p2a2products}, we find
\begin{equation}
    U_1\times(U_2\times U_3)
    +U_2\times(U_3\times U_1)
    +U_3\times(U_1\times U_2)=6W~.
\end{equation}
On the other hand, applying~\eqref{eq:p2a2top} twice
gives
\begin{equation}
    \left([(U_1)_0,[(U_2)_0,(U_3)_0]]
    +\text{cyclic}\right)|h\rangle
    =6\kappa^2W_0|h\rangle=0~.
\end{equation}
Thus, unless $h=-1$, $W_0$ annihilates every
lowest-weight state. Commuting $W_0$ with $(U_i)_0$
and $(V^i)_0$ and using~\eqref{eq:p2a2top} once more,
we conclude that
\begin{equation}\label{eq:p2a2vanishing}
    u_0|h\rangle=0~,\qquad h\neq-1~,
\end{equation}
for all seven primaries.

To constrain $h$ further, we consider the states
$u_{-1}|h\rangle$ at the next level. For $h\neq-1$,
the OPEs together with~\eqref{eq:p2a2vanishing} give
\begin{equation}
\begin{aligned}
    v_1u_{-1}|h\rangle
    &=\frac{h(h+1)}{40}B(u,v)|h\rangle~,\\
    v_0u_{-1}|h\rangle
    &=\kappa(v\times u)_{-1}|h\rangle~,
    \qquad \text{for } B(u,v)=0~.
\end{aligned}
\end{equation}
The first equation and the nondegeneracy of $B$
imply that the seven states $u_{-1}|h\rangle$ are
linearly independent for $h\neq0,-1$.

We can now evaluate
$[W_0,(U_1)_0](U_2)_{-1}|h\rangle$ in two different
ways. Acting with the two zero modes successively
and using~\eqref{eq:p2a2products}, we find
\begin{equation}
\begin{aligned}
    [W_0,(U_1)_0](U_2)_{-1}|h\rangle
    &=\kappa^2\big(
    W\times(U_1\times U_2)
    -U_1\times(W\times U_2)
    \big)_{-1}|h\rangle\\
    &=-8\kappa^2(V^3)_{-1}|h\rangle~.
\end{aligned}
\end{equation}
Alternatively, we can first evaluate the commutator
using the $WU_1$ OPE. We stress that
\eqref{eq:p2a2top} holds only on the lowest-weight
space, so we must now use the full mode commutator
\begin{equation}
    [W_0,(U_1)_0]=2(U_1)_0-(\stress U_1)_0~.
\end{equation}
Since $(U_2)_{-1}|h\rangle$ is a Virasoro primary
of weight $h+1$ and is annihilated by $(U_1)_1$,
we obtain
\begin{equation}
\begin{aligned}
    [W_0,(U_1)_0](U_2)_{-1}|h\rangle
    &=-(h+2)(U_1)_0(U_2)_{-1}|h\rangle\\
    &=-2(h+2)\kappa(V^3)_{-1}|h\rangle~.
\end{aligned}
\end{equation}
Equating the two expressions gives $4\kappa=h+2$,
or equivalently $h=-4/3$. Including the two values
set aside in the above argument, we conclude that
the only possible lowest conformal weights are
\begin{equation}\label{eq:p2a2allowedweights}
    \boxed{h\in\left\{0,-1,-\tfrac43\right\}}~.
\end{equation}

In particular, there are no modules of strictly
positive lowest conformal weight. Returning to
our original question, this implies that
$\mathcal V/\mathcal U=0$ in both realizations.
Thus, the seven weight-three primaries generate
the entire VOA. Moreover, since their singular
OPEs close on the stress tensor, the seven primaries
and their normal-ordered products and derivatives,
these eight fields strongly generate the VOA
(see~\cite{Kac:1996wd,DeSoleKac:PBW} for the
general formalism).

The same argument also establishes simplicity.
Indeed, since both VOAs are of CFT type, any
nonzero proper ideal would itself be a module of
strictly positive lowest conformal weight, again
in contradiction with~\eqref{eq:p2a2allowedweights}.

Since the two VOAs are simple and have the same strong
generators and singular OPEs, they are necessarily
isomorphic. Indeed, the OPEs determine all vacuum
correlation functions of the generators and hence
all null relations in the simple quotient. We thus
establish
\begin{equation}\label{eq:p2a2iso}
    \boxed{\mathcal V[\mathcal T_{\SU(3)\times\SU(2)}]
    \cong K_3(A_2)=W_{\sqrt3 P(A_2)}}~.
\end{equation}
In particular, the $G_2$ action on the screening
kernel induces an action on the full BRST cohomology.
\paragraph{Comparison with the lattice modules.}
It is interesting to compare the allowed conformal
weights in~\eqref{eq:p2a2allowedweights} with those
of the known lattice modules. In fact, all three
values occur.

Consider the shifts
$\lambda_3=(s_1\omega_1+s_2\omega_2)/\sqrt3$,
with $s_i\in\{0,1,2\}$. Locality with respect to
$\sqrt3 P$ requires that
$s_1\omega_1+s_2\omega_2\in Q$. Since the two
fundamental weights have opposite classes in $P/Q$,
this implies $s_1=s_2=s$.

It follows from~\cite[eqs.~(21), (62) and
Remark~2.26]{2021arXiv210500638S} that the three
root-lattice sectors of $W_{\sqrt3 P+\lambda_3}$
have lowest conformal weights $h_s,h_s+3-s,h_s+3-s$,
where
\begin{equation}\label{eq:p2a2weights}
    h_s=h(e^{s\rho/\sqrt3})
    =\frac{s(s-4)}3~,\qquad s=0,1,2~.
\end{equation}
We thus recover precisely the three lowest conformal
weights allowed by~\eqref{eq:p2a2allowedweights}.
These also agree with the conformal weights of the
three character solutions of the modular differential
equation in~\cite[Table~9]{Chen:PaperI}.

\subsection{Free-field realization and the $R$-filtration}
\label{sec:a2freefields}

\begin{table}[t]
\centering
\begin{tabular}{|c|ccc|}
\hline
             & $h$ & $R$ & $r$ \\ \hline
$\stress$    & $2$ & $1$ & $0$ \\
$W$          & $3$ & $2$ & $0$ \\
$U_i$        & $3$ & $2$ & $2-i$ \\
$V^i$        & $3$ & $2$ & $i-2$ \\
$\partial$   & $1$ & $0$ & $0$ \\
\hline
\end{tabular}
\caption{Quantum numbers of the strong generators of the
$\SU(3)\times\SU(2)$ VOA and the holomorphic derivative,
with $i=1,2,3$.}
\label{tab:a2R}
\end{table}

We now give a free-field realization of the eight strong
generators and use the prescription of Section~\ref{sec:compareR}
to recover the Macdonald index.

Following Section~\ref{screens}, we introduce two bosons
$\phi_i$ corresponding to the basis $-\sqrt3\omega_i$ of
$\sqrt3 P(A_2)$, with OPEs
\begin{equation}
    \phi_i(z)\phi_j(w)\sim(1+\delta_{ij})\log(z-w)~.
\end{equation}
We write
\begin{equation}\label{eq:twobosonnotation}
    X=\partial\phi_1~,\qquad Y=\partial\phi_2~,\qquad
    E_{a,b}={:}e^{a\phi_1+b\phi_2}{:}~,
\end{equation}
We fix the relative signs of the vertex operators by
the convention
\begin{equation}
    E_{a,b}(z)E_{a',b'}(w)
    \sim (-1)^{ba'}(z-w)^{2aa'+ab'+ba'+2bb'}
    E_{a+a',b+b'}(w)+\ldots~.
\end{equation}
By~\eqref{weights}, the conformal weight of $E_{a,b}$ is
\begin{equation}\label{eq:a2exponentialweight}
    h(E_{a,b})=a^2+ab+b^2+2(a+b)~.
\end{equation}

The stress tensor and the singlet $W$ are given by
\begin{align}
        \stress&=\frac{X^2-XY+Y^2-2\partial X-2\partial Y}{3}~,
        \label{eq:a2stress}\\
    W&=\frac{XY(X-Y)-2X\partial X+2Y\partial Y
        +X\partial Y-Y\partial X
        +2\partial^2(X-Y)}{6}~,\label{eq:a2singlet}
\end{align}
where normal ordering in the elementary bosons is understood.
The two triplets are obtained by acting with the long
screenings $S_1=(E_{-2,1})_{(0)}$ and
$S_2=(E_{1,-2})_{(0)}$ on the lowest-weight states
\begin{equation}\label{eq:a2triplets}
    U_1=\tfrac13 E_{1,0}~,\qquad
    V^3=-\tfrac13 E_{0,1}~.
\end{equation}
For instance, $U_2=S_1U_1$ and $U_3=S_2U_2$.
One can check by Wick contractions that these fields
reproduce the OPEs~\eqref{eq:p2a2generalOPE}.

\paragraph{The quantum numbers of the generators.}
Refining the BRST computation by ghost number and using
$g=-2r$, we find that the seven primaries have multiplicities
$2,3,2$ at $r=-1,0,1$, respectively. In the free-field
realization these charges are reproduced by assigning
\begin{equation}\label{eq:a2rcharge}
    r(E_{a,b})=a+b~,\qquad r(X)=r(Y)=0~.
\end{equation}
Both long screenings decrease $r$ by one. It follows
from~\eqref{eq:a2triplets} that
\begin{equation}
    r(U_i)=2-i~,\qquad r(V^i)=i-2~.
\end{equation}

To determine the $R$-weights of the seven primaries, we
subtract the contribution of $\partial\stress$ from the
coefficient of $q^3$ in~\eqref{mac}, obtaining
\begin{equation}\label{eq:a2macprimaries}
    I_3(T)-T=2T+3T^2+2T^3~.
\end{equation}
Together with the $r$-charges and the fact that conjugation
preserves $R$ and reverses $r$~\cite{ArabiArdehali:2025fad},
this fixes $R=2$ for all seven primaries.

Interestingly, these $R$-weights admit a simple interpretation
in terms of free fermions. Following Section~\ref{frames},
we introduce three orthonormal bosons $\Phi_i$ and write
\begin{equation}\label{eq:a2fermionization}
    \phi_1=\Phi_1+\Phi_2~,\qquad
    \phi_2=\Phi_1+\Phi_3~.
\end{equation}
We can then express all eight generators in terms of the
free fermions $\psi_i^\pm={:}e^{\pm\Phi_i}{:}$. Let
$N_{\rm min}(A)$ denote the smallest number of fermions
appearing in a nonzero monomial in the free-field expression
for $A$, irrespective of the number of derivatives.
For instance, $U_1=\tfrac13(\psi_1^+\psi_2^+)$ up to
an overall sign. We find that $N_{\rm min}=2$ for all
eight generators. Their $R$-weights are thus reproduced
by the simple prescription
\begin{equation}\label{eq:a2fermionicR}
    R(A)=h(A)-\tfrac12N_{\rm min}(A)~.
\end{equation}
We will encounter the same prescription in the next example.
The quantum numbers of the generators are summarized in
Table~\ref{tab:a2R}.

\paragraph{The $R$-filtration.}
For composite operators and descendants we follow the
prescription of Section~\ref{sec:compareR}, with the
assignments in Table~\ref{tab:a2R}. At each conformal
weight we evaluate normal-ordered products of the generators
and their derivatives in increasing order of assigned
$R$-weight, retaining only those that are linearly independent
of the preceding ones. All null relations are automatically
taken into account in the free-field realization.

The first nontrivial example occurs at $h=6$. Adding the
$R$-weights of the two factors would give $R=4$ for
$(U_1U_2)$. However, a simple free-field computation gives
\begin{equation}\label{eq:a2Rdrop}
    (U_1U_2)=\tfrac16\partial^3 V^3
       -\tfrac12\partial(\stress V^3)~,
\end{equation}
so that this operator already appears at $R=3$.
On the other hand, $(U_1V^1)$ is independent of all
operators of assigned $R$-weight at most three and first
appears at $R=4$.

Counting the resulting states with weight $q^hT^{R+r}$,
we obtain
\begin{equation*}
\begin{aligned}
    \cI_{\rm Mac}(q,T)
    ={}&1+q^2T+q^3(3T+3T^2+2T^3)
        +q^4(3T+4T^2+2T^3)\\
       &+q^5(3T+6T^2+5T^3+2T^4)\\
       &+q^6(3T+9T^2+9T^3+5T^4)+O(q^7)~.
\end{aligned}
\end{equation*}
We find agreement with the independent gauge-theory
computation~\eqref{macgauge} through $q^{16}$. Since all states are bosonic, this establishes that our
prescription reproduces the physical $R$-filtration through
$h=16$. Through $h=8$, we have also verified this directly
in the BRST realization, starting with representatives
of the eight strong generators in terms of the symplectic
bosons and fermionic ghosts, as explained in
Section~\ref{sec:compareR}.

Finally, since all seven primaries have the same
$R$-weight, the $G_2$ symmetry preserves the $R$-filtration
throughout the range we have checked.

\section{The $\USp(4)$ theory with a half-hypermultiplet in the $\rep{16}$}
\label{sec:usp4}

Theory (i) of Table~\ref{menu} has gauge group $\USp(4)$ and
a single half-hypermultiplet in the $\rep{16}$. With $n_v=10$
and $n_h=8$ we have $c_{\rm 2d}=-28$, and the Schur index
was conjectured to be~\cite{Chen:PaperI}
\begin{equation}\label{eq:usp4schurlow}
    \begin{aligned}
    \cI_{\rm Schur}(q)
    &=q^{-7/6}\left(\frac{\eta(5\tau)-\eta(\tau)^5}{5\eta(\tau)}\right)\\
    &=1-q^2+2q^3+2q^4+4q^5+q^6+O(q^7)~.
    \end{aligned}
\end{equation}
In \cite{Chen:PaperI} we attributed the coefficient of $q^2$
to the stress tensor and two fermionic primaries $\Lambda_\pm$.
At order $q^3$, subtracting the contributions of
$\partial\stress$ and $\partial\Lambda_\pm$ leaves three
bosonic primaries $W_{ab}=W_{ba}$, with $a,b=\pm$. Assuming that these six
fields strongly generate the VOA, we determined their OPEs
by imposing Jacobi identities, established $C_2$-cofiniteness
and studied the modular properties of the vacuum character.

The singular OPEs of $\Lambda_\pm$ give the remaining four fields,
and a null relation at $h=6$ allows us to
exclude additional strong generators. We will then give a
free-field realization of the VOA as a subalgebra of
$bc_2\otimes\SF_1$ and study its $R$-filtration.

\subsection{The spectrum through weight eight}
\label{usp4gauge}

Unlike in the previous example, cancellations between bosons
and fermions occur already at $h=2$. Computing the relative
BRST cohomology using~\eqref{eq:jetcohomology}, we find
the following spectrum through $h=8$,
\begin{equation}\label{eq:usp4bounds}
\renewcommand{\arraystretch}{1.2}
    \begin{array}{|l|rrrrrrrrr|}
        \hline
        h&0&1&2&3&4&5&6&7&8\\ \hline
        \text{Bosons}&1&0&1&4&6&12&19&32&57\\
        \text{Fermions}&0&0&2&2&4&8&18&30&52\\ \hline
        I_h(1)&1&0&-1&2&2&4&1&2&5\\
        \hline
    \end{array}
\end{equation}
The last row gives the difference between the numbers
of bosons and fermions at each weight, in agreement with
the Schur index~\eqref{eq:usp4schurlow}.

At $h=2$, besides the stress tensor, we find two
fermionic primaries $\Lambda_\pm$. Refining the BRST computation by
ghost number gives $r(\Lambda_\pm)=\pm1/2$. At $h=3$, the two fermionic states are
$\partial\Lambda_\pm$. Of the four bosons,
one is $\partial\stress$ and the remaining three can be
chosen to be primary. We will see that all three appear in the
OPEs of $\Lambda_\pm$.

\subsection{Bootstrapping the OPEs}
\label{sec:usp4opes}

The two-point pairing on BRST cohomology is
nondegenerate~\cite[Theorem~4.1]{Beem:2025guj}. With the
normalization of~\cite[eq.~(4.23)]{Chen:PaperI}, the
Virasoro Ward identities fix the coefficients of
$\stress$ and $\partial\stress$, giving
\begin{equation}\label{eq:hl-lambdas}
    \Lambda_a(z)\Lambda_b(0)\sim
    -\frac{7\epsilon_{ab}}{z^4}
    +\frac{\epsilon_{ab}\stress}{z^2}
    +\frac{W_{ab}+\tfrac12\epsilon_{ab}\partial\stress}{z}~,
\end{equation}
where $\epsilon_{+-}=-\epsilon_{-+}=1$. By skew symmetry,
the primary part of the simple pole is
\begin{equation}\label{eq:usp4lambdaope}
    W_{ab}=\tfrac12\big((\Lambda_a)_{(0)}\Lambda_b
                         +(\Lambda_b)_{(0)}\Lambda_a\big)~.
\end{equation}

The Jacobi identity for three fermions fixes the third-order
pole in the OPE of $W_{ab}$ with $\Lambda_c$,
\begin{equation}\label{eq:usp4third}
    F_{ab,c}\equiv(W_{ab})_{(2)}\Lambda_c
    =2\epsilon_{ac}\Lambda_b+2\epsilon_{bc}\Lambda_a~.
\end{equation}
In particular, all three $W_{ab}$ are nonzero. Since they
have distinct $r$-charges, they account for the three
weight-three primaries found above.

At $h=4$, the four Virasoro descendants
$\partial^2\Lambda_\pm$ and $(\stress\Lambda_\pm)$
account for all four fermionic states in~\eqref{eq:usp4bounds}.
The remaining singular terms are therefore fixed by
acting with $L_1$ and $L_2$ on the OPE,
\begin{equation}
    W_{ab}(z)\Lambda_c(0)\sim
    \frac{F_{ab,c}}{z^3}
    +\frac{3\partial F_{ab,c}}{4z^2}
    +\frac{\tfrac38\partial^2F_{ab,c}
    -\tfrac14(\stress F_{ab,c})}{z}~.
\end{equation}
Finally, since a residue acts as a graded derivation,
we can use~\eqref{eq:usp4lambdaope} to determine the
$WW$ OPEs from the two OPEs above. We thus recover all
the OPEs of~\cite[eq.~(4.23)]{Chen:PaperI} using only
the spectrum through $h=4$.

These OPEs exhibit an $\mathfrak{sl}_2$ symmetry under
which the fermions form a doublet, the $W_{ab}$ form a
triplet and the stress tensor is a singlet, in agreement
with~\cite[Proposition~4.6]{Beem:2025guj}. We normalize
the Cartan generator to measure the four-dimensional
$\U(1)_r$ charge.

\subsection{Strong generation}
\label{usp4top}

Let $\mathcal U$ be the subalgebra of the BRST cohomology
$\mathcal V$ strongly generated by $\stress$,
$\Lambda_\pm$ and $W_{ab}$. As in
Section~\ref{sec:a2strong}, to establish strong generation
it suffices to exclude the possibility that
$\mathcal V/\mathcal U$ is a nonzero $\mathcal U$-module
of positive lowest weight. For this purpose we will need
a single null relation at $h=6$.

\paragraph{The weight-six singlet.}
The BRST computation tells us that there can be no
more bosons or fermions at each weight than listed
in~\eqref{eq:usp4bounds}. Using the OPEs above, we compute
the two-point matrices of the bosonic and fermionic states
separately. Their ranks agree with the corresponding entries
in~\eqref{eq:usp4bounds} through $h=6$, confirming the spectrum.
In particular, at $h=6$ there are eleven
bosons of charge zero and four of charge one, leaving
seven $\mathfrak{sl}_2$ singlets.

On the other hand, we can construct eight singlets from
the six generators. Besides the four Virasoro descendants
of the vacuum, there are three states involving a pair
of fermions and one involving a pair of triplets.
Suppressing the vacuum, we write
\begin{equation}\label{eq:usp4bilinears}
\begin{aligned}
    Q_{ij}&=\Lambda_{+,-i}\Lambda_{-,-j}
           -\Lambda_{-,-i}\Lambda_{+,-j}~,\\
    \mathcal S&=W_{++,-3}W_{--,-3}+W_{--,-3}W_{++,-3}
                 -2W_{+-,-3}W_{+-,-3}~.
\end{aligned}
\end{equation}
The unique null relation among these states is obtained
by computing their Gram matrix,
\begin{equation}\label{eq:usp4nullmain}
\begin{aligned}
    0={}&-26L_{-6}+29L_{-4}L_{-2}+7L_{-3}^2-5L_{-2}^3\\
        &-12L_{-2}Q_{22}+32Q_{42}+4Q_{33}+8\mathcal S~.
\end{aligned}
\end{equation}

\paragraph{Lowest weights.}
The zero mode of the null relation~\eqref{eq:usp4nullmain}
must vanish on every $\mathcal U$-module and thus constrains
its lowest weight.
Consider an ordinary untwisted $\mathcal U$-module of lowest
weight $h>0$. On its finite-dimensional lowest-weight
space $H$, the OPEs give
$\{\Lambda_{a,0},\Lambda_{b,0}\}=W_{ab,0}$ and
\begin{equation}\label{eq:usp4raise}
\begin{aligned}
    \relax [W_{+-,0},\Lambda_{\pm,0}]
        &=\pm\tfrac12(h+1)\Lambda_{\pm,0}~,\\
    [W_{++,0},W_{--,0}]
        &=-2(h+1)W_{+-,0}~.
\end{aligned}
\end{equation}
Let $\lambda$ be an eigenvalue of $W_{+-,0}$ on $H$
with maximal real part, and choose a corresponding eigenvector
$|h,\lambda\rangle\in H$, so that
\begin{equation*}
    L_0|h,\lambda\rangle=h|h,\lambda\rangle~,\qquad
    W_{+-,0}|h,\lambda\rangle=\lambda|h,\lambda\rangle~.
\end{equation*}
By the first commutator in~\eqref{eq:usp4raise},
$\Lambda_{+,0}$ raises $\lambda$ by $(h+1)/2$ and must
therefore annihilate $|h,\lambda\rangle$.

To see why $\operatorname{Re}\lambda\geq0$, take the
trace of the second commutator in~\eqref{eq:usp4raise} over $H$.
Since the trace of a commutator vanishes and $h+1\neq0$,
we have $\operatorname{tr}_H W_{+-,0}=0$. Thus the real parts
of the eigenvalues of $W_{+-,0}$ sum to zero, so the largest
of them must be nonnegative.

Acting on this state with the zero mode of
\eqref{eq:usp4nullmain}, we find
\begin{equation}\label{eq:usp4quadratic}
    16\lambda^2+(28h+24)\lambda+h(h+1)(5h+6)=0~.
\end{equation}
For $h>0$, both roots have strictly negative real parts,
a contradiction. It follows that $\mathcal V/\mathcal U=0$.
The same argument excludes any nonzero proper ideal.
Thus the VOA is simple and, by closure of the singular
OPEs, strongly generated by $\stress$, $\Lambda_\pm$
and $W_{ab}$.

\subsection{Free-field realization and the $R$-filtration}
\label{sec:usp4free}
\label{sec:usp4R}

Following Sections~\ref{frames} and~\ref{unstableorbits},
we introduce a $bc_2$ system and a pair of symplectic
fermions $(\eta,\partial\xi)$, with OPEs
\begin{equation}
    b(z)c(w)\sim\frac1{z-w}~,\qquad
    \eta(z)\partial\xi(w)\sim\frac1{(z-w)^2}~.
\end{equation}
We assign $r(b)=r(\eta)=-1/2$ and
$r(c)=r(\partial\xi)=1/2$.

Recall that the stress tensor and the three bosons
$W_{ab}$ appear in the singular OPEs of the two
fermions $\Lambda_\pm$. It thus suffices to find
free-field expressions for the latter. Making an
ansatz compatible with their conformal weights and
$r$-charges and imposing~\eqref{eq:hl-lambdas},
we find the following realization,
\begin{equation}\label{eq:usp4freegenerators}
\begin{aligned}
    \stress&=-2bc'-b'c-\eta\xi'~,\\
    \Lambda_-&=b+\eta'-\tfrac23bc\eta~,\\
    W_{--}&=\tfrac43 b\eta-\tfrac49\eta\eta'~,
\end{aligned}
\end{equation}
and
\begin{equation}\label{eq:usp4freeplus}
\begin{aligned}
    8\Lambda_+&=c'''-9\xi''+6bc\xi'
       -2cc'\eta''-6cc''\eta'-4cc'''\eta\\
      &\quad+6c\eta\xi''+6c\eta'\xi'
       -6c'c''\eta+12c'\eta\xi'~.
\end{aligned}
\end{equation}
Here primes denote holomorphic derivatives and normal
ordering in the elementary fields is understood, with
products ordered from the right. The remaining two
generators $W_{+-}$ and $W_{++}$ follow
from~\eqref{eq:usp4lambdaope}.

\paragraph{Identification of the VOA.}
Let $\mathcal U_{\rm f}$ denote the vertex subalgebra
of $bc_2\otimes\SF_1$ generated by these six fields.
By Wick contractions, one can check that they reproduce
the singular OPEs of Section~\ref{sec:usp4opes} and
satisfy the null relation~\eqref{eq:usp4nullmain}.

We can now repeat the argument of
Section~\ref{sec:a2strong}. Consider the subalgebra
of $\mathcal V\oplus\mathcal U_{\rm f}$ generated by
pairs of corresponding fields. Since their singular
OPEs agree, the paired fields strongly generate this
subalgebra and its weight-zero space is spanned by
$(\mathbf1,\mathbf1)$. Both projections are surjective.
A nonzero kernel of either projection would have
positive lowest weight, which is excluded
by~\eqref{eq:usp4quadratic}, since the paired fields
also satisfy~\eqref{eq:usp4nullmain}. We thus obtain
\begin{equation}\label{usp4iso}
    \boxed{
    \mathcal V[\mathcal T_{\USp(4)}]
    \cong\mathcal U_{\rm f}
    \subset bc_2\otimes\SF_1
    }~.
\end{equation}

\begin{table}[t]
\centering
\renewcommand{\arraystretch}{1.25}
\begin{tabular}{|c|ccc|}
\hline
               & $h$ & $R$ & $r$ \\ \hline
$\stress$      & $2$ & $1$ & $0$ \\
$\Lambda_\pm$  & $2$ & $\frac32$ & $\pm\frac12$ \\
$W_{\pm\pm}$   & $3$ & $2$ & $\pm1$ \\
$W_{+-}$       & $3$ & $2$ & $0$ \\
$\partial$     & $1$ & $0$ & $0$ \\
\hline
\end{tabular}
\caption{Quantum numbers of the strong generators of the
$\USp(4)$ VOA and the holomorphic derivative.}
\label{tab:usp4R}
\end{table}

\paragraph{The $R$-filtration.}
The $R$-weights of the strong generators, determined
directly in the BRST realization, are summarized in
Table~\ref{tab:usp4R}. Interestingly, as in the
$\SU(3)\times\SU(2)$ example, they are reproduced
by the free-field prescription~\eqref{eq:a2fermionicR},
\begin{equation}
    R(A)=h(A)-\tfrac12N_{\rm min}(A)~.
\end{equation}
Indeed, both $\Lambda_\pm$ contain terms linear in
the free fermions, while the stress tensor and the
three $W_{ab}$ contain bilinear terms.

Using these $R$-weights and following the prescription
of Section~\ref{sec:compareR}, we compute the refined
vacuum supercharacter in the free-field realization.
We find
\begin{equation}\label{eq:usp4maclow}
\begin{aligned}
    \sum_{h,R,r}q^hT^{R+r}
    \operatorname{sdim}\operatorname{gr}_R\mathcal V_{h,r}
    ={}&1-q^2T^2+(q^3+q^4)(T+T^3)\\
       &+q^5(T+T^2+T^3+T^4)\\
       &+q^6(T+T^2-T^5)\\
       &+q^7(T+T^2+T^4-T^5)\\
       &+q^8(T+2T^2+2T^4-T^5+T^6)+O(q^9)\\
    ={}&\cI_{\rm Mac}(q,T)+O(q^9)~,
\end{aligned}
\end{equation}
in agreement with the Macdonald index computed in
gauge theory using~\eqref{macgauge}.

We have also verified directly in the BRST realization
that this prescription reproduces the physical
$R$-filtration through $h=8$, keeping track of bosonic
and fermionic states separately. This provides a
stronger check in view of the substantial cancellations
in the index. For instance, at $h=8$, the $57$ bosonic
and $52$ fermionic states in~\eqref{eq:usp4bounds}
contribute only five units to the Schur index.
\section{The \texorpdfstring{$\USp(8)\times\SO(6)$}{USp(8) x SO(6)} theory}\label{sec:vi}

The last sporadic theory, entry (vi) of Table~\ref{menu}, has
two half-hypermultiplets $Q$ and $\Phi$ in $(\rep8,\rep6)$ and
$(\rep{48},\rep1)$, respectively. Here $\rep{48}$ is the traceless
third exterior power of the fundamental of $\USp(8)$. With
$n_v=51$ and $n_h=48$ we have $c_{\rm 2d}=-150$ and
\begin{equation}\label{eq:vi-indices}
 \cI_{\rm Schur}(q)=1+q^2+q^3+2q^4+9q^5+12q^6+17q^7+O(q^8)~.
\end{equation}
The first seven primaries occur at weight five. As in the
$\SU(3)\times\SU(2)$ theory, their OPEs give rise to the
octonionic cross product. In this example we also find a
bosonic primary at weight six and at least two fermionic
primaries at weight seven.

Having established in Section~\ref{vihiggs} that the
reduced Higgs branch is a point, we now turn to the VOA.
We use the low-lying spectrum and a few OPE coefficients
to test a free-field realization in terms of three fermion
pairs. Finally, we compare the $R$-weights suggested by the
free fields with the Macdonald index and discuss the modular
properties of the Schur index.

\subsection{The low-lying spectrum and OPEs}
\label{sec:vi-spectrum}

\label{eq:vi-seven}
We compute the relative BRST cohomology through $h=7$.
We find only the vacuum family below $h=5$ and no
fermionic operators through $h=6$. Subtracting Virasoro
descendants leaves seven bosonic primaries at $h=5$
and a single bosonic primary at $h=6$.

Interestingly, the Schur index already implies the
existence of fermionic primaries at $h=7$. Indeed,
the Virasoro descendants of the vacuum and the eight
primaries above account for nineteen bosonic states,
whereas the coefficient of $q^7$ in
\eqref{eq:vi-indices} is only seventeen. There must
therefore be at least two fermions. The relative BRST
computation shows that this bound is saturated.%
\footnote{At $h=7$, the relative BRST complex contains
$71\,085$ bosonic and $71\,068$ fermionic cochains.
Filtering by the number of letters, we obtain lower
bounds of $35\,533$ on the ranks of the leading
differential in each direction, by computing ranks
modulo $1009$. This leaves at most nineteen bosonic
and two fermionic cohomology classes.}
Since there are no fermions at lower weights, both
fermions are necessarily Virasoro primaries.

Recall that each gauging gives rise to an
$\mathfrak{sl}_2$ under which $(b,\partial c)$
transforms as a doublet~\cite[Proposition~4.6 and
Remark~4.18]{Beem:2025guj}. We denote the doublet
indices associated with the $\USp(8)$ and $\SO(6)$
gaugings by $\alpha=\pm$ and $\dot\alpha=\pm$,
respectively. In either case, the signs $-$ and $+$
correspond to ghost numbers $-1$ and $+1$, carried
by $b$ and $\partial c$, respectively. The two
ghost numbers $g_{\rm sp}$ and $g_{\rm so}$ are
related to the four-dimensional $\U(1)_r$ charge
by $g_{\rm sp}+g_{\rm so}=-2r$.

Table~\ref{tab:vi-generators} lists the additional strong
generators through $h=7$, organized by the two ghost numbers.
\begin{table}[t]
\centering
\renewcommand{\arraystretch}{1.25}
\setlength{\tabcolsep}{10pt}
\begin{tabular}{|c|c|c|c|}
    \hline
    $h$ & Generator
      & $\mathfrak{sl}_2\oplus\mathfrak{sl}_2$
      & Statistics \\ \hline
    $5$ & $E_{\alpha\beta}=E_{\beta\alpha}$
      & $(\rep3,\rep1)$ & Bosonic \\
    $5$ & $G_{\alpha\dot\alpha}$
      & $(\rep2,\rep2)$ & Bosonic \\
    $6$ & $O$ & $(\rep1,\rep1)$ & Bosonic \\
    $7$ & $\Psi_{\dot\alpha}$
      & $(\rep1,\rep2)$ & Fermionic \\ \hline
\end{tabular}
\caption{Strong generators of the $\USp(8)\times\SO(6)$
VOA through $h=7$, excluding the stress tensor.}
\label{tab:vi-generators}
\end{table}
At $h=7$, the two fermionic primaries have ghost
numbers $(0,\pm1)$ and hence form a doublet under
the second $\mathfrak{sl}_2$.

All these primaries must be included among the strong
generators, since the first normal-ordered product
of two nontrivial primaries occurs at $h=10$, while
normal ordering with the stress tensor gives only
Virasoro descendants.

\paragraph{The $G_2$ symmetry of the three-point functions.}
\label{vi-gauge-four}
The seven weight-five primaries furnish precisely
the decomposition of the $\rep7$ of $G_2$ under
$\mathfrak{sl}_2\oplus\mathfrak{sl}_2$. Remarkably,
their three-point functions also respect this larger
symmetry.

As in Section~\ref{sec:p2su3su2}, let $B(u,v)$ denote
the two-point coefficient of two primaries and
$u\times v$ the projection of their OPE onto the
space of weight-five primaries, which now occurs
in the fifth-order pole. We find
\begin{equation}\label{eq:hl-vi-cross}
    u\times(u\times v)
    =\tfrac1{21}\big(B(u,u)v-B(u,v)u\big)~.
\end{equation}
Thus we again recover the $G_2$-invariant cross
product on the imaginary octonions
~\cite{Springer:Octonions,Baez:Octonions},
now with bilinear form $-B/21$.

Let us briefly explain how this result is obtained.
Once the two-point functions are fixed, the two
$\mathfrak{sl}_2$ symmetries and the antisymmetry
of the three-point coefficients leave only two
independent OPE coefficients among the weight-five
primaries, namely $C_{GG}{}^E$ and $C_{EE}{}^E$.
The key observation is that the BRST cohomology
contains no states with the quantum numbers required
to appear in the singular terms of the following
two OPEs,
\begin{equation}\label{vi-regular}
    G_{--}(z)G_{+-}(0)\sim0~,\qquad
    E_{--}(z)G_{--}(0)\sim0~.
\end{equation}
Consequently, the corresponding zero modes commute.
Acting with them in either order on the weight-five
primaries and using the Virasoro Ward identities
to account for the vacuum descendants fixes both
OPE coefficients.

More explicitly, choosing the normalization
$B(G_{--},G_{++})=-1$ and
$E_{\alpha\beta}=G_{\alpha-}\times G_{\beta+}$,
we find
\begin{equation}\label{eq:vi-zero}
    B(E_{+-},E_{+-})=\tfrac1{21}~,\qquad
    E_{--}\times E_{++}=-\tfrac2{21}E_{+-}~.
\end{equation}
Together with $\mathfrak{sl}_2\oplus\mathfrak{sl}_2$
covariance and the antisymmetry of the three-point
coefficients $B(u\times v,w)$, these relations
determine all the products among the seven primaries.
One can then verify~\eqref{eq:hl-vi-cross} by direct
substitution.

\subsection{Free-field realization and the $R$-filtration}
\label{sec:vi-free}

Since $n_v-n_h=3$ and $c_{\rm 2d}=-150$, the discussion
of Sections~\ref{frames} and~\ref{unstableorbits} suggests
a free-field realization in terms of a $bc_4$ system
and two pairs of symplectic fermions $(\eta,\partial\xi)$
and $(\chi,\partial\zeta)$. We assign $r=-1/2$ to
$b,\eta,\chi$ and $r=1/2$ to $c,\partial\xi,\partial\zeta$.
In what follows, we use hats to denote the free-field
counterparts of the operators constructed in the gauge
theory.

Recall from Section~\ref{sec:vi-spectrum} that the stress
tensor and the three weight-five primaries $E_{\alpha\beta}$
appear in the singular OPEs of the $G_{\alpha\dot\alpha}$.
We will see that the same is true of the weight-six
singlet $O$. It is therefore natural to begin by
constructing free-field expressions for the four
weight-five bosons $G_{\alpha\dot\alpha}$ and the
two weight-seven fermions $\Psi_{\dot\alpha}$.

More precisely, we conjecture that
\begin{equation}\label{eq:vi-proposal}
    \boxed{\mathcal V[\mathcal T_{\USp(8)\times\SO(6)}]
{\cong}
    \big\langle \widehat G_{\alpha\dot\alpha},
    \widehat\Psi_{\dot\alpha}\big\rangle_{\rm VOA}
    \subset bc_4\otimes\SF_2}~,
\end{equation}
where the right-hand side denotes the smallest vertex
subalgebra containing these six fields. In particular,
we allow ourselves to take both singular OPEs and
normal-ordered products of these fields and their
derivatives. As we will see, the resulting algebra
requires a considerably larger set of strong generators.

Unlike in the previous two examples, we have not been able
to establish this identification. We will nevertheless
provide evidence for it by comparing OPE coefficients
computed independently in the gauge theory and in the
proposed free-field realization.

\paragraph{Constructing the generators.}
Bosonizing the three fermion pairs as in
Section~\ref{frames}, with $(j_1,j_2,j_3)=(4,1,1)$,
we write $V_{a,b,c}=V_{(a,b,c)}$ and
$(X,Y,Z)=(X_1,X_2,X_3)$. The two Cartan charges of
$V_{a,b,c}$ are $(-a-b,-c)$. The dotted
$\mathfrak{sl}_2$ rotates the two symplectic fermions
$\chi$ and $\partial\zeta$~\cite{Kausch:2000fu},
with raising operator
$\mathcal E_{\rm so}=\tfrac12(V_{0,0,-2})_{(0)}$.

In this notation, our proposed free-field realization
takes the form
\begin{align}
    \widehat G_{--}
    &=V_{1,0,1}
    +\big[\tfrac23(A^3-3A\partial A+\partial^2 A)
    +Y(A^2-\partial A)\big]V_{0,1,1}~,\nonumber\\
    \widehat E_{--}
    &=80\big[V_{1,1,0}
    +(A^2-\partial A+2AZ)V_{0,2,0}\big]~,\nonumber\\
    \widehat G_{\alpha+}
    &=\mathcal E_{\rm so}\widehat G_{\alpha-}~,
    \label{eq:vi-G}\\
    \widehat E_{\alpha\beta}
    &=\widehat G_{\alpha-}\times\widehat G_{\beta+}~,
    \nonumber\\
    \widehat\Psi_+
    &=\mathcal E_{\rm so}\widehat\Psi_-~,
    \nonumber
\end{align}
where $A=X-2Y-Z$ and normal ordering in the elementary
bosons is understood. The considerably longer expressions
for $\widehat G_{+-}$ and $\widehat\Psi_-$ are given
in the accompanying electronic files.

Let us briefly explain how we arrived at these expressions.
The simplest candidate for $\widehat G_{--}$ is
$b\chi$, which has the correct weight and charges
but fails to reproduce the fifth-order pole in its
OPE with $b\partial\zeta$. Adding a general level-three
descendant of $V_{0,1,1}=\eta\chi$ and imposing
Virasoro primarity and the required pole structure
gives the first two lines of~\eqref{eq:vi-G}.
Similarly, $\widehat G_{+-}$ is fixed up to normalization
by primarity, the dotted lowest-weight condition and
the regularity of its OPE with $\widehat G_{--}$,
as in~\eqref{vi-regular}.

For the weight-seven fermions, we make the additional
assumption that the $G_2$ symmetry of the three-point
functions extends to the full VOA, with $\widehat\Psi_\pm$
transforming as singlets. If we further assume that the
first fermionic $\rep7$ occurs at $h=10$, their OPEs
with the seven weight-five primaries can have at most
a double pole. Remarkably, this condition, together
with primarity and the dotted lowest-weight condition,
fixes $\widehat\Psi_-$ up to normalization.

We choose the normalizations
$B(\widehat G_{-+},\widehat G_{+-})=1$ and
$B(\widehat\Psi_-,\widehat\Psi_+)=1$.

\paragraph{Comparison with the gauge theory.}
In constructing the free-field realization above,
we have used only a subset of the OPE constraints
obtained from the gauge theory. It is therefore
interesting to see whether we reproduce the remaining
OPE coefficients. In particular, we have yet to
compare any three-point functions involving the
weight-seven fermions.

Recall that our free-field Cartan charges are opposite
to the gauge ghost numbers. Accordingly, we make
the identifications
\begin{equation}\label{eq:vi-map}
\begin{aligned}
    G_{\alpha\dot\alpha}&\longmapsto
    \widehat G_{\bar\alpha\,\overline{\dot\alpha}}~,
    & E_{\alpha\beta}&\longmapsto
    -\widehat E_{\bar\alpha\bar\beta}~,\\
    \Psi_-&\longmapsto\widehat\Psi_+~,
    & \Psi_+&\longmapsto-\widehat\Psi_-~,
\end{aligned}
\end{equation}
where a bar denotes reversal of a sign. The minus
sign in the identification of the $E$'s follows
from the antisymmetry of the dotted invariant tensor,
while the relative sign between the two fermions
ensures that their two-point function is preserved.

With these identifications, we reproduce all the
two- and three-point functions of the seven weight-five
primaries and, in particular, the octonionic cross
product~\eqref{eq:hl-vi-cross}.

A further nontrivial check comes from the weight-six
singlet $O$, which appears in the OPEs of both the
weight-five bosons and the weight-seven fermions.
Let us first determine its couplings in the gauge
theory. We normalize $O$ so that it appears with
coefficient $-1$ in the fourth-order pole of
$G_{--}(z)G_{++}(0)$. Using the regular
OPEs~\eqref{vi-regular} and repeating the argument
of Section~\ref{sec:vi-spectrum} with modes $\pm1$
to probe the weight-six states, we find
\begin{equation}\label{eq:vi-Onorm}
    B(O,O)=-\frac{47190}{1034537}~,\qquad
    C_{E_{--}E_{++}}{}^O=-\frac{2}{21}~.
\end{equation}
Similarly, evaluating the commutators of the $G$
modes on $\Psi_-$ gives
\begin{equation}\label{eq:vi-psicoupling}
    C_{\Psi_-\Psi_+}{}^O=-\frac{168}{143}~.
\end{equation}

Turning to the free-field realization, we recover
the same two-point function for $\widehat O$.
Interestingly, the three OPEs involving $\widehat O$
also contain a common weight-eight primary
$\widehat X$. We summarize the corresponding OPE
coefficients below, displaying only the primary
contributions at these two weights and fixing the
normalization of $\widehat X$ by the second OPE.
\begin{equation}\label{vi-singlet-OPEs}
\renewcommand{\arraystretch}{1.4}
\begin{array}{|c|c|c|}\hline
    \text{OPE} & h=6 & h=8 \\ \hline
    \widehat G_{--}(z)\widehat G_{++}(0)
    &-\widehat O & \tfrac{21}{2}\widehat X\\
    \widehat E_{--}(z)\widehat E_{++}(0)
    &-\tfrac{2}{21}\widehat O & \widehat X\\
    \widehat\Psi_-(z)\widehat\Psi_+(0)
    &-\tfrac{168}{143}\widehat O
    &-\tfrac{1176}{143}\widehat X\\ \hline
\end{array}
\end{equation}
All three entries at $h=6$ agree with the gauge
theory. Particularly encouraging is the agreement
of the coefficient $-168/143$, which provides an
independent check of our proposed free-field
expressions for the two fermions. The entries at
$h=8$ are predictions for the gauge theory.

\paragraph{Strong generators.}
The proposed free-field realization suggests an
enhancement of the automorphism group of the VOA to
$G_2\times SL_2$. It is particularly convenient to
organize the OPEs in terms of representations of
this larger symmetry.

Let $A_a$, $a=1,\ldots,7$, collectively denote the
seven weight-five primaries $E$ and $G$, and write
$B_{ab}=B(A_a,A_b)$ and
$A_a\times A_b=f_{ab}{}^c A_c$. We denote the two
weight-seven fermions by $\Psi_i$, with $i=\pm$,
and take $\epsilon_{-+}=1$. In what follows we
suppress the hats on the free-field generators.

Assuming the above symmetry enhancement, we can
write the singular OPEs in the following form
\begin{align}
    A_a(z)A_b(0)
    &\sim
    \frac{B_{ab}}{z^{10}}
    -\frac{B_{ab}\stress}{15z^8}
    +\frac{f_{ab}{}^c A_c}{z^5}
    +\frac{B_{ab}O}{z^4}
    -\frac{21B_{ab}X}{2z^2}
    +\frac{f_{ab}{}^c Y_c}{z}
    +\ldots~,
    \nonumber\\[4pt]
    A_a(z)\Psi_i(0)
    &\sim
    \frac{F_{ai}}{z^2}+\ldots~,
    \label{eq:vi-generator-opes}\\[4pt]
    \Psi_i(z)\Psi_j(0)
    &\sim
    \epsilon_{ij}\left(
    \frac{1}{z^{14}}
    -\frac{7\stress}{75z^{12}}
    -\frac{168O}{143z^8}
    -\frac{1176X}{143z^6}
    \right)+\ldots~,
    \nonumber
\end{align}
where we have displayed the contributions of the
identity, the stress tensor and the Virasoro primaries
of interest. The ellipses include Virasoro descendants
and normal-ordered products of the generators.
We have chosen the normalizations of $Y$ and $F$
so that the corresponding OPE coefficients are unity.

In addition to the fields identified in the gauge
theory, we thus find a bosonic singlet $X$ at $h=8$,
seven bosonic primaries $Y_a$ at $h=9$ and fourteen
fermionic primaries $F_{ai}$ at $h=10$. Altogether,
this leads us to propose the $33$ strong generators
listed in Table~\ref{tab:hl-vi}.

\begin{table}[t]
\centering
\renewcommand{\arraystretch}{1.25}
\setlength{\tabcolsep}{9pt}
\begin{tabular}{|c|ccccc|}
\hline
    & $h$ & Multiplicity & $R$ & $r$
    & $G_2\times SL_2$ \\ \hline
    $\stress$ & $2$ & $1$ & $1$ & $0$
    & $(\rep1,\rep1)$\\
    $A$ & $5$ & $7$ & $4$ & $0,\pm1$
    & $(\rep7,\rep1)$\\
    $O$ & $6$ & $1$ & $5$ & $0$
    & $(\rep1,\rep1)$\\
    $\Psi$ & $7$ & $2$ & $\tfrac{11}{2}$
    & $\pm\tfrac12$ & $(\rep1,\rep2)$\\
    $X$ & $8$ & $1$ & -- & $0$
    & $(\rep1,\rep1)$\\
    $Y$ & $9$ & $7$ & -- & $0,\pm1$
    & $(\rep7,\rep1)$\\
    $F$ & $10$ & $14$ & --
    & $\pm\tfrac12,\pm\tfrac32$
    & $(\rep7,\rep2)$\\ \hline
\end{tabular}
\caption{Proposed strong generators of the
$\USp(8)\times\SO(6)$ VOA and their quantum numbers.
The fields $\Psi$ and $F$ are fermionic.}
\label{tab:hl-vi}\label{tab:viR}
\end{table}

We have checked that these primaries are linearly
independent modulo Virasoro descendants. Moreover,
normal-ordered products of two non-vacuum primaries
first appear at $h=10$, where they are all bosonic.
Thus none of the fourteen fermions at this weight
can be obtained as a normal-ordered product of
lower-weight generators.

Let us briefly explain how the two $\mathfrak{sl}_2$
symmetries of the gauge theory are embedded in the
proposed larger symmetry. Both sets of seven bosons
at $h=5$ and $h=9$ transform as
$(\rep3,\rep1)\oplus(\rep2,\rep2)$, precisely as
expected from the decomposition of the $\rep7$ of
$G_2$. The additional $SL_2$ would rotate the two
weight-seven fermions and the two copies of the
$\rep7$ at weight ten. Since the dotted
$\mathfrak{sl}_2$ acts on both $G$ and $\Psi$,
it would be identified with the diagonal of the
second $\mathfrak{sl}_2$ in $\mathfrak g_2$ and the
additional $\mathfrak{sl}_2$.

It would be interesting to establish this symmetry
and determine whether the list of strong generators
in Table~\ref{tab:hl-vi} is complete.

\paragraph{The $R$-filtration.}
Let us finally explain how we determined the
$R$-weights listed in Table~\ref{tab:hl-vi}.
Expanding the Macdonald index computed in gauge
theory using~\eqref{macgauge}, we find
\begin{equation}\label{eq:vi-maclow}
\begin{aligned}
    \cI_{\rm Mac}(q,T)
    ={}&1+(q^2+q^3)T+q^4(T+T^2)\\
       &+q^5(T+T^2+2T^3+3T^4+2T^5)\\
       &+q^6(T+2T^2+3T^3+3T^4+3T^5)\\
       &+q^7(T+2T^2+3T^3+5T^4+5T^5+T^6)
       +O(q^8)~.
\end{aligned}
\end{equation}
As in the $\SU(3)\times\SU(2)$ example, the seven
lowest-lying Virasoro primaries $A_a$ have $r$-charges
$-1,0,1$ with multiplicities $2,3,2$, respectively.
Together with the fact that conjugation preserves
$R$ and reverses $r$, the Macdonald index uniquely
fixes $R(A_a)=4$. Similarly, we find $R(O)=5$.

At $h=7$, the direct BRST computation described in
Section~\ref{sec:compareR} gives $R((\stress A_a))=5$.
Subtracting the contributions of the Virasoro descendants
from the coefficient of $q^7$ in~\eqref{eq:vi-maclow},
we find that the primaries contribute $-T^5-T^6$.
Since the only primaries at this weight are the
two fermions $\Psi_\pm$, we conclude that
$R(\Psi_\pm)=11/2$.

The same BRST computation confirms the $R$-weights
of all the primaries through $h=7$. In the present example,
only Virasoro descendants of the vacuum and the
primaries listed in Section~\ref{sec:vi-spectrum}
enter the comparison at these weights. We leave
the determination of the $R$-weights of the remaining
proposed strong generators $X$, $Y$ and $F$ for
future work.

Interestingly, we again recover the $R$-weights
of the two weight-five primaries displayed explicitly
in~\eqref{eq:vi-G} using the free-field
prescription~\eqref{eq:a2fermionicR}. Indeed,
$\widehat G_{--}$ and $\widehat E_{--}$ contain
terms proportional to $b\chi$ and $b\eta$,
respectively. Since the remaining terms carry
different bosonic momenta, neither bilinear can
be cancelled. Thus both fields have $N_{\rm min}=2$,
giving $R=4$, in agreement with the gauge-theory
computation.

\subsection{Modular properties of the vacuum supercharacter}
\label{sec:vi-modular}

Recall from~\cite[Table~9]{Chen:PaperI} that the vacuum
supercharacter of the $\SU(3)\times\SU(2)$ theory admits
a particularly simple expression in terms of Dedekind
eta functions. With $q=e^{2\pi i\tau}$, we have
\begin{equation*}
    \frac19\left(\frac{\eta(3\tau)^3}{\eta(\tau)^3}
    -\eta(\tau)^6\right)
    =q^{5/4}(1+q^2+\cdots)~.
\end{equation*}
The leading terms of order $q^{1/4}$ cancel, giving
the expected vacuum energy.

For the $\USp(8)\times\SO(6)$ theory, the central charge
$c_{\rm 2d}=-150$ requires the vacuum supercharacter
to start at $q^{25/4}$. Remarkably, we find a similar
expression involving the same two eta quotients,

\begin{equation}\label{eq:vi-vacuum}
\begin{aligned}
    \chi_0(\tau)&=q^{25/4}\cI_{\rm Schur}(q)\\
    &=\frac1{58320}\bigg[
    39\eta(\tau)^6-120\frac{\eta(3\tau)^3}{\eta(\tau)^3}\\&+\frac{\eta(\tau)^3+9\eta(9\tau)^3}{\eta(3\tau)}
    \bigg(40\frac{\eta(3\tau)^3}{\eta(\tau)^3}
    +40\eta(\tau)^6
    +\frac{\eta(\tau)^{15}}{\eta(3\tau)^3}
    +243\eta(\tau)^3\eta(3\tau)^9\bigg)\bigg]~.
\end{aligned}
\end{equation}
We have checked the agreement of~\eqref{eq:vi-vacuum}
with the Schur index computed independently in gauge
theory through order $q^{50}$. An all-orders derivation
is still missing.

To study the modular properties of~\eqref{eq:vi-vacuum},
it is convenient to introduce the combinations
\begin{equation}\label{eq:vi-theta}
    a(\tau)=\frac{\eta(\tau)^3+9\eta(9\tau)^3}
    {\eta(3\tau)}~,\qquad
    b(\tau)=3\frac{\eta(3\tau)^3}{\eta(\tau)}~.
\end{equation}
Using the cubic modular identities~\cite{BBG:Cubic}
and the transformation properties of the Dedekind
eta function, we find
\begin{equation*}
    a(-1/\tau)=\frac{-i\tau}{\sqrt3}(a+2b)~,\qquad
    b(-1/\tau)=\frac{-i\tau}{\sqrt3}(a-b)~.
\end{equation*}
Moreover, the combination
\begin{equation*}
    a\left(\frac{\eta(\tau)^9}{\eta(3\tau)^3}
    +243\frac{\eta(3\tau)^9}{\eta(\tau)^3}\right)
    =a^4+8ab^3
\end{equation*}
is a modular form of weight four for the full modular
group. Substituting in~\eqref{eq:vi-vacuum}, we obtain
$\chi_0(\tau+1)=i\chi_0(\tau)$ and
\begin{equation}\label{eq:vi-vacuum-S}
    \chi_0(-1/\tau)
    =\frac{q^{-1/12}}{4374}
    \left(-\frac{i\tau}{3}-\sqrt3\right)+\cdots~.
\end{equation}
Since $2\pi i\tau=\log q$, a logarithm appears already
at leading order. Assuming $C_2$-cofiniteness and the
proposed vacuum supercharacter, this rules out
rationality~\cite{Miyamoto:2002ar,Flohr:2005cm,vanEkerenTwisted}.

The eta quotients in~\eqref{eq:vi-vacuum} have modular
weights $0,1,3,4$ and $7$. Correspondingly, the highest
power of $\log q$ appearing in the modular transform is
seven, saturating the bound set by the rank of the gauge
group~\cite{ArabiArdehali:2023bpq}.

The modular transforms of $\chi_0$ span a
thirty-dimensional space.\footnote{The contributions of modular weights
$0,1,3,4$ and $7$ give rise to $2,3,1,2$ and $1$
independent $q$-series, respectively. At weight $k$,
translations $\tau\mapsto\tau+12$ leave these series
invariant and generate all powers of $\tau$ from
zero to $k$. The dimensions thus add up to
$2+6+4+10+8=30$.}
Any modular linear differential equation (MLDE) for
$\chi_0$ under the full modular group must therefore
have order at least thirty. The Wronskian construction
saturates this bound~\cite{Mathur:1988na,Mason:Wronskian,Beem:2017ooy}.

\section{The orthosymplectic quivers}\label{quivers}

We now turn to the orthosymplectic quivers of type $D_n$ ($n\geq4$ even), $E_7$ and $E_8$. In~\cite{Chen:PaperI}, we proposed the identification~\eqref{identifications}. Here we test this proposal by comparing the Schur indices and selected OPE coefficients in the two descriptions. We also construct fermionic free-field realizations of the proposed VOAs and study the $D_4$ quiver in greater detail. A first indication comes from the central charge,
\begin{equation}
    c_{\rm 2d}=-(2n_v+n_h)=\ell-6(\rho,\rho)~,
\end{equation}
which agrees with~\eqref{weights} for $p=2$.

Following Section~\ref{screens}, we can predict the conformal weight at which each irreducible $\mathfrak g$-multiplet $V_\lambda$ of highest weight $\lambda$ first appears among the Schur operators. For the Lie algebras considered here, its lowest-weight vector $v_\lambda$ has weight $-\lambda$. Specializing~\eqref{eq:firstmultiplet} to $p=2$, we find
\begin{equation}\label{eq:screening-first-weight}
    v_\lambda=e^{-\sqrt2\lambda}~,\qquad
    h_\lambda=(\lambda,\lambda+\rho)~.
\end{equation}

\subsection{The Schur index}\label{schur}

We can now read off the leading contribution of each additional sector of the weight-lattice extension~\eqref{eq:latticesectors} to the Schur index.

For $D_n=\mathfrak{so}(2n)$ with $n=2k$, the four cosets of $P/Q$ correspond to the four possible charges under the center $\mathbb Z_2\times\mathbb Z_2$ of $\mathrm{Spin}(2n)$. The lightest multiplets in the three nontrivial sectors are the vector and the two chiral spinors, with highest weights $e_1$ and $\tfrac12(e_1+\cdots+e_{n-1}\pm e_n)$, respectively, in an orthonormal basis $\{e_i\}$. Substituting these weights and the Weyl vector $\rho=(n-1,n-2,\ldots,0)$ into~\eqref{eq:screening-first-weight}, we find
\begin{equation}
    h_{\rm vec}=2k\,,\qquad h_{\rm spin}=k^2\,.
\end{equation}

The fermion parity of a lattice field is determined by its momentum, $(-1)^F=(-1)^{2(\lambda,\lambda)}$. Thus the vector is bosonic, while each spinor contributes to the index with sign $(-1)^k$. For $E_7$, the nontrivial coset gives a fermionic $\rep{56}$ at $h=15$. For $E_8$, the weight and root lattices coincide, and the first multiplet transforming nontrivially under $E_8$ is the adjoint $\rep{248}$ at $h=31$.

So far we have determined the lowest dimension at which each representation of $\mathfrak g$ appears. To compute the Schur index we need its multiplicity at every dimension. Let us recall the character argument of \cite{Chen:PaperI}. We specialize the formula of~\cite{2020arXiv200405769S} to $p=2$, which for our quivers lies outside the range of the proof in that reference. Setting the $\mathfrak g$ fugacities to one, summing over the cosets and including the fermion signs gives the candidate Schur index
\begin{equation}\label{weyl}
 \cI_{\rm cand}(q)=\frac1{(q;q)_\infty^\ell}\sum_{\beta\in P}(-1)^{2(\beta,\beta)}
 d(\beta+\rho)\,q^{(\beta,\beta+\rho)}\,,\qquad
 d(y)=\prod_{\alpha>0}\frac{(\alpha,y)}{(\alpha,\rho)}\,,
\end{equation}
where $(q;q)_\infty=\prod_{n\geq1}(1-q^n)$ and we have omitted the usual factor of $q^{-c/24}$.

To make explicit the contribution of each multiplet, we can rewrite~\eqref{weyl} as
\begin{equation}\label{formal}
 \cI_{\rm cand}(q)=\sum_{\lambda\in P_+}(-1)^{2(\lambda,\lambda)}\dim V_\lambda\,
 q^{(\lambda,\lambda+\rho)}
 \frac{\prod_{\alpha>0}(1-q^{(\alpha,\lambda+\rho)})}{(q;q)_\infty^\ell}\,.
\end{equation}
The first term for each $\lambda$ is precisely the contribution of the multiplet of $v_\lambda$. For $\lambda=0$ we recover the vacuum character of a freely generated principal $\mathcal W$-algebra, by the familiar relation between the heights of the positive roots and the exponents of $\mathfrak g$.

For both exceptional quivers, the character formula~\eqref{formal} agrees with the Schur index through order $q^{20}$,
\begingroup\medmuskip=3mu
\begin{align}
    \mathcal I_{E_7}(q)
    &=1+q^2+q^3+2q^4+2q^5+5q^6+5q^7+10q^8+12q^9+20q^{10}+25q^{11}+41q^{12}+51q^{13}
      \nonumber\\
    &\quad+79q^{14}+47q^{15}+95q^{16}+86q^{17}
      +119q^{18}+229q^{19}+217q^{20}+O(q^{21}),\label{eq:Schur_E7}\\
    \mathcal I_{E_8}(q)
    &=1+q^2+q^3+2q^4+2q^5+4q^6+4q^7+8q^8+9q^9+14q^{10}+17q^{11}+27q^{12}+32q^{13}
      \nonumber\\
    &\quad+48q^{14}+60q^{15}+85q^{16}+107q^{17}
      +150q^{18}+188q^{19}+259q^{20}+O(q^{21}).\label{eq:Schur_E8}
\end{align}
\endgroup
For $E_7$, the first contribution beyond the singlet sector occurs at order $q^{15}$, where the $103$ singlet states from the $\lambda=0$ term and the fermionic $\rep{56}$ reproduce the Schur index coefficient $103-56=47$. For $E_8$, the comparison tests only the singlet sector, since the adjoint $\rep{248}$ first contributes at order $q^{31}$.

For $D_4$ the orthosymplectic SQCD formulas of~\cite{Li:2026bch} give agreement through $q^{80}$, and for $D_6$ a direct character expansion gives agreement through $q^{20}$. The two series begin
\begin{align}
 \cI_{D_4}&=1+q^2+q^3+28q^4+28q^5+57q^6+135q^7+218q^8+597q^9+O(q^{10})\,,\nonumber\\
 \cI_{D_6}&=1+q^2+q^3+3q^4+3q^5+20q^6+21q^7+42q^8-5q^9+49q^{10}+113q^{11}+O(q^{12})\,.
\end{align}
In particular, consider the $28$ states predicted at dimension four for $D_4$. The principal $\mathcal W$-algebra of type $D_4$ has generators of weights $2,4,4,6$ and hence contributes four $\mathfrak{so}(8)$ singlets at $h=4$, namely two Virasoro primaries and two descendants of the vacuum. The remaining $24$ states are primaries transforming in the vector and the two chiral spinor representations of $\mathfrak{so}(8)$. As we discuss in Section~\ref{d4}, these $26$ primaries form the $\rep{26}$ of $F_4$ in the screening construction.

For $D_8$, $D_{10}$ and $D_{12}$, direct gauge integration
gives agreement with~\eqref{formal} through $q^{17}$,
$q^{15}$ and $q^{13}$, respectively. In particular, at
order $q^{16}$ for $D_8$, the two spinors contribute
$128$ each, bringing the coefficient from $1150$ to
$1406$, in agreement with the gauge theory.

\paragraph{A conjecture for the vacuum characters.}

Recall that the vacuum characters of the three
sporadic theories admit remarkably simple expressions
in terms of Dedekind eta functions
(see~\cite[Tables~6 and~9]{Chen:PaperI} and
Section~\ref{sec:vi-modular}). Remarkably, we find
evidence for a similar structure in the
orthosymplectic quivers.

Motivated by these results, we conjecture that the
vacuum character of every theory in Table~\ref{menu}
can be written as a finite linear combination of
Dedekind eta quotients,
\begin{equation}\label{eq:eta-conjecture}
    \chi_0(\tau)
    =q^{-c_{\rm 2d}/24}\cI_{\rm Schur}(q)
    =\sum_{i=1}^{N}a_i\prod_{m=1}^{M}\eta(m\tau)^{b_{im}}~,
\end{equation}
where the coefficients $a_i$ are rational and the
exponents $b_{im}$ are integers.

For the orthosymplectic quivers, we can make a more
precise conjecture. Introducing the modular forms
of weights two and four,
\begin{equation}
    A(\tau)=\frac{\eta(\tau)^8+32\eta(4\tau)^8}
    {\eta(2\tau)^4}~,\qquad
    B(\tau)=\frac{\eta(2\tau)^{16}}{\eta(\tau)^8}~,
\end{equation}
we conjecture that the Weyl sum~\eqref{weyl} admits
the following closed form for $\mathfrak g=D_{2k}$,
$E_7$ and $E_8$,
\begin{equation}\label{eq:quiver-eta-conjecture}
\begin{aligned}
    \chi_{\rm cand}^{\mathfrak g}(\tau)
    &\equiv q^{-c_{\rm 2d}/24}\cI_{\rm cand}(q)\\
    &=\eta(\tau)^{4s-2\ell}\eta(2\tau)^{2\ell-2s}
    P_{\mathfrak g}(A(\tau),B(\tau))~,
\end{aligned}
\end{equation}
where $\ell=\operatorname{rank}\mathfrak g$,
$s=\ell\bmod 4$ and $P_{\mathfrak g}$ is a polynomial
with rational coefficients of the form
\begin{equation}
    P_{\mathfrak g}(A,B)
    =\sum_{\substack{i,j\geq0\\
    2i+4j\leq\operatorname{rank}G-s}}
    c_{ij}A^iB^j~,\qquad c_{ij}\in\mathbb Q~.
\end{equation}
We further conjecture that the highest modular weight
appearing in~\eqref{eq:quiver-eta-conjecture} is
precisely the rank of the four-dimensional gauge
group $G$.

The appearance of the gauge group rank is motivated
by the structure of the Weyl sum. Completing the
square in~\eqref{weyl} and expanding $d(\beta+\rho)$
in homogeneous polynomials in $\beta+\rho/2$, each
term of degree $j$ gives rise to a contribution of
modular weight $j$. Averaging over the Weyl group
generated by reflections in roots of even height
bounds $j$ by the number of positive roots of odd
height. Remarkably, this number is precisely
$\operatorname{rank}G$. Since the eta prefactor
in~\eqref{eq:quiver-eta-conjecture} has modular
weight $s$, this motivates the degree bound on
$P_{\mathfrak g}$.

Within this ansatz, we determine the coefficients
$c_{ij}$ by matching the $q$-expansion
of~\eqref{formal}. For instance, for the $D_4$
quiver we find
\begin{equation}
    P_{D_4}(A,B)=\frac{1}{7680}\left(
    15-14A^2+896B-A^4-128A^2B+12288B^2
    \right)~.
\end{equation}
The polynomials for the remaining quivers are
considerably longer. For the two exceptional quivers,
we find
\begin{equation}
\begin{aligned}
    \chi_{\rm cand}^{E_7}(\tau)
    &=\frac{\eta(2\tau)^8}{\eta(\tau)^2}
    P_{E_7}(A,B)~,\\
    \chi_{\rm cand}^{E_8}(\tau)
    &=\frac{\eta(2\tau)^{16}}{\eta(\tau)^{16}}
    P_{E_8}(A,B)~,
\end{aligned}
\end{equation}
where $P_{E_7}$ and $P_{E_8}$ contain terms of
modular weight up to $32$ and $64$, respectively.
Including the eta prefactors, the highest modular
weights are thus $35$ and $64$, in agreement with
the ranks of the corresponding gauge groups. For the $D_4$, $D_6$, $D_8$, $D_{10}$, $D_{12}$,
$E_7$ and $E_8$ quivers, we have checked agreement
with~\eqref{formal} through order $q^{300}$ after
removing the vacuum energy prefactor.

The conjectured form~\eqref{eq:quiver-eta-conjecture}
has an interesting consequence for the modular
properties of the candidate character. Indeed,
under the modular $S$-transformation, each term
of modular weight $j$ acquires a factor of
$(-i\tau)^j$. Recalling that $\log q=2\pi i\tau$,
we thus predict
\begin{equation}\label{eq:logconjecture}
    \chi_{\rm cand}^{\mathfrak g}(-1/\tau)
    =\sum_{j=0}^{\operatorname{rank}G}
    (\log q)^j f_j(q)~,\qquad
    f_{\operatorname{rank}G}(q)\neq0~,
\end{equation}
where the $f_j(q)$ are Laurent series in fractional
powers of $q$. Assuming~\eqref{eq:quiver-eta-conjecture}
with the proposed highest modular weight and the
identification $\cI_{\rm cand}=\cI_{\rm Schur}$,
the bound on the highest power of $\log q$ discussed
in~\cite{ArabiArdehali:2023bpq} is therefore
saturated for all the orthosymplectic quivers.
Moreover, under these assumptions, the appearance
of logarithms in the modular $S$-transform of the
vacuum character rules out rationality of the
corresponding VOAs, assuming $C_2$-cofiniteness,
by the argument of~\cite{Chen:PaperI}.
We will illustrate these observations explicitly
for the $D_4$ quiver in Section~\ref{d4}.

\subsection{Schur operators in the vector and spinor representations}
\label{pathoperators}

Having compared the vacuum supercharacters with the Schur
indices, we would now like to identify some of the Schur
operators predicted by the screening construction directly
in the gauge theory. For $D_n$, we will construct candidates
for several components of the vector and the two chiral
spinor representations of $\mathfrak{so}(2n)$. In the next
subsection, we will also compare a three-point function
of these operators in the two descriptions.

Let us first consider the example of $D_6$. The screening
construction predicts that the vector $\rep{12}$ of
$\mathfrak{so}(12)$ first appears at $h=6$ and the two
chiral spinors at $h=9$. These conformal weights have a
simple interpretation in terms of the three paths joining
pairs of external nodes of the quiver
\begin{equation}
    \begin{tikzpicture}[baseline=(c.base),every node/.style={inner sep=3pt}]
    \node (a) at (0,0) {$\SO(4)$};
    \node (b) at (1.95,0) {$\USp(4)$};
    \node (c) at (3.9,0) {$\SO(8)$};
    \node (d) at (5.85,0) {$\USp(8)$};
    \node (p) at (7.85,.52) {$\SO(6)$};
    \node (m) at (7.85,-.52) {$\SO(6)$};
    \draw (a)--(b) (b)--(c) (c)--(d) (d)--(p) (d)--(m);
    \end{tikzpicture}
\end{equation}

The basic building blocks of our construction are baryonic
operators at the $\SO(M)$ gauge nodes. These are odd under
the $\mathbb Z_2$ symmetry associated with
$\mathrm{O}(M)/\SO(M)$, since the $\epsilon$-tensor changes
sign under a reflection. Conversely, any gauge-invariant
operator odd under this symmetry must contain an
$\epsilon$-tensor. Each $Q$ carries one vector index and
has $h=\tfrac12$, while the gauginos $b$ and $\partial c$
each carry two and have $h=1$ (see
Table~\ref{tab:schurletters}). Such operators therefore
have $h\geq \tfrac12 M$.

For each path, we consider operators odd under the
reflections at all orthogonal nodes along the path and
even under the remaining ones. Since no letter is charged
under two orthogonal gauge groups, the bounds add. The
path joining the two $\SO(6)$ ends gives
$h\geq\tfrac12(6+6)=6$, while either path joining the
$\SO(4)$ end to an $\SO(6)$ end gives
$h\geq\tfrac12(4+8+6)=9$. These are precisely the
conformal weights predicted by the screening construction.

To saturate the first bound, we replace two $Q$'s in the
baryon $\epsilon Q^6$ at each $\SO(6)$ end by a gaugino.
Both $\epsilon bQ^4$ and $\epsilon(\partial c)Q^4$ have
$h=3$. Since the $Q$'s commute, the $\epsilon$-tensor
antisymmetrizes their four $\USp(8)$ indices. Removing
symplectic traces leaves a $\rep{42}$ of $\USp(8)$ for
each choice of gaugino. Contracting the two $\rep{42}$'s
gives $2^2=4$ bosonic gauge singlets at $h=6$.

For the other two paths, we need a $\rep{42}$ from the
long leg. At the $\SO(4)$ node, one gaugino and two $Q$'s
give a $\rep{5}$ of $\USp(4)$ after removing the trace.
At the $\SO(8)$ node, we take one gaugino, two $Q$'s
from the $\USp(4)$ link and four from the $\USp(8)$ link.
The traceless part transforms in the
$(\rep{5},\rep{42})$ of $\USp(4)\times\USp(8)$.
Contracting the two $\rep{5}$'s leaves the desired
$\rep{42}$, which we can pair with either short leg.
Choosing $b$ or $\partial c$ independently at the three
orthogonal nodes gives $2^3=8$ fermionic gauge singlets
at $h=9$ for each path.

The matching of representations along each path is a
consequence of conformality. At an $\SO(M)$ node, the
vanishing of the beta function requires $N_f=M-2$
flavors, precisely the number of $Q$'s in a baryon with
one gaugino. Each bifundamental half-hypermultiplet of
$\SO(M)\times\USp(2\ell)$ contributes $\ell$ flavors.
Taking $\ell$ copies of $Q$ from each such link and
removing symplectic traces thus gives the same rank-$\ell$
antisymmetric traceless representation on both sides of
each $\USp(2\ell)$ node along the path.

It remains to show that these operators represent
nontrivial classes in BRST cohomology. Saturating the
above bounds leaves no room for additional derivatives
or $\USp$ gauginos. We can therefore treat the $\USp$
groups as flavor symmetries until the final singlet
projection. Moreover, since the orthogonal groups act
on disjoint sets of fields, we can compute their
cohomologies separately.

At $h=\tfrac12 M$, we can insert at most one $b$ and
one $\partial c$ in the baryon. Two identical gauginos
give zero by Fermi statistics, since exchanging their
index pairs leaves the $\epsilon$-tensor invariant.
The BRST charge raises the ghost number by one while
preserving $h$, reflection parity and the flavor
representation. The only possible BRST partners of the
two baryons of ghost number $\pm1$ are therefore
\begin{equation}
    \epsilon Q^M\,,\qquad
    \epsilon b(\partial c)Q^{M-4}\,.
\end{equation}
The second has only $M-4$ flavor indices, while the
first is an antisymmetric tensor of rank $M$ in $2N_f$
flavor dimensions and is thus dual to one of rank
$2N_f-M=M-4$. Neither can furnish the required
representation, which needs at least $M-2$ indices.
Both baryons with one gaugino therefore survive in
cohomology. The resulting gauge singlets are also
Virasoro primaries, since a positive Virasoro mode
would lower $h$ without changing the reflection parities.

The generalization to $D_n$ with $n=2k$ is straightforward.
Each short leg consists of a single $\SO(n)$ node and
contributes $h=k$, while the long leg contains the nodes
$\SO(4j)$ with $j=1,\ldots,k-1$. Denote the operators
on the two short legs by $B_i^\sigma$ ($i=1,2$) and
those on the long leg by $L^\tau$. We use $-$ for $b$
and $+$ for $\partial c$, so that $\sigma$ is a single
sign and $\tau$ a sequence of $k-1$ signs. All three
legs furnish the same rank-$(n-2)$ antisymmetric
traceless representation of the central $\USp(2n-4)$.
We thus obtain the gauge singlets
\begin{equation}
\begin{aligned}
    V^{\sigma\sigma'}&=B_1^\sigma\cdot B_2^{\sigma'}\,,
    & h&=2k\,,\\
    S_i^{\sigma\tau}&=B_i^\sigma\cdot L^\tau\,,
    & h&=k+\sum_{j=1}^{k-1}2j=k^2\,,
\end{aligned}
\end{equation}
where the dot denotes contraction of all $n-2$ pairs
of indices with the symplectic form. We thus find
candidates for four components of the vector and
$2^k$ components of each chiral spinor. Each $S_i$
contains $k$ gauginos and hence contributes to the
Schur index with the predicted sign $(-1)^k$.

The same construction applies to $E_7$. The path
joining the two orthogonal ends contains $\SO(10)$,
$\SO(14)$ and $\SO(6)$, giving $2^3=8$ fermionic
primaries at $h=\tfrac12(10+14+6)=15$, candidates
for components of the $\rep{56}$. For $E_8$, only
one leg ends on an orthogonal node, so there is no
such path.

\subsection{A three-point function of Schur operators}
\label{paths}\label{screeningthreepoint}

So far, our comparison of the two descriptions has been
largely at the level of the spectrum of Schur operators.
We would now like to test our conjecture at the level of
their OPE coefficients. For $D_n$ with $n=2k$, the vector
of $\mathfrak{so}(2n)$ appears with multiplicity one in
the tensor product of the two chiral spinors. The
corresponding three-point function is therefore fixed by
symmetry up to an overall coefficient. We will compute
this coefficient independently in gauge theory and in
the screening construction for all even $n$.

Consider the three-point function of the twisted-translated
Schur operators $S_1$, $S_2$ and $V$ constructed in the
previous subsection. Recall that $S_i=B_i\cdot L$ and
$V=B_1\cdot B_2$. Since fields on different legs do not
contract, the Wick contractions reduce to three two-point
functions, one for each leg of the quiver. Moreover, since
$b$ contracts only with $\partial c$, the two copies of
each leg must have opposite gaugino signs. We thus have
\begin{equation}\label{eq:quiverthreepoint}
    \big\langle \widehat S_1^{\sigma\tau}(z_1)
    \widehat S_2^{\sigma',-\tau}(z_2)
    \widehat V^{-\sigma,-\sigma'}(z_3)\big\rangle
    =\frac{C}{z_{12}^{2k(k-1)}z_{13}^{2k}z_{23}^{2k}}\,,
\end{equation}
where $-\tau$ denotes the sequence obtained by reversing
all signs in $\tau$, and hats indicate that the two-point
functions with the corresponding conjugate operators have
unit coefficient in magnitude.

Let $d$ be the dimension of the rank-$(n-2)$ antisymmetric
traceless representation of the central $\USp(2n-4)$.
If we normalize the two-point functions of the individual leg
operators to $\delta_{ab}$ up to phases, the three-point
function gives a single index sum
$\delta_{ab}\delta_{bc}\delta_{ca}=d$. The two-point
function of each gauge singlet similarly gives a factor
of $d$. Dividing by $\sqrt d$ for each insertion, we find
\begin{equation}\label{q}
    \mathcal R\equiv |C|^2=\frac{1}{d}
    =\left[\binom{2n-4}{n-2}
    -\binom{2n-4}{n-4}\right]^{-1}
    =\frac{1}{\Cat_{n-1}}\,,
\end{equation}
where $\Cat_m$ is the $m$-th Catalan number.

By the 4d/2d correspondence~\cite{Beem:2013sza}, we should
compare $C$ with the OPE coefficient of the corresponding
vector component in the OPE of the two spinors. Denote by
$v_\mu$ the field of $\mathfrak{so}(2n)$ weight $-\mu$
in the lowest copy of a multiplet.

To identify the relevant components, recall that each
$S_i$ contains $k$ gauginos. It is thus natural to group
the $2k$ entries of a spinor weight into pairs, one for
each gaugino, corresponding to the decomposition under
$\mathfrak{so}(4)^{\oplus k}\subset\mathfrak{so}(4k)$.
We propose to associate to $b$ the pair $\tfrac12(1,1)$,
except on the short leg of $S_2$, where we take
$\tfrac12(1,-1)$. For $\partial c$ we reverse both signs.
This assignment is consistent with $r=-g/2$, obtained
by summing the first entries of the pairs.

For simplicity, we consider the component of the
three-point function~\eqref{eq:quiverthreepoint}
for which $S_1$ contains only $b$'s, while $S_2$
contains a $b$ on the short leg and $\partial c$'s
on the long leg. This choice is particularly
convenient in the screening construction, since
the corresponding spinor labels
\begin{equation}
    \lambda=\omega_n=\tfrac12(e_1+\cdots+e_n)\,,\qquad
    \nu=e_1-\omega_n=\tfrac12(e_1-e_2-\cdots-e_n)
\end{equation}
differ by a sign in all but the first component.
Since $\lambda+\nu=e_1$, we are interested in the
coefficient of $v_{e_1}=e^{-\sqrt2\varphi^1}$ in the
OPE of $v_\lambda$ and $v_\nu$.

This coefficient admits a simple reduction to a two-point
function in the $D_{n-1}$ screening algebra. Both spinor
fields contain the factor $e^{-\varphi^1/\sqrt2}$. Indeed,
the only long screening acting on $\varphi^1$ is $E_1$,
which does not enter the construction of $v_\nu$ from
$v_{\omega_{n-1}}$, since their first weight components
agree. The remaining $n-1$ bosons have precisely the
background charge and long screenings of $D_{n-1}$, with
respect to which the two spinor weights are conjugate.

Denoting by $N_{\rm spin}(m)$ and $N_{\rm vec}(m)$ the
magnitudes of the spinor and vector two-point coefficients
in $D_m$ in the basis generated by the long screenings,
we thus obtain, up to a phase,
\begin{equation}
    v_\lambda(z)v_\nu(0)\sim
    z^{1/2}v_{e_1}(0)\,
    \frac{N_{\rm spin}(n-1)}{z^{(n-1)^2/2}}
    =\frac{N_{\rm spin}(n-1)}{z^{2k(k-1)}}\,
    v_{e_1}(0)\,.
\end{equation}
Normalizing all three fields gives
\begin{equation}
    |C_{\rm OPE}|^2=N_{\rm vec}(n)
    \left(\frac{N_{\rm spin}(n-1)}
    {N_{\rm spin}(n)}\right)^2\,.
\end{equation}

For a vector or spinor of highest weight $\mu$, each
positive root $\beta$ with $(\mu,\beta)=1$ contributes
a factor of $1+(\rho,\beta)$ to the two-point
coefficient.\footnote{Along a shortest path from the
lowest to the highest weight, each step requires one
long screening. For a simple root $\alpha$, it sends
$e^{-\alpha/\sqrt2}$ to $2\partial e^{\alpha/\sqrt2}$.
Including the background charge gives $1+(\rho,\beta)$
for the root $\beta$ crossed at that step.}
In the ratio of the two spinor normalizations, only the
roots $e_1+e_j$ contribute, while for the vector both
$e_1+e_j$ and $e_1-e_j$ contribute. We thus find
\begin{equation}\label{minusculepairing}
    \frac{N_{\rm spin}(n)}{N_{\rm spin}(n-1)}
    =\prod_{j=2}^n(2n-j)\,,\qquad
    N_{\rm vec}(n)=\prod_{j=2}^n j(2n-j)\,.
\end{equation}
Combining these expressions, we obtain
\begin{equation}
    |C_{\rm OPE}|^2
    =\prod_{j=2}^n\frac{j}{2n-j}
    =\frac{1}{\Cat_{n-1}}\,,
\end{equation}
in agreement with the gauge theory result~\eqref{q}
for all even $n\geq4$ with the proposed identification
of components.

\subsection{Fermionizing the lattice}\label{sec:quiverframes}

We now derive the fermionic free-field realizations of
$K_2(\mathfrak g)$ advertised in
Section~\ref{unstableorbits}, which to the best of our
knowledge are new. Remarkably, the free-field content
can be read off directly from the quiver. Each $\SO$
gauge node contributes a pair of symplectic fermions,
while each $\USp(2m)$ gauge node contributes a
$bc_{m+1}$ system.

Following Section~\ref{frames}, we choose $\ell$ mutually
orthogonal positive roots $\gamma_a$, where
$\ell=\operatorname{rank}\mathfrak g$. For the Lie
algebras of interest, such a set can be constructed by
taking the highest root of $\mathfrak g$ and repeating
the procedure for each simple component of the root
system orthogonal to it.

With background charge $B=\tfrac{1}{\sqrt2}\rho$, we find
\begin{equation}\label{eq:frameweights}
    b_a=e^{-\gamma_a/\sqrt2}~,\qquad
    c_a=e^{\gamma_a/\sqrt2}~,\qquad
    h(b_a)=1-h(c_a)
    =\frac{1+\operatorname{ht}\gamma_a}{2}~,
\end{equation}
where $\operatorname{ht}\gamma_a=(\rho,\gamma_a)$ is
the height of $\gamma_a$. Since every $\sqrt2\lambda
\in\sqrt2 P$ has integral components $(\lambda,\gamma_a)$
in this orthonormal basis, all fields of $V_{\sqrt2 P}$
can be expressed in terms of the fermions and their
derivatives. Recall that whenever $\gamma_a$ is a simple
root, imposing the corresponding short screening leaves
a pair of symplectic fermions.

For $D_{2k}$, the above procedure gives
\begin{equation}
    \gamma_a^\pm=e_{2a-1}\pm e_{2a}~,\qquad
    a=1,\ldots,k~.
\end{equation}
The $k$ differences and the last sum are simple roots,
while the remaining sums have heights $4(k-a)+1$.
For $E_7$ and $E_8$, we similarly obtain four simple
roots in each case, with the remaining roots having
heights
\begin{equation}
    E_7:\quad 5,9,17~,\qquad
    E_8:\quad 5,9,17,29~.
\end{equation}
Using~\eqref{eq:frameweights}, we recover precisely the
free-field systems of Section~\ref{unstableorbits}.
In each case, $K_2(\mathfrak g)$ is recovered by
restricting the momenta to $\sqrt2 P$ and imposing
the remaining short screenings.

As a check of the correspondence with the quiver,
recall that conformality requires $2m+2$ fundamental
flavors at each $\USp(2m)$ node. Summing over the
symplectic nodes counts each bifundamental once and gives
\begin{equation}
    n_h=4\sum_{\USp(2m)\ {\rm nodes}}m(m+1)~,
\end{equation}
in precise agreement with the central charge
constraint~\eqref{eq:fermionbalance}.

Unlike in the sporadic examples, we have so far been
unable to find a satisfactory prescription for recovering
the $R$-weights of the strong generators from the
free-field realizations constructed above. We emphasize,
however, that the prescription~\eqref{eq:a2fermionicR}
depends on the choice of fermionization. In particular,
for the $\SU(3)\times\SU(2)$ theory, we introduced
three free bosons to fermionize a rank-two lattice,
whereas here we have used precisely $\ell$ free bosons
for a lattice of rank $\ell$. It would be interesting
to understand whether a different embedding of the
lattice into a higher-dimensional free-field system
allows us to recover the physical $R$-filtration,
and hence the Macdonald index.

\subsection{The \texorpdfstring{$D_4$}{D4} quiver}
\label{d4}\label{filtration}

We conclude this section with a more detailed study of the
$D_4$ quiver, consisting of three identical $\SO(4)$ legs,
each coupled to a central $\USp(4)$ node by a bifundamental
half-hypermultiplet. Here $c_{\rm 2d}=-80$. A particularly
interesting feature of this example is the enhancement of
the $\mathfrak{so}(8)$ symmetry to $\mathfrak f_4$ in the
screening construction. We will provide evidence for this
enhancement directly in gauge theory by comparing the
three- and four-point functions of the lowest-lying
Virasoro primaries in the two descriptions.

We begin by computing the relative BRST cohomology
through $h=7$. Apart from the vacuum, we find twenty-six
Virasoro primaries $W_A$ at $h=4$, a single primary $S$
at $h=6$ and fifty-two primaries at $h=7$, all bosonic.

An independent computation in the screening kernel
$K_2(D_4)$ gives precisely the same spectrum. Moreover,
the primaries at $h=4,6,7$ transform in the $\rep{26}$,
$\rep1$ and $\rep{52}$ of $F_4$, respectively. In
particular, the two singlets and the three eight-dimensional
representations of $\mathfrak{so}(8)$ encountered in
Section~\ref{schur} combine into a single irreducible
representation of $F_4$,
\begin{equation}\label{eq:d4branch}
    \rep{26}\big|_{\mathrm{Spin}(8)}
    =\rep1\oplus\rep1\oplus\rep8_v\oplus\rep8_s
    \oplus\rep8_c~.
\end{equation}

\paragraph{Three- and four-point functions.}
To test the proposed enhancement to $F_4$ directly in
gauge theory, we consider the three-point functions
of the $W_A$. In the screening realization, these are
fixed up to an overall normalization by the unique
$F_4$-invariant cubic on the $\rep{26}$. We have already
computed one component of this cubic in
Section~\ref{paths}, where we found $\mathcal R=1/5$.

For the $D_4$ quiver, we can do considerably more.
Recall that twelve of the twenty-six primaries $W_A$
can be constructed explicitly by pairing the operators
$B_i^\pm$ associated with distinct legs of the quiver.
Computing their OPEs by Wick contraction and making use
of crossing symmetry, together with the reflections
and permutations of the three legs, we recover the
full $F_4$-invariant cubic, in agreement with the
screening construction.

Interestingly, the agreement of the two- and three-point
functions of the $W_A$ already implies the agreement
of all their four-point functions. Indeed, fix three
insertions at distinct finite points and let $z$ denote
the position of the fourth. Since the contributions
of the vacuum family and the weight-four primaries
agree in the two realizations, the first possible
difference arises from the weight-six primary $S$.
The difference of the two four-point functions can
therefore have at most three double poles. On the
other hand, conformal covariance requires it to fall
off as $z^{-8}$ at infinity. It must therefore vanish
identically.

In particular, we can now compare the contribution
of $S$ to the four-point functions. In the screening
realization, $S$ is an $F_4$ singlet, so its coefficient
in the $W_AW_B$ OPE is proportional to the two-point
matrix $G_{AB}$ of the $W_A$. Since $S$ is the unique
weight-six Virasoro primary in either realization,
the agreement of the four-point functions implies
the same proportionality in gauge theory. We normalize
$S$ so that its coefficient in the second-order pole
of the $W_AW_B$ OPE is $G_{AB}/2$. With this choice
of normalization, we find in both realizations
\begin{equation}\label{eq:d4S}
    \langle S(z)S(0)\rangle
    =-\frac{1728}{4715\,z^{12}}~.
\end{equation}

These results provide further evidence for the
identification of the BRST cohomology with $K_2(D_4)$,
although we have not established an isomorphism of
the full VOAs.

\paragraph{Modular properties.}
Finally, specializing~\eqref{eq:quiver-eta-conjecture}
to the $D_4$ quiver and expressing $P_{D_4}$ in terms
of Dedekind eta functions, we find
\begin{equation}\label{eq:D4_closed_character}
\begin{aligned}
    \chi_{\rm cand}(\tau)
    &=q^{10/3}\cI_{\rm cand}^{D_4}(q)\\
    &=\frac1{7680}\left[
    15\,\frac{\eta(2\tau)^8}{\eta(\tau)^8}
    -14\eta(\tau)^8
    -\frac{\eta(\tau)^{24}}{\eta(2\tau)^8}
    -256\eta(2\tau)^{16}\right]~.
\end{aligned}
\end{equation}
The four terms have modular weights $0$, $4$, $8$
and $8$, respectively. Accordingly, the modular
$S$-transform of the candidate character contains terms
proportional to $(\log q)^4$ and $(\log q)^8$.
The highest power of $\log q$ coincides with the
rank of the gauge group, saturating the bound
discussed in~\cite{ArabiArdehali:2023bpq}.

Assuming $C_2$-cofiniteness and the proposed vacuum
character, the presence of logarithms rules out
rationality, as in Section~\ref{sec:vi-modular}.
The modular transforms of the vacuum character span a
sixteen-dimensional space and satisfy a non-monic MLDE
of order sixteen. We find four independent
non-logarithmic solutions with conformal weights
$h=0,-2,-3,-\tfrac72$.

\acknowledgments
We are grateful to Leonardo Rastelli for his valuable suggestions and many enlightening discussions throughout this project. We also thank Deshuo Liu for helpful discussions. The work of SC is supported in part by NSF grant PHY-2513893 and by the Simons Foundation grant 681267 (Simons Investigator Award). The work of AD is supported by World Premier International Research Center Initiative (WPI Initiative), MEXT, Japan. In preparing this paper, we used the AI system ChatGPT (OpenAI) to develop and check arguments, to carry out numerical and symbolic computations, and to edit the text. The authors take full responsibility for the content of the paper.

\bibliographystyle{JHEP}
\bibliography{HiggslessRefs}

\providecommand{\href}[2]{#2}\begingroup\raggedright\begin{thebibliography}{10}

\bibitem{Chen:PaperI}
S.~Chen, A.~Deb, and L.~Rastelli, {\it {Higgsless Lagrangian SCFTs and Strongly
  Finite VOAs}},  \href{http://arxiv.org/abs/2607.08813}{{\tt
  arXiv:2607.08813}}.

\bibitem{Beem:2013sza}
C.~Beem, M.~Lemos, P.~Liendo, W.~Peelaers, L.~Rastelli, and B.~C. van Rees,
  {\it {Infinite Chiral Symmetry in Four Dimensions}},  {\em Commun. Math.
  Phys.} {\bf 336} (2015), no.~3 1359--1433,
  [\href{http://arxiv.org/abs/1312.5344}{{\tt arXiv:1312.5344}}].

\bibitem{Beem:2017ooy}
C.~Beem and L.~Rastelli, {\it {Vertex operator algebras, Higgs branches, and
  modular differential equations}},  {\em JHEP} {\bf 08} (2018) 114,
  [\href{http://arxiv.org/abs/1707.07679}{{\tt arXiv:1707.07679}}].

\bibitem{Arakawa:2010dtu}
T.~Arakawa, {\it {A remark on the $C_2$-cofiniteness condition on vertex
  algebras}},  {\em Math. Z.} {\bf 270} (2012), no.~1 559--575,
  [\href{http://arxiv.org/abs/1004.1492}{{\tt arXiv:1004.1492}}].

\bibitem{Arakawa:2017aon}
T.~Arakawa, {\it {Associated varieties and Higgs branches (a survey)}},  {\em
  Contemp. Math.} {\bf 711} (2018) 37--44,
  [\href{http://arxiv.org/abs/1712.01945}{{\tt arXiv:1712.01945}}].

\bibitem{Zhu:1996gaq}
Y.~Zhu, {\it {Modular invariance of characters of vertex operator algebras}},
  {\em J. Am. Math. Soc.} {\bf 9} (1996), no.~1 237--302.

\bibitem{GaberdielNeitzke}
M.~R. Gaberdiel and A.~Neitzke, {\it Rationality, quasirationality and finite
  {$W$}-algebras},  {\em Commun. Math. Phys.} {\bf 238} (2003) 305--331,
  [\href{http://arxiv.org/abs/hep-th/0009235}{{\tt hep-th/0009235}}].

\bibitem{Miyamoto:2002ar}
M.~Miyamoto, {\it {Modular invariance of vertex operator algebras satisfying
  $C_2$-cofiniteness}},  {\em Duke Math. J.} {\bf 122} (2004) 51--91,
  [\href{http://arxiv.org/abs/math/0209101}{{\tt math/0209101}}].

\bibitem{GaberdielReview}
M.~R. Gaberdiel, {\it An algebraic approach to logarithmic conformal field
  theory},  \href{http://arxiv.org/abs/hep-th/0111260}{{\tt hep-th/0111260}}.

\bibitem{Creutzig:2013hma}
T.~Creutzig and D.~Ridout, {\it {Logarithmic Conformal Field Theory: Beyond an
  Introduction}},  {\em J. Phys. A} {\bf 46} (2013) 494006,
  [\href{http://arxiv.org/abs/1303.0847}{{\tt arXiv:1303.0847}}].

\bibitem{Creutzig:2016fms}
T.~Creutzig and T.~Gannon, {\it {Logarithmic conformal field theory,
  log-modular tensor categories and modular forms}},  {\em J. Phys. A} {\bf 50}
  (2017), no.~40 404004, [\href{http://arxiv.org/abs/1605.04630}{{\tt
  arXiv:1605.04630}}].

\bibitem{Argyres:1995jj}
P.~C. Argyres and M.~R. Douglas, {\it {New phenomena in SU(3) supersymmetric
  gauge theory}},  {\em Nucl. Phys. B} {\bf 448} (1995) 93--126,
  [\href{http://arxiv.org/abs/hep-th/9505062}{{\tt hep-th/9505062}}].

\bibitem{Xie:2012hs}
D.~Xie, {\it {General Argyres-Douglas Theory}},  {\em JHEP} {\bf 01} (2013)
  100, [\href{http://arxiv.org/abs/1204.2270}{{\tt arXiv:1204.2270}}].

\bibitem{Cordova:2015nma}
C.~Cordova and S.-H. Shao, {\it {Schur Indices, BPS Particles, and
  Argyres-Douglas Theories}},  {\em JHEP} {\bf 01} (2016) 040,
  [\href{http://arxiv.org/abs/1506.00265}{{\tt arXiv:1506.00265}}].

\bibitem{Xie:2016evu}
D.~Xie, W.~Yan, and S.-T. Yau, {\it {Chiral algebra of the Argyres-Douglas
  theory from M5 branes}},  {\em Phys. Rev. D} {\bf 103} (2021), no.~6 065003,
  [\href{http://arxiv.org/abs/1604.02155}{{\tt arXiv:1604.02155}}].

\bibitem{Song:2017oew}
J.~Song, D.~Xie, and W.~Yan, {\it {Vertex operator algebras of Argyres-Douglas
  theories from M5-branes}},  {\em JHEP} {\bf 12} (2017) 123,
  [\href{http://arxiv.org/abs/1706.01607}{{\tt arXiv:1706.01607}}].

\bibitem{Xie:2019vzr}
D.~Xie and W.~Yan, {\it {4d $\mathcal{N}=2$ SCFTs and lisse W-algebras}},  {\em
  JHEP} {\bf 04} (2021) 271, [\href{http://arxiv.org/abs/1910.02281}{{\tt
  arXiv:1910.02281}}].

\bibitem{Kausch:1990vg}
H.~G. Kausch, {\it {Extended conformal algebras generated by a multiplet of
  primary fields}},  {\em Phys. Lett. B} {\bf 259} (1991) 448--455.

\bibitem{GaberdielKausch}
M.~R. Gaberdiel and H.~G. Kausch, {\it {A rational logarithmic conformal field
  theory}},  {\em Phys. Lett. B} {\bf 386} (1996) 131--137,
  [\href{http://arxiv.org/abs/hep-th/9606050}{{\tt hep-th/9606050}}].

\bibitem{Adamovic:2007er}
D.~Adamovi{\'c} and A.~Milas, {\it {On the triplet vertex algebra $W(p)$}},
  {\em Adv. Math.} {\bf 217} (2008) 2664--2699,
  [\href{http://arxiv.org/abs/0707.1857}{{\tt arXiv:0707.1857}}].

\bibitem{Kausch:2000fu}
H.~G. Kausch, {\it {Symplectic fermions}},  {\em Nucl. Phys. B} {\bf 583}
  (2000) 513--541, [\href{http://arxiv.org/abs/hep-th/0003029}{{\tt
  hep-th/0003029}}].

\bibitem{Abe:SF}
T.~Abe, {\it {A $\mathbb{Z}_2$-orbifold model of the symplectic fermionic
  vertex operator superalgebra}},  {\em Math. Z.} {\bf 255} (2007) 755--792,
  [\href{http://arxiv.org/abs/math/0503472}{{\tt math/0503472}}].

\bibitem{ArakawaMoreauJoseph}
T.~Arakawa and A.~Moreau, {\it Joseph ideals and lisse minimal {$W$}-algebras},
   \href{http://arxiv.org/abs/1506.00710}{{\tt arXiv:1506.00710}}.

\bibitem{ArakawaCreutzigKawasetsuLisse}
T.~Arakawa, T.~Creutzig, and K.~Kawasetsu, {\it On lisse non-admissible minimal
  and principal {$W$}-algebras},  \href{http://arxiv.org/abs/2408.04584}{{\tt
  arXiv:2408.04584}}.

\bibitem{ArakawaEtAlLogD}
T.~Arakawa, T.~Creutzig, A.~Kontrec, A.~Linshaw, and V.~Sopin, {\it Logarithmic
  minimal {$W$}-algebras of type {$D$}},
  \href{http://arxiv.org/abs/2612.15601}{{\tt arXiv:2612.15601}}.

\bibitem{Bhardwaj:2013qia}
L.~Bhardwaj and Y.~Tachikawa, {\it {Classification of 4d N=2 gauge theories}},
  {\em JHEP} {\bf 12} (2013) 100, [\href{http://arxiv.org/abs/1309.5160}{{\tt
  arXiv:1309.5160}}].

\bibitem{Chen:Lean}
S.~Chen, A.~Deb, and L.~Rastelli, ``{A Lean formalization of the catalogue of
  $\mathcal{N}=2$ superconformal gauge theories}.'' Note and Lean code
  available at
  \url{https://github.com/leonardo-rastelli/N2LagrangianGaugeTheoriesClassification}.

\bibitem{HiggslessLean}
S.~Chen and A.~Deb, ``{A Lean formalization of the criterion for Higgslessness
  and its applications}.'' Note and Lean code available at
  \url{https://github.com/csiqi/HiggslessLean}.

\bibitem{Deb:2025cqr}
A.~Deb, C.~Meneghelli, and L.~Rastelli, {\it {The nilpotency index for 4d
  $\mathcal{N}=2$ SCFTs}},  {\em JHEP} {\bf 12} (2026) 092,
  [\href{http://arxiv.org/abs/2503.05975}{{\tt arXiv:2503.05975}}].

\bibitem{Jiang:2026nby}
H.~Jiang, {\it {Emergent $\mathcal N=3$ and Frozen $\mathcal N=2$ SCFTs from
  $\mathcal N=1$ Gauge Theory}},  \href{http://arxiv.org/abs/2610.09504}{{\tt
  arXiv:2610.09504}}.

\bibitem{Beem:2025guj}
C.~Beem and N.~Garner, {\it {On the semi-infinite cohomology of graded-unitary
  vertex algebras}},  {\em J. Algebra} {\bf 698} (2026) 172--223,
  [\href{http://arxiv.org/abs/2509.10364}{{\tt arXiv:2509.10364}}].

\bibitem{Zhong:2026trivial}
Z.~Zhong, {\it {Bifundamental and Trifundamental Quivers with trivial Higgs
  branches and nontrivial Coulomb branches}},
  \href{http://arxiv.org/abs/2612.00127}{{\tt arXiv:2612.00127}}.

\bibitem{Zhong:2024rankzero}
Z.~Zhong, {\it {An exceptionally simple family of Orthosymplectic 3d
  $\mathcal{N}=4$ rank-0 SCFTs}},  \href{http://arxiv.org/abs/2411.12802}{{\tt
  arXiv:2411.12802}}.

\bibitem{Feigin:2010xv}
B.~L. Feigin and I.~Y. Tipunin, {\it {Logarithmic CFTs connected with simple
  Lie algebras}},  \href{http://arxiv.org/abs/1002.5047}{{\tt
  arXiv:1002.5047}}.

\bibitem{2020arXiv200502631A}
D.~Adamovi{\'c}, A.~Milas, and Q.~Wang, {\it {On parafermion vertex algebras of
  $\mathfrak{sl}(2)_{-3/2}$ and $\mathfrak{sl}(3)_{-3/2}$}},  {\em Contemp.
  Math.} {\bf 768} (2021) 167--178,
  [\href{http://arxiv.org/abs/2005.02631}{{\tt arXiv:2005.02631}}].

\bibitem{2020arXiv200405769S}
S.~Sugimoto, {\it {On the Feigin--Tipunin conjecture}},  {\em Selecta Math.
  (N.S.)} {\bf 27} (2021) 86, [\href{http://arxiv.org/abs/2004.05769}{{\tt
  arXiv:2004.05769}}].

\bibitem{2021arXiv210500638S}
S.~Sugimoto, {\it {Simplicity of Higher Rank Triplet W-Algebras}},  {\em Int.
  Math. Res. Not.} {\bf 2023} (2023), no.~8 7169--7199,
  [\href{http://arxiv.org/abs/2105.00638}{{\tt arXiv:2105.00638}}].

\bibitem{GaberdielKauschLocal}
M.~R. Gaberdiel and H.~G. Kausch, {\it A local logarithmic conformal field
  theory},  \href{http://arxiv.org/abs/hep-th/9807091}{{\tt hep-th/9807091}}.

\bibitem{Blumenhagen:1990jv}
R.~Blumenhagen, M.~Flohr, A.~Kliem, W.~Nahm, A.~Recknagel, and R.~Varnhagen,
  {\it {W algebras with two and three generators}},  {\em Nucl. Phys. B} {\bf
  361} (1991) 255--289.

\bibitem{Bouwknegt:1992wg}
P.~Bouwknegt and K.~Schoutens, {\it {W symmetry in conformal field theory}},
  {\em Phys. Rept.} {\bf 223} (1993) 183--276,
  [\href{http://arxiv.org/abs/hep-th/9210010}{{\tt hep-th/9210010}}].

\bibitem{Thielemans:1994er}
K.~Thielemans, {\em {An Algorithmic approach to operator product expansions, W
  algebras and W strings}}.
\newblock PhD thesis, Leuven U., 1994.
\newblock \href{http://arxiv.org/abs/hep-th/9506159}{{\tt hep-th/9506159}}.

\bibitem{Baez:Octonions}
J.~C. Baez, {\it {The Octonions}},  {\em Bull. Amer. Math. Soc.} {\bf 39}
  (2002) 145--205, [\href{http://arxiv.org/abs/math/0105155}{{\tt
  math/0105155}}].

\bibitem{Springer:Octonions}
T.~A. Springer and F.~D. Veldkamp, {\em {Octonions, Jordan Algebras and
  Exceptional Groups}}.
\newblock Springer, 2000.

\bibitem{ArabiArdehali:2025fad}
A.~Arabi~Ardehali, C.~Beem, M.~Lemos, and L.~Rastelli, {\it {Graded unitarity
  in the SCFT/VOA correspondence}},  {\em JHEP} {\bf 06} (2026) 075,
  [\href{http://arxiv.org/abs/2507.23781}{{\tt arXiv:2507.23781}}].

\bibitem{XieYanSchurW}
D.~Xie and W.~Yan, {\it Schur sector of {Argyres--Douglas} theory and
  {$W$}-algebra},  \href{http://arxiv.org/abs/1904.09094}{{\tt
  arXiv:1904.09094}}.

\bibitem{Kang:2025zub}
M.~J. Kang, C.~Lawrie, and J.~Song, {\it {Index from a point}},
  \href{http://arxiv.org/abs/2507.12510}{{\tt arXiv:2507.12510}}.

\bibitem{Kang:2026nge}
M.~J. Kang, C.~Lawrie, and J.~Song, {\it {Algebro-geometric bootstrapping from
  OPE decoupling}},  \href{http://arxiv.org/abs/2602.04946}{{\tt
  arXiv:2602.04946}}.

\bibitem{Gadde:2011uv}
A.~Gadde, L.~Rastelli, S.~S. Razamat, and W.~Yan, {\it {Gauge Theories and
  Macdonald Polynomials}},  {\em Commun. Math. Phys.} {\bf 319} (2013)
  147--193, [\href{http://arxiv.org/abs/1110.3740}{{\tt arXiv:1110.3740}}].

\bibitem{Song:2016yfd}
J.~Song, {\it {Macdonald Index and Chiral Algebra}},  {\em JHEP} {\bf 08}
  (2017) 044, [\href{http://arxiv.org/abs/1612.08956}{{\tt arXiv:1612.08956}}].

\bibitem{Bonetti:2018fqz}
F.~Bonetti, C.~Meneghelli, and L.~Rastelli, {\it {VOAs labelled by complex
  reflection groups and 4d SCFTs}},  {\em JHEP} {\bf 05} (2019) 155,
  [\href{http://arxiv.org/abs/1810.03612}{{\tt arXiv:1810.03612}}].

\bibitem{Beem:2019tfp}
C.~Beem, C.~Meneghelli, and L.~Rastelli, {\it {Free Field Realizations from the
  Higgs Branch}},  {\em JHEP} {\bf 09} (2019) 058,
  [\href{http://arxiv.org/abs/1903.07624}{{\tt arXiv:1903.07624}}].

\bibitem{Jiang:2026ffv}
H.~Jiang, {\it {Macdonald Index from VOA and Graded Unitarity}},
  \href{http://arxiv.org/abs/2603.29829}{{\tt arXiv:2603.29829}}.

\bibitem{Beem:2019snk}
C.~Beem, C.~Meneghelli, W.~Peelaers, and L.~Rastelli, {\it {VOAs and rank-two
  instanton SCFTs}},  {\em Commun. Math. Phys.} {\bf 377} (2020), no.~3
  2553--2578, [\href{http://arxiv.org/abs/1907.08629}{{\tt arXiv:1907.08629}}].

\bibitem{Beem:2021jnm}
C.~Beem and C.~Meneghelli, {\it {Geometric free field realization for the
  genus-two class S theory of type $A_1$}},  {\em Phys. Rev. D} {\bf 104}
  (2021), no.~6 065015, [\href{http://arxiv.org/abs/2104.11668}{{\tt
  arXiv:2104.11668}}].

\bibitem{Beem:2024fom}
C.~Beem, A.~Deb, M.~Martone, C.~Meneghelli, and L.~Rastelli, {\it {Free field
  realizations for rank-one SCFTs}},  {\em JHEP} {\bf 12} (2024) 004,
  [\href{http://arxiv.org/abs/2407.01674}{{\tt arXiv:2407.01674}}].

\bibitem{Luty:1995sd}
M.~A. Luty and W.~Taylor, {\it {Varieties of vacua in classical supersymmetric
  gauge theories}},  {\em Phys. Rev. D} {\bf 53} (1996) 3399--3405,
  [\href{http://arxiv.org/abs/hep-th/9506098}{{\tt hep-th/9506098}}].

\bibitem{ArabiArdehali:2023bpq}
A.~Arabi~Ardehali, M.~Martone, and M.~Rossell{\'o}, {\it {High-temperature
  expansion of the Schur index and modularity}},  {\em JHEP} {\bf 02} (2026)
  005, [\href{http://arxiv.org/abs/2308.09738}{{\tt arXiv:2308.09738}}].

\bibitem{Jiang:toappear}
H.~Jiang. To appear.

\bibitem{Hanany:2026vmr}
A.~Hanany, G.~Kumaran, D.~Liu, and T.~Schedler, {\it {New symplectic
  singularities from $SU(2)$ gauge theories}},
  \href{http://arxiv.org/abs/2608.06451}{{\tt arXiv:2608.06451}}.

\bibitem{Bourget:2019aer}
A.~Bourget, S.~Cabrera, J.~F. Grimminger, A.~Hanany, M.~Sperling, A.~Zajac, and
  Z.~Zhong, {\it {The Higgs mechanism {\textemdash} Hasse diagrams for
  symplectic singularities}},  {\em JHEP} {\bf 01} (2020) 157,
  [\href{http://arxiv.org/abs/1908.04245}{{\tt arXiv:1908.04245}}].

\bibitem{Cabrera:2019dob}
S.~Cabrera, A.~Hanany, and M.~Sperling, {\it {Magnetic quivers, Higgs branches,
  and 6d $ \mathcal{N} $ = (1, 0) theories {\textemdash} orthogonal and
  symplectic gauge groups}},  {\em JHEP} {\bf 02} (2020) 184,
  [\href{http://arxiv.org/abs/1912.02773}{{\tt arXiv:1912.02773}}].

\bibitem{Arakawa:2018egx}
T.~Arakawa, {\it {Chiral algebras of class $\mathcal{S}$ and Moore-Tachikawa
  symplectic varieties}},  \href{http://arxiv.org/abs/1811.01577}{{\tt
  arXiv:1811.01577}}.

\bibitem{Dolan:2002zh}
F.~A. Dolan and H.~Osborn, {\it {On short and semi-short representations for
  four-dimensional superconformal symmetry}},  {\em Annals Phys.} {\bf 307}
  (2003) 41--89, [\href{http://arxiv.org/abs/hep-th/0209056}{{\tt
  hep-th/0209056}}].

\bibitem{Tachikawa:2013kta}
Y.~Tachikawa, {\em {$\mathcal N=2$ supersymmetric dynamics for pedestrians}},
  vol.~890 of {\em Lecture Notes in Physics}.
\newblock Springer, 2014.

\bibitem{Li:2004vpa}
H.~Li, {\it {Vertex algebras and vertex Poisson algebras}},  {\em Commun.
  Contemp. Math.} {\bf 6} (2004), no.~1 61--110,
  [\href{http://arxiv.org/abs/math/0209310}{{\tt math/0209310}}].

\bibitem{Kinney:2005ej}
J.~Kinney, J.~M. Maldacena, S.~Minwalla, and S.~Raju, {\it {An Index for 4
  dimensional super conformal theories}},  {\em Commun. Math. Phys.} {\bf 275}
  (2007) 209--254, [\href{http://arxiv.org/abs/hep-th/0510251}{{\tt
  hep-th/0510251}}].

\bibitem{Romelsberger:2005eg}
C.~Romelsberger, {\it {Counting chiral primaries in N = 1, d=4 superconformal
  field theories}},  {\em Nucl. Phys. B} {\bf 747} (2006) 329--353,
  [\href{http://arxiv.org/abs/hep-th/0510060}{{\tt hep-th/0510060}}].

\bibitem{Dolan:2008qi}
F.~A. Dolan and H.~Osborn, {\it {Applications of the Superconformal Index for
  Protected Operators and q-Hypergeometric Identities to N=1 Dual Theories}},
  {\em Nucl. Phys. B} {\bf 818} (2009) 137--178,
  [\href{http://arxiv.org/abs/0801.4947}{{\tt arXiv:0801.4947}}].

\bibitem{Gadde:2011ik}
A.~Gadde, L.~Rastelli, S.~S. Razamat, and W.~Yan, {\it {The 4d Superconformal
  Index from q-deformed 2d Yang-Mills}},  {\em Phys. Rev. Lett.} {\bf 106}
  (2011) 241602, [\href{http://arxiv.org/abs/1104.3850}{{\tt
  arXiv:1104.3850}}].

\bibitem{LiSugimoto}
S.~Sugimoto and H.~Li, {\it {A Lie algebraic pattern behind logarithmic CFTs}},
   \href{http://arxiv.org/abs/2409.07381}{{\tt arXiv:2409.07381}}.

\bibitem{Kac:1996wd}
V.~G. Kac, {\em {Vertex algebras for beginners}}, vol.~10 of {\em University
  Lecture Series}.
\newblock American Mathematical Society, 1996.

\bibitem{DiFrancesco:1997nk}
P.~Di~Francesco, P.~Mathieu, and D.~S{\'e}n{\'e}chal, {\em {Conformal Field
  Theory}}.
\newblock Graduate Texts in Contemporary Physics. Springer-Verlag, New York,
  1997.

\bibitem{Kac:Infinite}
V.~G. Kac, {\em {Infinite-Dimensional Lie Algebras}}.
\newblock Cambridge University Press, third~ed., 1990.

\bibitem{FL}
I.~Flandoli and S.~Lentner, {\it {Logarithmic conformal field theories of type
  $B_n,\ell=4$ and symplectic fermions}},  {\em J. Math. Phys.} {\bf 59} (2018)
  071701, [\href{http://arxiv.org/abs/1706.07994}{{\tt arXiv:1706.07994}}].

\bibitem{Friedan:1985ge}
D.~Friedan, E.~J. Martinec, and S.~H. Shenker, {\it {Conformal invariance,
  supersymmetry and string theory}},  {\em Nucl. Phys. B} {\bf 271} (1986)
  93--165.

\bibitem{Shapere:2008zf}
A.~D. Shapere and Y.~Tachikawa, {\it {Central charges of N=2 superconformal
  field theories in four dimensions}},  {\em JHEP} {\bf 09} (2008) 109,
  [\href{http://arxiv.org/abs/0804.1957}{{\tt arXiv:0804.1957}}].

\bibitem{MFK:GIT}
D.~Mumford, J.~Fogarty, and F.~Kirwan, {\em {Geometric Invariant Theory}},
  vol.~34 of {\em Ergebnisse der Mathematik und ihrer Grenzgebiete}.
\newblock Springer, third~ed., 1994.

\bibitem{Cannas:Symplectic}
A.~{Cannas da Silva}, {\em {Lectures on Symplectic Geometry}}, vol.~1764 of
  {\em Lecture Notes in Mathematics}.
\newblock Springer, 2001.

\bibitem{Zamolodchikov:1985wn}
A.~B. Zamolodchikov, {\it {Infinite Additional Symmetries in Two-Dimensional
  Conformal Quantum Field Theory}},  {\em Theor. Math. Phys.} {\bf 65} (1985)
  1205--1213.

\bibitem{BPZ:1984}
A.~A. Belavin, A.~M. Polyakov, and A.~B. Zamolodchikov, {\it {Infinite
  conformal symmetry in two-dimensional quantum field theory}},  {\em Nucl.
  Phys. B} {\bf 241} (1984) 333--380.

\bibitem{DeSoleKac:PBW}
A.~De~Sole and V.~G. Kac, {\it {Freely generated vertex algebras and non-linear
  Lie conformal algebras}},  {\em Commun. Math. Phys.} {\bf 254} (2005)
  659--694, [\href{http://arxiv.org/abs/math-ph/0312042}{{\tt
  math-ph/0312042}}].

\bibitem{BBG:Cubic}
J.~M. Borwein, P.~B. Borwein, and F.~G. Garvan, {\it {Some cubic modular
  identities of Ramanujan}},  {\em Trans. Amer. Math. Soc.} {\bf 343} (1994)
  35--47.

\bibitem{Flohr:2005cm}
M.~Flohr and M.~R. Gaberdiel, {\it {Logarithmic torus amplitudes}},  {\em J.
  Phys. A} {\bf 39} (2006) 1955--1968,
  [\href{http://arxiv.org/abs/hep-th/0509075}{{\tt hep-th/0509075}}].

\bibitem{vanEkerenTwisted}
J.~van Ekeren, {\it {Modular Invariance for Twisted Modules over a Vertex
  Operator Superalgebra}},  {\em Commun. Math. Phys.} {\bf 322} (2013), no.~2
  333--371, [\href{http://arxiv.org/abs/1111.0682}{{\tt arXiv:1111.0682}}].

\bibitem{Mathur:1988na}
S.~D. Mathur, S.~Mukhi, and A.~Sen, {\it {On the Classification of Rational
  Conformal Field Theories}},  {\em Phys. Lett. B} {\bf 213} (1988) 303--308.

\bibitem{Mason:Wronskian}
G.~Mason, {\it {Vector-valued modular forms and linear differential
  operators}},  {\em Int. J. Number Theory} {\bf 3} (2007) 377--390.

\bibitem{Li:2026bch}
Y.~Li and Y.~Pan, {\it {Lagrangian Schur index and Bethe ansatz type formula}},
   \href{http://arxiv.org/abs/2608.15878}{{\tt arXiv:2608.15878}}.

\end{thebibliography}\endgroup

\end{document}